\ifdefined\XeTeXversion\else\pdfoutput=1\fi
\documentclass[11pt,a4paper]{amsart}
\usepackage[T1]{fontenc}
\ifdefined\XeTeXversion\else\usepackage[utf8]{inputenc}\fi
\usepackage{lmodern,microtype}
\usepackage[margin=27mm]{geometry}
\usepackage{amsmath,amssymb,mathtools,mathrsfs}
\usepackage[dvipsnames]{xcolor}
\usepackage{tikz}
\usetikzlibrary{arrows.meta}
\newcommand{\rsgmath}[1]{{\normalfont\normalsize\ensuremath{#1}}}

\definecolor{rsgInk}{HTML}{233244}
\definecolor{rsgBlue}{HTML}{24558B}
\definecolor{rsgRed}{HTML}{A44834}
\definecolor{rsgGreen}{HTML}{257166}
\definecolor{rsgMuted}{HTML}{5B6877}
\definecolor{rsgFill}{HTML}{F1F5F9}

\tikzset{
  rsg picture/.style={
    x=.00184\textwidth, y=.00184\textwidth,
    draw=rsgInk, text=rsgInk, font=\small,
    line width=.9pt, line cap=round, line join=round,
  },
  rsg surface/.style={fill=rsgFill},
  rsg hole/.style={fill=white},
  rsg window/.style={line width=2.4pt},
  rsg arrow/.style={-{Stealth[length=4.5pt,width=4.5pt]}},
  rsg guide/.style={draw=rsgMuted, line width=.6pt},
  rsg note/.style={text=rsgMuted, font=\footnotesize},
}
\usepackage[colorlinks=true,linkcolor=blue,citecolor=ForestGreen,urlcolor=blue,linktoc=page]{hyperref}
\usepackage[capitalise,noabbrev]{cleveref}
\newtheorem*{theoremA}{Theorem A}
\newtheorem*{theoremB}{Theorem B}
\newtheorem*{theoremC}{Theorem C}
\newtheorem{theorem}{Theorem}[section]
\newtheorem{proposition}[theorem]{Proposition}
\newtheorem{corollary}[theorem]{Corollary}
\newtheorem{lemma}[theorem]{Lemma}
\theoremstyle{definition}
\newtheorem{definition}[theorem]{Definition}
\newtheorem{example}[theorem]{Example}
\newtheorem{problem}[theorem]{Problem}
\theoremstyle{remark}

\numberwithin{equation}{section}
\newcommand{\dd}{\mathrm d}
\newcommand{\cP}{\mathcal P}
\newcommand{\cV}{\mathcal V}
\newcommand{\cR}{\mathcal R}
\newcommand{\W}{\mathcal W}

\newcommand{\pt}{\mathrm{pt}}
\newcommand{\id}{\mathrm{id}}
\newcommand{\Gr}{\operatorname{Gr}}
\newcommand{\Diver}{\operatorname{div}}
\newcommand{\Rel}{\mathsf{Rel}}
\newcommand{\Kar}{\operatorname{Kar}}
\newcommand{\BV}{\mathrm{BV}}
\newcommand{\iu}{\mathrm i}
\title[Relational Surface Operations and Quantum Sewing]{Relational Surface Operations and Quantum Sewing in the Poisson Sigma Model}
\author{Nima Moshayedi}
\address{Institut f\"ur Mathematik, Universit\"at Z\"urich, Winterthurerstrasse 190, CH-8057 Z\"urich, Switzerland}
\email{nima.moshayedi@math.uzh.ch}
\date{}
\subjclass[2020]{53D17, 53D20, 53D55, 81R60, 81T45}
\keywords{Poisson sigma model, relational symplectic groupoids, deformation quantization, BV--BFV formalism, modular class, higher genus}
\hypersetup{pdftitle={Relational Surface Operations and Quantum Sewing in the Poisson Sigma Model},pdfauthor={Nima Moshayedi}}
\begin{document}
\begin{abstract}
For every Poisson manifold, the Poisson sigma model assigns relations to oriented surfaces with interval windows. We prove a collared filling lemma that realizes the relations with prescribed cotangent paths and gives their sewing law before smooth reduction. Each handle contributes a commutator in the isotropy of the Weinstein groupoid. We construct the second-order classical transfer of the interval BFV charge to polynomial modes and show that Weyl ordering adds no further obstruction at this order. On a surface with a free arc, a relative primitive of the diagonal kernel regularizes the modular tadpole in the one-loop master identity. The ambiguity is parametrized by relative first cohomology and gives independent classical BV insertions for a nonunimodular target. A four-chamber reflection construction verifies the mixed-propagator and collision identities on a once-punctured torus, including for affine targets with parallel density. We give a gauge-invariant second-order criterion for comparing a sewn disk with the observable disk.
\end{abstract}
\maketitle
\setcounter{tocdepth}{2}
\tableofcontents

\section{Introduction}

The relational symplectic groupoid of a Poisson manifold is presented by cotangent paths, reversal and cotangent homotopies. Its multiplication is a relation with one fibre of representatives for each intermediate arrow. Cattaneo--Contreras construct this integration without assuming that the quotient of cotangent paths is a smooth groupoid \cite{CC}. The perturbative BV--BFV calculation of Cattaneo--Moshayedi--Wernli produces kernels for the structure relations when the Poisson tensor is constant and recovers the Moyal product by sewing \cite{CMWconst}. Their subsequent globalization paper constructs states for alternating boundary conditions and formulates the extension to handles in its outlook \cite[Sections~6--8]{CMWglob}.

On a surface of positive genus, two features become visible. The holonomy constraint involves the full commutator word of the handle cycles. On the quantum side, cutting and sewing introduces residual fields for these cycles. A closed oriented sewing theory with ordinary scalar caps also encounters the modular class. These phenomena are independent of the smooth integrability of the cotangent Lie algebroid.

\subsection{Main results}

Let $A=T^*M$ be the cotangent Lie algebroid of $(M,\pi)$. Denote the space of its paths with sitting instants by $C$, the cotangent-homotopy relation by $L_2$, and its set of arrows by $\W(A)=C/L_2$. The letter $\Sigma$ denotes a compact oriented surface with incoming and outgoing parametrized intervals in its boundary. We call the intervals \emph{windows}. The complementary boundary carries the condition $\eta_{\mathrm{tan}}=0$.

\begin{theoremA}[\Cref{thm:classical,prop:word}]
Restriction of Poisson sigma model solutions defines a symmetric monoidal representation of open bordisms in $\Kar(\Rel)$ with interval object $(C,L_2)$. The disk with two inputs and one output induces $L_3$, the strip induces $L_2$, and the one-output disk induces $L_1$. In a rooted presentation of a connected genus-$g$ surface the constraint on the exterior arrows is the surface word in which the $g$ handle pairs contribute $\prod_{j=1}^g[a_j,b_j]$ in one isotropy group of $\W(A)$.
\end{theoremA}

\begin{theoremB}[\Cref{thm:intervaltransfer}]
For a Poisson tensor at a fixed formal background, the finite polynomial interval phase space admits a BFV charge through second order in the coupling multiplying $\pi$. The correction is obtained by contracting the eliminated polynomial modes. Its graded Weyl quantization gives a differential through that order. The signed Fourier dual then gives the complementary complex.
\end{theoremB}

\begin{theoremC}[\Cref{thm:shortloop}]
On a surface with a free boundary arc, assume the mixed propagator and the one-loop Stokes identities for graphs without self-edges specified in \cref{subsec:shortloop}. The relative primitive of the residual diagonal supplies the missing short-loop propagator. The resulting state satisfies the corner master identity through one loop, for any Poisson tensor at a fixed background. The same holds in all base-form degrees on an affine target with a parallel positive density and the affine formal exponential.
\end{theoremC}

\Cref{prop:alpha-ambiguity} classifies the source ambiguity of the regularization. For a one-boundary source of genus $g$ it is a $2g$-dimensional space, and we exhibit a nonunimodular target for which every nonzero parameter gives a nontrivial classical BV insertion. \Cref{cor:punctured-torus} verifies the hypotheses of Theorem~C in a right-angle gauge on the once-punctured torus with one $X$-window. The smooth circle contraction uses the data in \cref{def:admissible}. The observable disk product, closed-surface obstruction and reduced linear-Poisson comparison are developed in the appendices, along with additional examples.

\subsection{Background and contribution}

The surface formula uses the path-space description of Cattaneo--Felder and Cattaneo--Contreras \cite{CFgroup,CC}. For integrable targets, Bonechi--Zabzine describe solutions in terms of groupoid morphisms \cite{BZ}. After reduction to sets of arrows the algebraic structure is familiar: groupoids give special dagger Frobenius algebras in $\Rel$ \cite{HCC}, and the surface normal form belongs to the open part of the bordism presentation of Lauda--Pfeiffer \cite{LP}. Our geometric input is \cref{lem:fill}. The lemma constructs smooth solutions with the prescribed representatives and the collars needed for both separating and nonseparating sewing before passage to the quotient. Relational convolution gives another construction when compatible systems of measures are available \cite{CMWconv}.

For the quantum construction we use the smooth BV--BFV sewing theorem of \cite{CMR} and the alternating-boundary graph calculus of \cite{CMWglob}. Theorem~B uses a Hamiltonian contraction on the polynomial interval complement. The reflection gauge in \cref{subsec:reflection} realizes the ordinary Stokes hypotheses of Theorem~C for a particular positive-genus source. For interval sewing, compatibility with the continuum endpoint operators and the comparison with direct graph states remain additional inputs. The observable-disk calculation takes the Cattaneo--Felder expansion and Kontsevich formality as inputs \cite{CFpath,Kont,CFT}. The reduced linear comparison uses the corner and holonomy formulas of Iraso--Mnev \cite{IM}. The closed residual calculation follows Bonechi--Mnev--Zabzine and Bonechi--Cattaneo--Mnev \cite{BMZ,BCM}.

\subsection{Conventions and scope}

For paths and holonomy words, $uv$ traverses $u$ first and $v$ second. Composition of relations is read right to left. A bar reverses the sign of a symplectic form. With the convention $\pi^\sharp(\xi)(f)=\pi(\xi,\dd f)$ the sign of the first field equation below makes the tangential $\eta$ an $A$-path. In deformation quantization we write $\nu=\iu\hbar$ and normalize the first bidifferential term to $\nu\{f,g\}/2$. All quantum kernels are formal expansions about the constant-map sector $X=x,\eta=0$. Their residual fields retain formal directions transverse to this sector. A formal germ at the units has no information about distant classical branches of the multiplication relation.

\section{Poisson geometry and the boundary phase space}\label{sec:rsg}

\subsection{Poisson brackets and cotangent Lie algebroids}

A Poisson structure on a smooth manifold $M$ is a bivector $\pi$ such that
$\{f,g\}=\pi(\dd f,\dd g)$ is a Lie bracket on $C^\infty(M)$. The product rule in each input follows because $\dd(fg)=f\dd g+g\dd f$. We write
$\pi=\tfrac12\pi^{ij}\partial_i\wedge\partial_j$ in coordinates. The Jacobi identity applied to three coordinate functions is
\begin{equation}\label{eq:jacobi}
 \pi^{i\ell}\partial_\ell\pi^{jk}
 +\pi^{j\ell}\partial_\ell\pi^{ki}
 +\pi^{k\ell}\partial_\ell\pi^{ij}=0.
\end{equation}
The product rule implies that the Jacobiator is a triderivation, so checking this identity on coordinates suffices. Equivalently $[\pi,\pi]=0$ for the Schouten bracket. The latter extends the vector-field bracket to multivectors by the graded derivation rule.

A Lie algebroid over $M$ is a vector bundle $A$ with a Lie bracket on its sections and a bundle map $\rho:A\to TM$ called the anchor. The bracket obeys $[a,fb]=f[a,b]+\rho(a)(f)b$, and the anchor sends the bracket to the vector-field bracket. The cotangent bundle has anchor $\rho=\pi^\sharp$ with $\pi^\sharp(\xi)f=\pi(\xi,\dd f)$ and bracket
\begin{equation}\label{eq:koszul}
 [\alpha,\beta]_\pi=\mathcal L_{\pi^\sharp\alpha}\beta
     -\mathcal L_{\pi^\sharp\beta}\alpha-\dd\bigl(\pi(\alpha,\beta)\bigr).
\end{equation}
In particular $[\dd f,\dd g]_\pi=\dd\{f,g\}$. The anchor takes $\dd f$ to $X_f=\{f,-\}$. Jacobi on functions gives $[X_f,X_g]=X_{\{f,g\}}$. Formula \eqref{eq:koszul} obeys the Leibniz rule by the product rule for Lie derivatives of one-forms. Anchor compatibility then extends from exact coordinate forms to general one-forms. With this compatibility the Jacobiator of \eqref{eq:koszul} is $C^\infty(M)$-linear in each argument, and it vanishes on exact forms by Jacobi for functions. This proves the algebroid identities.

A bundle map $F:T\Sigma\to A$ over a map $X$ is an algebroid morphism if pullback by $F$ commutes with the differentials from algebroid forms to differential forms on $\Sigma$. On functions the algebroid differential is $(d_A f)(a)=\rho(a)(f)$. In a local frame $e_i$ of $A$ with $[e_j,e_k]=c^i{}_{jk}e_i$, the dual frame $e^i$ satisfies $d_A e^i=-\tfrac12 c^i{}_{jk}e^j\wedge e^k$. These formulas determine $d_A$ by the derivation rule. In the cotangent frame $e_i=\dd x^i$ we have $c^i{}_{jk}=\partial_i\pi^{jk}$ and $\rho(e_j)x^i=\pi^{ji}$.

\subsection{Variation of the Poisson sigma model action}

On a compact oriented surface $\Sigma$ with boundary, a field is a pair $(X,\eta)$ where $X:\Sigma\to M$ and $\eta\in\Omega^1(\Sigma,X^*T^*M)$. The second field can be regarded as a bundle map $T\Sigma\to T^*M$ over $X$. The classical action is
\begin{equation}\label{eq:action}
 S_\Sigma(X,\eta)=\int_\Sigma\left(
     \eta_i\wedge\dd X^i+\tfrac12\pi^{ij}(X)\eta_i\wedge\eta_j\right).
\end{equation}
Both terms are contractions of tensors, so this coordinate expression agrees on chart overlaps. Varying the kinetic term uses
$\eta_i\wedge\dd\delta X^i=\dd\eta_i\,\delta X^i-\dd(\eta_i\,\delta X^i)$.
The two variations of the quadratic $\eta$ term coincide after interchanging indices and one-forms. Thus
\begin{align}
 \delta S_\Sigma={}&
 \int_\Sigma \delta\eta_i\wedge(\dd X^i+\pi^{ij}(X)\eta_j)
 +\int_\Sigma\left(\dd\eta_i+
       \tfrac12\partial_i\pi^{jk}(X)\eta_j\wedge\eta_k\right)\delta X^i
 -\int_{\partial\Sigma}\eta_i\,\delta X^i.\label{eq:variation}
\end{align}
Arbitrary compactly supported variations in the interior give
\begin{equation}\label{eq:eom}
 \dd X^i+\pi^{ij}(X)\eta_j=0,\qquad
 \dd\eta_i+\tfrac12\partial_i\pi^{jk}(X)\eta_j\wedge\eta_k=0.
\end{equation}
The morphism condition on the coordinate functions $x^i$ gives the first of these equations, and the morphism condition on $e^i$ gives the second. Thus the classical solutions are precisely the cotangent algebroid morphisms. Pullback along any smooth map of source manifolds preserves this condition by functoriality of pullback of differential forms. We will use this observation repeatedly when putting solutions on collars.

An oriented window is a parametrized interval in $\partial\Sigma$. An outgoing parametrization respects the boundary orientation and an incoming parametrization reverses it. On the complementary boundary $\partial_0\Sigma$ we impose $\eta_{\rm tan}=0$. The first equation of \eqref{eq:eom} then forces $X$ to be constant along each connected free arc. Conversely, a constant map with zero covector along an arc satisfies the boundary equations and makes the contribution of that arc to \eqref{eq:variation} vanish. At a window $I$ we may fix $X$, or add the boundary Legendre term $\int_I\eta_i X^i$ in formal coordinates and fix $\eta$. In the second case varying the extra term replaces $-\int\eta_i\delta X^i$ by $\int X^i\delta\eta_i$. This is the classical origin of the $X$ and $E$ polarizations in \cref{sec:states}.

\subsection{The interval constraint and its characteristic distribution}

Write $I=[0,1]$. A smooth path phase-space point is $(u,a)$, where $u:I\to M$ and $a(t)\in T^*_{u(t)}M$. We use the smooth cotangent fields $a(t)\dd t$ and their integration pairing, so $\cP$ is the weak cotangent phase space of the smooth path space. The tautological one-form and the symplectic two-form are
\begin{equation}\label{eq:pathforms}
 \theta_I=\int_0^1 a_i\,\delta u^i\,\dd t,\qquad
 \omega_I=-\delta\theta_I=\int_0^1\delta u^i\wedge\delta a_i\,\dd t .
\end{equation}
The integration pairing separates smooth tangent vectors by using compactly supported tests, which proves weak nondegeneracy. The word weak refers to the fact that this pairing need not identify the tangent space with its entire topological dual. Reversing $t$ sends $(u(t),a(t))$ to $(u(1-t),-a(1-t))$. By substitution in the integral reversal changes the sign of $\theta_I$ and hence of $\omega_I$.

The constraint and its locus are
\begin{equation}\label{eq:constraint}
 F^i(u,a)=\dot u^i+\pi^{ij}(u)a_j,\qquad C_{\mathrm{all}}=\{F=0\}.
\end{equation}
An element of $C_{\mathrm{all}}$ is called an $A$-path. Its initial and final objects are $u(0)$ and $u(1)$. The linearization $\delta F=\dot\xi+B\xi+\pi\alpha$ is a first-order operator in the variation $(\xi,\alpha)$, where $B^i{}_k=\partial_k\pi^{ij}(u)a_j$. Given a forcing term, choosing $\alpha=0$ and solving the inhomogeneous equation for $\xi$ with zero initial data produces a right inverse of the linearization. Along a path spanning several charts the same construction is the inhomogeneous equation in a trivialization of $u^*TM$. The matrix $B$ then incorporates the change of frame. To identify the tangent space, use a Sobolev chart with $u$ of class $H^{s+1}$ and $a,F$ of class $H^s$, with integer $s\geq1$. In a chart along the reference path the map to the initial value, the cotangent coefficient in that chart and $F$ has a bounded invertible derivative. Indeed, given those three variations the inhomogeneous linear initial-value equation determines $\xi$ in $H^{s+1}$. The Banach inverse function theorem gives the constraint chart. Its inverse at smooth data is smooth in the source variable by the nonlinear initial-value equation. Thus tangent vectors and the linearized equation in the smooth calculation are the smooth vectors in the Sobolev kernel.

\begin{proposition}[Cattaneo--Felder and Cattaneo--Contreras \cite{CFgroup,CC}]\label{prop:coiso}
At a smooth constrained path the symplectic orthogonal to the linearized constraint is spanned by the vectors
\begin{equation}\label{eq:gauge}
 \xi_b^i=-\pi^{ij}(u)b_j,\qquad
 \alpha_{b,i}=\dot b_i+\partial_i\pi^{jk}(u)a_jb_k,
 \qquad b(0)=b(1)=0 .
\end{equation}
These vectors satisfy the linearized constraint. Their parametrized trajectories are the endpoint-fixed $A$-homotopies. This identifies the characteristic directions of the path-space presentation.
\end{proposition}
\begin{proof}
For the first calculation use a coordinate frame and fix the coefficients of the test covector $b(t)$. Consider $G_b=\int_0^1 b_i F^i\,\dd t$. Integrating by parts with $b(0)=b(1)=0$ gives
\[
 \delta G_b(\xi,\alpha)=
 \int_0^1(-\dot b+B^{\mathsf t}b)_i\xi^i\,\dd t
    +\int_0^1 b_i\pi^{ij}\alpha_j\,\dd t.
\]
Using \eqref{eq:pathforms}, the vector with $\iota_{V_b}\omega_I=\delta G_b$ is exactly \eqref{eq:gauge}. For any tangent vector to $C_{\mathrm{all}}$, $\delta F=0$, so $V_b$ is orthogonal to $TC_{\mathrm{all}}$. Substituting \eqref{eq:gauge} into $\dot\xi+B\xi+\pi\alpha$ cancels the terms with $\dot b$. In the remaining terms put $\dot u^i=F^i-\pi^{ij}a_j$. The terms quadratic in $(a,b)$ sum to the coordinate Jacobiator \eqref{eq:jacobi}, and the remaining term is $-\partial_k\pi^{ij}b_j F^k$. This vanishes on $C_{\mathrm{all}}$.

For the reverse inclusion let $(u_1,a_1)$ be orthogonal to all constrained variations. Solve the adjoint equation $-\dot b+B^{\mathsf t}b=-a_1$ with $b(1)=0$. For any constrained $(\xi,\alpha)$ integration by parts, now with the endpoint left at $0$, gives
\[
 \int_0^1\bigl(-a_1\cdot\xi+(\pi^{\mathsf t}b)\cdot\alpha\bigr)\dd t
 = b(0)\cdot\xi(0).
\]
Subtract this equation from the assumed orthogonality. The resulting equality is
$\int_0^1 (u_1-\pi^{\mathsf t}b)\cdot\alpha\,\dd t+b(0)\cdot\xi(0)=0$.
A constrained variation may have arbitrary smooth $\alpha$ and arbitrary $\xi(0)$, by the linear first-order equation for $\xi$. Hence $b(0)=0$ and $u_1=\pi^{\mathsf t}b$. The adjoint equation gives $a_1=\dot b-B^{\mathsf t}b$, as required. This argument uses only the linearized constraint and its adjoint, so changes of local frame agree along the path.

Finally, on a square with coordinates $(t,s)$ write the fields as $u(t,s)$ and
$a(t,s)\dd t+b(t,s)\dd s$. The $s$-component of the first equation in \eqref{eq:eom} is the first equation of \eqref{eq:gauge}. The $\dd t\wedge\dd s$ coefficient of the second is the second equation in \eqref{eq:gauge}. The two vertical edges have zero tangential covector exactly when $b(0,s)=b(1,s)=0$. Their base maps are constant by the morphism condition. This proves the identification with homotopies.
\end{proof}

% TikZ figure cotangent-homotopy
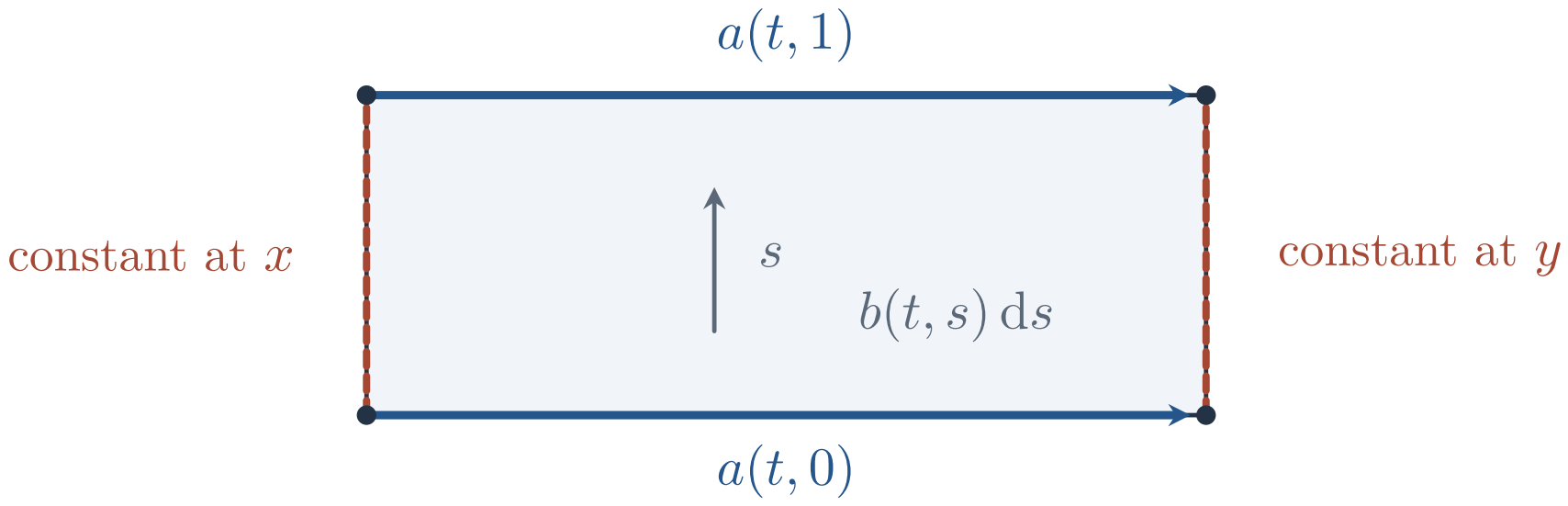
\begin{figure}[tbp]
  \centering
\begin{tikzpicture}[rsg picture]
  \path[use as bounding box] (0,0) rectangle (500,151);
  \draw[rsg surface] (145,39) rectangle (355,119);
  \draw[rsgBlue,rsg arrow,line width=1.7pt,shorten >=3.2pt] (145,39) -- (355,39);
  \draw[rsgBlue,rsg arrow,line width=1.7pt,shorten >=3.2pt] (145,119) -- (355,119);
  \draw[rsgRed,densely dashed,line width=1.5pt] (145,39) -- (145,119);
  \draw[rsgRed,densely dashed,line width=1.5pt] (355,39) -- (355,119);
  \foreach \x in {145,355} {
    \fill[rsgInk] (\x,39) circle[radius=2pt];
    \fill[rsgInk] (\x,119) circle[radius=2pt];
  }
  \node[rsgBlue] at (250,25) {\rsgmath{a(t,0)}};
  \node[rsgBlue] at (250,134) {\rsgmath{a(t,1)}};
  \node[rsgRed,anchor=east] at (132,79) {constant at \rsgmath{x}};
  \node[rsgRed,anchor=west] at (368,79) {constant at \rsgmath{y}};
  \draw[rsgMuted,rsg arrow] (232,60) -- (232,96);
  \node[rsgMuted,anchor=west] at (238,79) {\rsgmath{s}};
  \node[rsgMuted,anchor=west] at (263,64) {\rsgmath{b(t,s)\,\dd s}};
\end{tikzpicture}
  \caption{An endpoint-fixed cotangent homotopy. The two blue horizontal sides are read left to right in the path parameter. The vertical sides have zero tangential covector, so the endpoint objects $x$ and $y$ are fixed.}\label{fig:path}
\end{figure}

\subsection{The groupoid of path classes}

Write $C\subset C_{\mathrm{all}}$ for the paths with sitting instants at both ends. A path has a sitting instant at an endpoint if its base map is constant and its covector is zero on a neighbourhood of that endpoint. We use $C$ for the boundary relations and $\W(A)$ for its quotient by cotangent homotopy. Concatenation joins two such paths whose endpoints match. A smooth nondecreasing reparametrization $r$ gives $u\circ r$ and $r'\,(a\circ r)$, which again satisfy \eqref{eq:constraint}. Homotoping $r$ to the identity through endpoint-preserving maps and pulling back along this homotopy gives an $A$-homotopy. Thus every class in $C_{\mathrm{all}}$ has a representative in $C$, and insertion of sitting instants leaves its class unchanged. A reversal gives the inverse and the constant zero path at a point gives the identity.

The homotopy relation is an equivalence relation. Reflexivity uses pullback by the projection of a square to its horizontal coordinate. Reversal of the homotopy parameter supplies symmetry. For transitivity, reparametrize each homotopy to be a product near the horizontal edges and concatenate in the homotopy parameter. The same collar operation concatenates homotopies horizontally to show that multiplication descends to classes. Different parenthesizations of a concatenation differ by an endpoint-preserving reparametrization. Inserting the constant path leaves the class unchanged for the same reason. For a path followed by its reverse, first use a parametrization that goes from $0$ to $1$ and back to $0$, with sitting instants at the turning points. Contract this out-and-back parameter function to the constant $0$, holding its endpoint values fixed, and pull back the original path along that map of the square. This gives the inverse law. The result is a groupoid as a set of arrows for every $\pi$.

\begin{example}[A constant Poisson tensor]\label{ex:constantflow}
For a constant tensor on $\mathbb R^d$, $u(t)=u(0)+\pi^\sharp\int_0^t a(s)\dd s$. Along a homotopy \eqref{eq:gauge} gives $\partial_s a=\partial_t b$, so $p=\int_0^1 a(t)\,\dd t$ is fixed. Conversely, two paths with common initial point and common $p$ are joined by linear interpolation of their covectors, followed by the stated formula for $u$. The choice $b(t,s)=\int_0^t\partial_s a(r,s)\dd r$ has $b(0,s)=b(1,s)=0$ and satisfies \eqref{eq:gauge}. Accordingly an arrow is $(x,p):x\to x+\pi^\sharp p$, and concatenation adds the covectors. For $\pi=0$ the base point is fixed and the arrows form the additive group of each cotangent fibre.
\end{example}

\subsection{Relations, splitting and smooth reduction}

A relation $K:S\dashrightarrow T$ is a subset of $S\times T$. Its transpose $K^{\mathsf t}$ exchanges the two factors, and $K'\circ K$ consists of pairs for which some intermediate point witnesses both relations. Composition is associative since either parenthesization amounts to existential quantification over all intermediate points. The identity is the diagonal and the monoidal product is the Cartesian product. In the idempotent completion $\Kar(\Rel)$, an object is $(S,P)$ with $P\circ P=P$. A relation $K:(S,P)\dashrightarrow(T,Q)$ satisfies $Q\circ K\circ P=K$. The identity on $(S,P)$ is $P$.

For $q:C\to\W(A)$ let $Q$ be its graph as a relation. Write $e:\pt\dashrightarrow\W(A)$ for the locus of units and $m$ for the map on composable pairs. The path-space presentation of Cattaneo--Contreras \cite{CC} starts from $\cP$, path reversal and the cyclic relation of three paths whose consecutive product has unit class. Reversing the output leg gives the input-output multiplication relation. In this convention the structure maps are as follows.

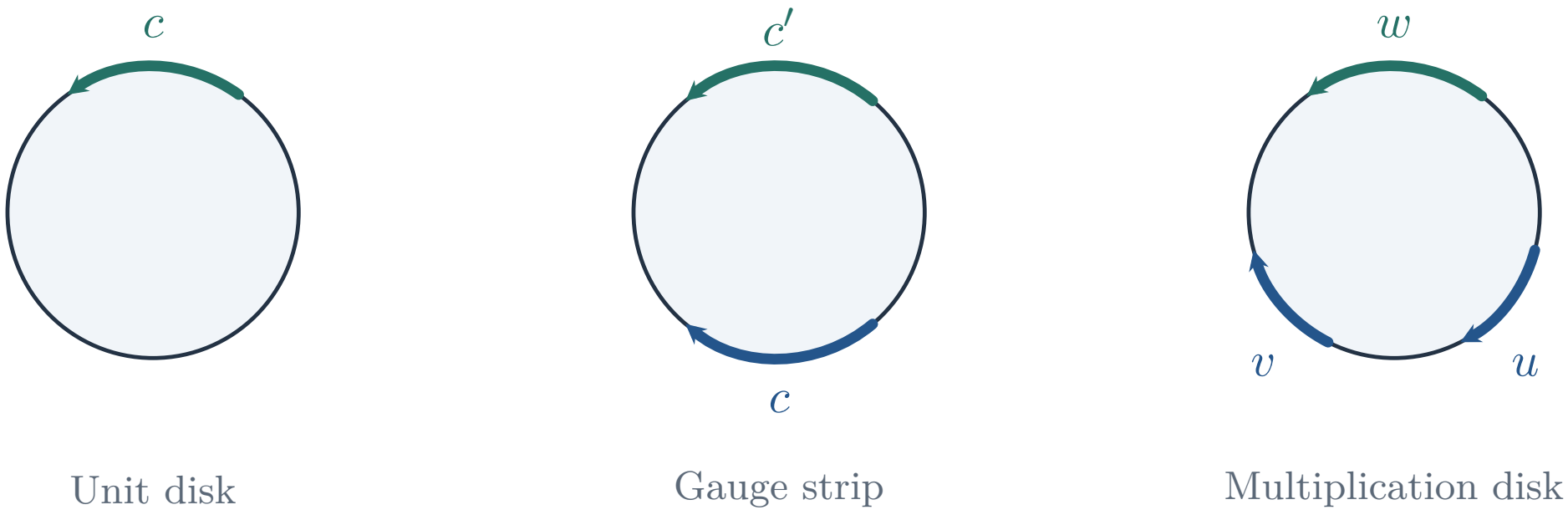
\begin{figure}[tbp]
  \centering
\begin{tikzpicture}[rsg picture]
  \path[use as bounding box] (0,0) rectangle (500,155);
  \foreach \x in {77,249,418}
    \draw[rsg surface] (\x,88) circle[radius=40];

  \draw[rsgGreen,rsg window,rsg arrow]
    (77,88) ++(54:40) arc[start angle=54,end angle=126,radius=40];
  \node[rsgGreen] at (77,139) {\rsgmath{c}};

  \draw[rsgGreen,rsg window,rsg arrow]
    (249,88) ++(50:40) arc[start angle=50,end angle=130,radius=40];
  \draw[rsgBlue,rsg window,rsg arrow]
    (249,88) ++(310:40) arc[start angle=310,end angle=230,radius=40];
  \node[rsgGreen] at (249,139) {\rsgmath{c'}};
  \node[rsgBlue] at (249,36) {\rsgmath{c}};

  \draw[rsgGreen,rsg window,rsg arrow]
    (418,88) ++(53:40) arc[start angle=53,end angle=127,radius=40];
  \draw[rsgBlue,rsg window,rsg arrow]
    (418,88) ++(243:40) arc[start angle=243,end angle=195,radius=40];
  \draw[rsgBlue,rsg window,rsg arrow]
    (418,88) ++(345:40) arc[start angle=345,end angle=297,radius=40];
  \node[rsgGreen] at (418,139) {\rsgmath{w}};
  \node[rsgBlue] at (382,46) {\rsgmath{v}};
  \node[rsgBlue] at (454,46) {\rsgmath{u}};

  \node[rsg note] at (77,12) {Unit disk};
  \node[rsg note] at (249,12) {Gauge strip};
  \node[rsg note] at (418,12) {Multiplication disk};
\end{tikzpicture}
  \caption{The one-window disk, the two-window strip and the multiplication disk. Blue denotes input and green denotes output. On the multiplication disk the counterclockwise perimeter starts on $w$, crosses the reverse of $v$ and then the reverse of $u$. The thin intervening arcs are free boundary.}\label{fig:disks}
\end{figure}

\begin{proposition}\label{prop:rsg}
On the constraint locus the unit, strip and multiplication relations are
\begin{align}
 L_1&=Q^{\mathsf t}\circ e,& L_2&=Q^{\mathsf t}\circ Q,&
 L_3&=Q^{\mathsf t}\circ\Gr(m)\circ(Q\times Q),\label{eq:factor}\\
 Q\circ Q^{\mathsf t}&=\Delta_{\W(A)},&
 L_2\circ L_2&=L_2 .\nonumber
\end{align}
The unit, strip and multiplication relations are realized by the surfaces in \cref{fig:disks}. The maps $Q,Q^{\mathsf t}$ identify $(C,L_2)$ with $(\W(A),\Delta_{\W(A)})$ in $\Kar(\Rel)$.
\end{proposition}
\begin{proof}
A pair of paths lies in $Q^{\mathsf t}\circ Q$ exactly when their classes are equal. A pair of classes lies in $Q\circ Q^{\mathsf t}$ exactly when they share a representative, which happens precisely on the diagonal, by surjectivity of $q$. These two equalities imply both the idempotency and the splitting. The factorization of multiplication says explicitly that $(u,v;w)$ is permitted when $q(u)$ and $q(v)$ are composable and $q(w)=q(u)q(v)$. The unit factor is the pullback of the unit locus. Traversing the positively oriented perimeter of the three-window disk gives, from the source of $w$, the word $q(w)q(v)^{-1}q(u)^{-1}$. Its unit equation is precisely the multiplication condition. The one-window perimeter gives $q(w)=e$, and on the strip it gives $q(c')q(c)^{-1}=e$. These conditions are necessary by restricting a solution to the perimeter and sufficient by the collared disk filling in \cref{lem:fill}. For the strip the square of \cref{fig:path} already gives that filling.
\end{proof}

% TikZ figure structure-disks

When the quotient map on $C_{\mathrm{all}}$ realizes a smooth reduction with connected characteristic fibres, $\omega_I|_{C_{\mathrm{all}}}$ descends. Indeed contraction with a vertical tangent vanishes by \cref{prop:coiso}, and the Lie derivative along such a tangent vanishes by closedness and Cartan's formula. Local sections of a submersion therefore define agreeing pullbacks, and the descended two-form is nondegenerate since its pullback has precisely the vertical kernel. The theorem of Cattaneo--Contreras and the integrability theorem of Crainic--Fernandes identify the smooth reduced groupoid with the source-simply-connected symplectic integration whenever the cotangent algebroid is integrable \cite{CC,CrF}. In this terminology a symplectic groupoid is a Lie groupoid $G$ with symplectic form satisfying $m^*\omega=p_1^*\omega+p_2^*\omega$ on composable pairs. On composable paths the same identity is the splitting of the integral \eqref{eq:pathforms} at the concatenation point. It descends through a smooth submersive quotient. The graph of the reduced multiplication is isotropic by this identity and Lagrangian because it has dimension $3\dim M$ inside an ambient space of dimension $6\dim M$. The dimension follows from $\dim G=2\dim M$ and the submersivity of source and target.

\subsection{The boundary symplectic identity for general surfaces}

\begin{lemma}\label{lem:boundaryform}
On any smooth family of classical solutions with free boundary, the signed sum of the two-forms on the windows pulls back to zero.
\end{lemma}
\begin{proof}
On the family the interior terms of \eqref{eq:variation} vanish, so the derivative of the restricted action is minus the signed sum of the pullbacks of $\theta_I$. The sign on an incoming summand is negative since its parametrization reverses the boundary orientation. Free arcs contribute zero. Taking the exterior derivative of this equality gives the signed sum of $\omega_I$ by \eqref{eq:pathforms}.
\end{proof}

This argument establishes isotropy for tangent vectors that arise from smooth solution families. When a smooth reduced image is obtained by a submersive boundary restriction on a solution space, all its tangent vectors lift in this way. An embedded Lagrangian conclusion then also requires the half-dimension property. For general surfaces the result below specifies the image as a relation of sets, which is defined even where the smooth-image and dimension conditions fail.

\section{Surface relations modulo cotangent homotopy}\label{sec:classical}

\subsection{Boundary data and relative holonomy}

Fix an oriented compact surface with boundary. Choose parametrized input and output windows with disjoint interiors and free arcs between consecutive windows. All fields near the ends of a window use the sitting-instant convention. The same construction permits components with no windows or no boundary. A bordism is considered up to an orientation-preserving diffeomorphism respecting the parametrizations. Pullback of algebroid morphisms shows that such a diffeomorphism preserves its exterior relation. Write
\[
 \cR_\Sigma\subset C^{n_{\rm in}}\times C^{n_{\rm out}}
\]
for the boundary tuples admitting a classical solution with the prescribed values on the windows. The empty product is a one-point set, so this definition also covers caps and surfaces with no exterior windows.

Choose a finite set $V$ containing the window endpoints and meeting every free boundary component and every surface component. Take the interior of each window disjoint from $V$. The fundamental groupoid $\Pi_1(\Sigma,V)$ has object set $V$ and arrows given by endpoint-fixed homotopy classes of paths. The relative groupoid $\Pi_1(\Sigma,V;\partial_0)$ imposes that any path along free boundary represents an identity. This quotient identifies the vertices at the ends of such a path. In particular a free boundary circle imposes trivial holonomy around the circle. An incoming window read with the boundary orientation is the inverse of its class in the prescribed parametrization.

\begin{lemma}[Filling from holonomy]\label{lem:fill}
A tuple of $A$-paths on the windows belongs to $\cR_\Sigma$ precisely when the tuple of their classes is the restriction of a functor
\[
 \Pi_1(\Sigma,V;\partial_0)\longrightarrow \W(A).
\]
In the construction of a filling the paths on the windows can be kept with their given parametrizations.
\end{lemma}
\begin{proof}
A bulk solution restricts to an $A$-path on each source path. If two source paths are endpoint-fixed homotopic, composing the homotopy map of a square with the fields gives an $A$-homotopy. Its vertical sides have zero covector because the source homotopy holds the endpoints constant. The resulting assignment respects concatenation by restriction to successive subintervals. This gives the functor out of the fundamental groupoid, and the free boundary condition gives its factorization.

For the converse, take a finite cell decomposition by disks with each prescribed window a single boundary edge in its given parametrization. To see that this is possible, first cut the surface using a graph whose boundary endpoints lie at window endpoints or in free arcs. Subdivide the resulting polygonal faces only along diagonals and in their interiors, keeping each window edge intact. Any auxiliary vertices on free boundary may be joined to old vertices in that free boundary. For any other auxiliary vertex choose a path to an old vertex in the same component. Assign that chosen path an identity, so the new vertex has the same image object. Inserting these paths and their inverses gives the image of an arrow between auxiliary vertices by using its composite between old vertices. This extends the functor while respecting free arcs. Choose an $A$-path for each oriented edge. Use the prescribed path on each window, the reversed path for the opposite orientation of any edge, and the constant path on each free edge. On interior edges insert sitting instants by reparametrization. In a small collar of an open edge pull the edge morphism back by projection onto the edge. Near each vertex the constructions agree with the constant map and zero covector. Collar coordinates and the sitting instants give an open neighborhood of the entire one-skeleton on which the morphism is already defined.

Consider a remaining face. Trim a small collar from the face to obtain an inner disk with a smooth perimeter. Its $A$-path is the concatenation of the edge paths, with their orientations and constant pieces at the vertices. Its class is the identity because the functor kills the attaching word. Choose a homotopy to the zero path with the vertical sides fixed as in \cref{fig:path}. It fills a square with the required loop on one side and constant fields on the other three sides. Reparametrize the normal coordinates near the square's sides by smooth functions that are constant on a smaller collar. On the side with the prescribed loop, this makes the morphism the pullback of that loop by the projection. On the other three sides it makes the morphism constant throughout a collar. The nonconstant part of the perimeter word is a finite collection of closed subintervals away from the vertices. Identify a slightly larger arc containing these intervals with the corresponding arc on the nonconstant side of the square, preserving the chosen parametrized word on each interval. Map the rest of the perimeter through the constant portions. The sides can be rounded in their stationary portions, and an orientation-preserving diffeomorphism between the resulting smooth boundary circles extends over the disks by using product collars and an isotopy to the identity in the interior. For a boundary diffeomorphism, lift its angular coordinate map to an increasing map of the real line commuting with translation by $2\pi$, and interpolate linearly with the identity lift. All intermediate maps remain increasing. A smooth radial cutoff makes this interpolation constant near the centre. Using product collars for this extension makes the pulled-back filling agree with the previously defined morphism on the overlap. This is the only smoothing needed in the cell construction. Repeat for each face and glue the agreeing bundle maps. The result is smooth across edges and vertices and obeys \eqref{eq:eom} by locality. The given window fields were fixed when defining the one-skeleton and have not changed.
\end{proof}

% TikZ figure collared-filling
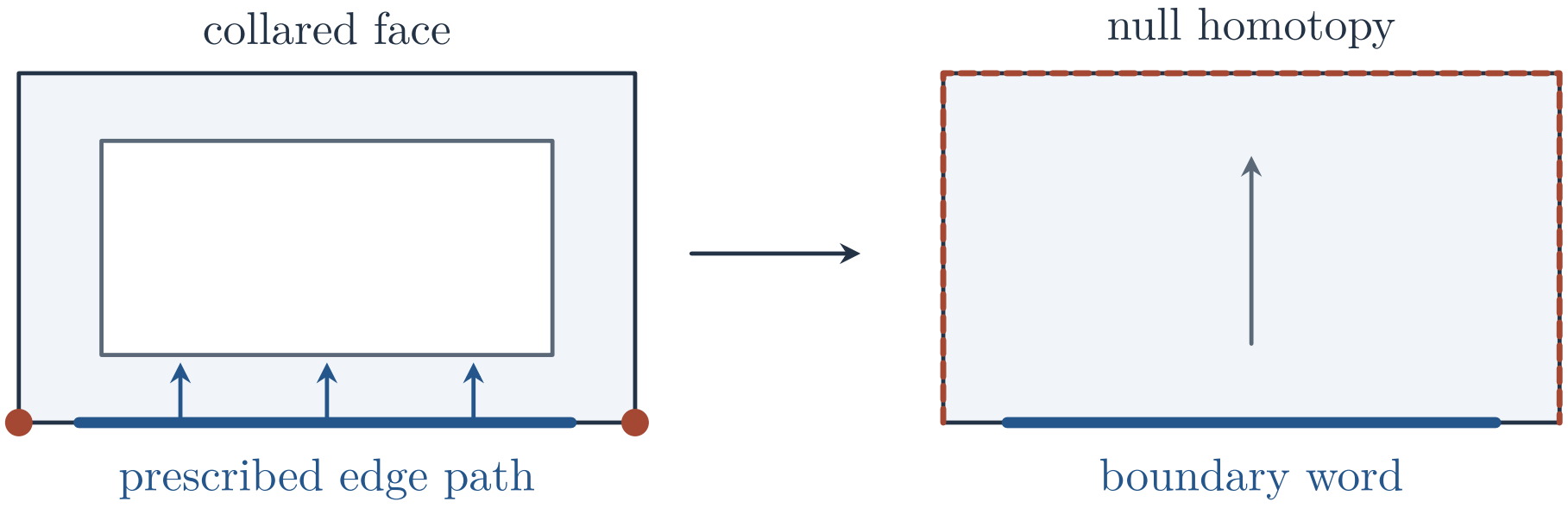
\begin{figure}[tbp]
  \centering
\begin{tikzpicture}[rsg picture]
  \path[use as bounding box] (0,0) rectangle (500,157);
  \draw[rsg surface] (45,34) rectangle (209,127);
  \draw[rsgMuted,fill=white] (67,52) rectangle (187,109);
  \draw[rsgBlue,rsg window] (61,34) -- (192,34);
  \foreach \x in {88,127,166}
    \draw[rsgBlue,rsg arrow] (\x,35) -- (\x,50);
  \fill[rsgRed] (45,34) circle[radius=3pt] (209,34) circle[radius=3pt];
  \node[rsgBlue] at (127,19) {prescribed edge path};
  \node at (127,139) {collared face};

  \draw[rsg arrow] (224,79) -- (269,79);
  \draw[rsg surface] (291,34) rectangle (455,127);
  \draw[rsgBlue,rsg window] (308,34) -- (438,34);
  \draw[rsgRed,densely dashed,line width=1.3pt]
    (291,34) -- (291,127) -- (455,127) -- (455,34);
  \draw[rsgMuted,rsg arrow] (373,55) -- (373,105);
  \node at (373,139) {null homotopy};
  \node[rsgBlue] at (373,19) {boundary word};
\end{tikzpicture}
  \caption{Collared filling of a face. Edge morphisms are pulled back by projection in the collars on the left. The inner boundary word becomes one side of a null-homotopy square on the right. The dashed sides are constant and can be placed in the stationary parts of the perimeter.}\label{fig:filling}
\end{figure}

A useful consequence is independent saturation. If one replaces any exterior path by another in the same class, the same functor still extends the boundary tuple. By the lemma the replacement has a smooth bulk filling with that path prescribed. This applies to several windows on a single boundary component as well as to windows on different components. It does not assert uniqueness of the filling.

\subsection{The surface word and why a handle contributes a commutator}

Let $\Sigma$ be connected of genus $g$ with $b$ boundary components. Orient each boundary component by the surface orientation and mark a vertex on it. Its class word $c_k$ is obtained by multiplying the window classes around that boundary, reversing incoming windows and inserting identity arrows on free arcs. The adjacent endpoints must agree at each step. Choose a root and a path $t_k$ from it to the marked vertex of the $k$th boundary. The path $t_k$ serves to compare its loop with the other loops at a common root. In the following formula the same letter denotes the source path and its image arrow where the meaning is clear.

\begin{figure}[tbp]
  \centering
\begin{tikzpicture}[rsg picture]
  \path[use as bounding box] (0,0) rectangle (500,172);

  % The complementary pair of red windows survives the first sewing.
  \draw[rsg surface] (82,92) circle[radius=43];
  \foreach \first/\last/\stroke in {70/108/rsgBlue,160/198/rsgRed,250/288/rsgBlue,340/378/rsgRed}
    \draw[\stroke,rsg window] (82,92) ++(\first:43)
      arc[start angle=\first,end angle=\last,radius=43];
  \node[rsgBlue] at (82,148) {\rsgmath{a}};
  \node[rsgRed] at (26,92) {\rsgmath{b}};
  \node[rsgBlue] at (82,36) {\rsgmath{a^{-1}}};
  \node[rsgRed] at (139,92) {\rsgmath{b^{-1}}};
  \node[rsg note] at (82,14) {Disk with interleaved windows};

  \draw[rsg arrow] (156,92) -- (186,92);
  \node[rsg note,text=rsgBlue] at (171,109) {sew \rsgmath{a}};

  \draw[rsg surface] (247,92) circle[radius=45];
  \draw[rsg hole] (247,92) circle[radius=23];
  \draw[rsgRed,rsg window] (247,92) ++(150:45)
    arc[start angle=150,end angle=220,radius=45];
  \draw[rsgRed,rsg window] (247,92) ++(320:23)
    arc[start angle=320,end angle=405,radius=23];
  \node[rsgRed] at (191,83) {\rsgmath{b}};
  \node[rsgRed] at (247,92) {\rsgmath{b^{-1}}};
  \node[rsg note] at (247,14) {Annulus};

  \draw[rsg arrow] (308,92) -- (350,92);
  \node[rsg note,text=rsgRed] at (329,109) {sew \rsgmath{b}};

  \draw[rsg surface] (372,48) rectangle (462,138);
  \draw[rsg hole] (417,93) circle[radius=17];
  \foreach \y in {48,138}
    \draw[rsgBlue,rsg arrow,line width=1.5pt] (382,\y) -- (408,\y);
  \foreach \x in {372,462}
    \draw[rsgRed,rsg arrow,line width=1.5pt] (\x,61) -- (\x,83);
  \node[rsg note] at (417,14) {Torus with one boundary};
\end{tikzpicture}
  \caption{Two interleaved interval sewings. Sewing the two blue intervals gives an annulus, with the red intervals on different boundary circles. Sewing the red intervals joins those circles and gives the once-punctured torus. In the right panel matching directed sides are identified. The circular hole is the remaining boundary.}\label{fig:bands}
\end{figure}
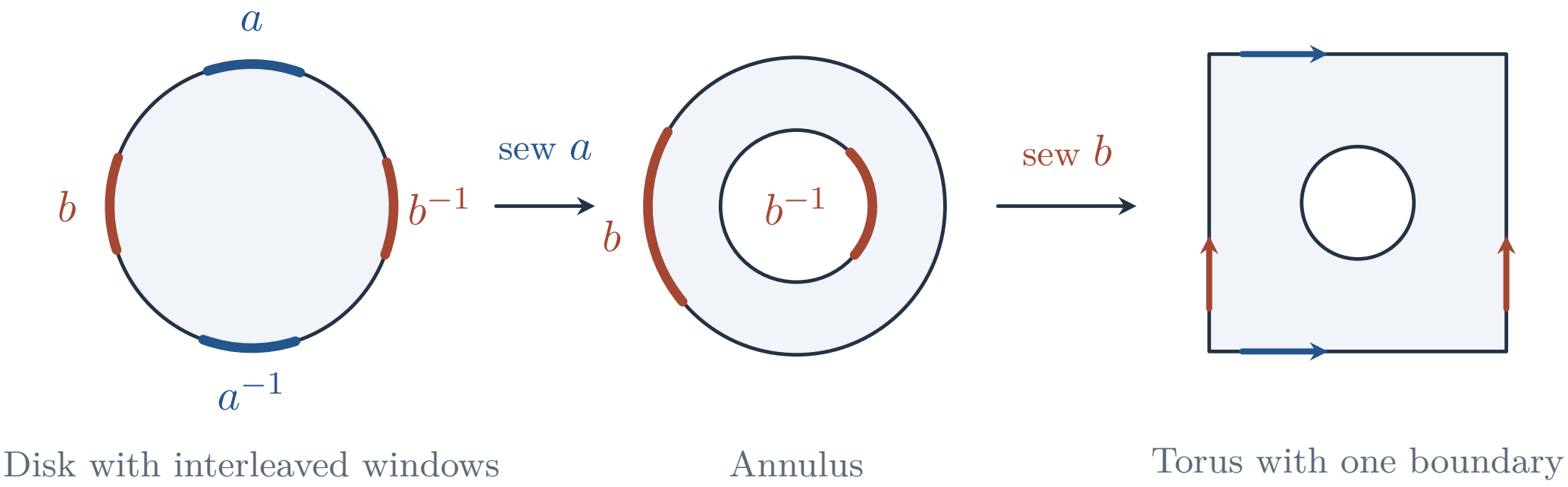

\begin{proposition}\label{prop:word}
A boundary tuple lies in $\cR_\Sigma$ if and only if its boundary words are composable and there exist loop labels $a_j,b_j$ in the isotropy group $\W(A)_x$ at the image of the root, together with transport arrows $t_k$, such that
\begin{equation}\label{eq:word}
 \prod_{j=1}^g[a_j,b_j]\ \prod_{k=1}^b t_kc_kt_k^{-1}=e_x,
 \qquad [a,b]=aba^{-1}b^{-1}.
\end{equation}
The orientation of each cut generator is chosen so that the oriented perimeter of the cut surface has this word. Empty products are units.
\end{proposition}
\begin{proof}
The construction of a cut graph can be read off from a disk model for the surface. A handle is a pair of bands attached to alternating small intervals on a boundary of a disk, as in \cref{fig:bands}. For the first band, the two attaching intervals lie on the same boundary circle. Removing their interiors leaves two boundary arcs, and the free sides of the band close each arc to a circle. The attaching intervals of the second band are then on different circles because the original order was alternating. Its two free sides join these circles to a single one. Cutting across the two bands along their co-cores undoes the two attachments. Equivalently one can cut along the two spine generators of a punctured torus. The pairs of copies of these cuts occur alternately on the disk perimeter. Traversing that perimeter reads $a,b,a^{-1},b^{-1}$ in succession. Repeating with $g$ blocks gives the first product in \eqref{eq:word}. Each band is a one-handle, so two bands reduce Euler characteristic by two, as required for a genus increase with the same number of exterior boundaries.

For additional boundary components take a tree of properly embedded cuts that connects the marked points to the root. A boundary loop occurs in the perimeter word preceded by the cut path from the root and followed by its reverse. This gives the conjugates in \eqref{eq:word}; a segment common to two root paths is repeated with the corresponding orientations in this expression. The remaining region is a disk. Its attaching map imposes exactly the single relation that its oriented perimeter word is the identity. One sees this directly by giving a presentation of the fundamental groupoid by the oriented one-cells, inverse edges and one disk relation. Collapsing the free arcs imposes the additional identity relations of the relative groupoid. This description also covers genus zero, and for $b=0$ one uses the polygon with only the paired handle edges.

A functor on the relative groupoid assigns images to all the cut paths and sends the disk word to a unit, proving necessity. Conversely the prescribed window arrows, the transports and the handle labels give a functor on the cut graph. For example the labels on a tree can be recovered by taking products of the transport arrows and their inverses. Consecutive vertices on a boundary are assigned the successive endpoints of its word. Free arcs are assigned units. The disk condition lets this functor factor through the groupoid of the surface. Apply \cref{lem:fill} to obtain the filling. Independence from the chosen cut system now follows from the characterization by functors on the intrinsic relative groupoid.
\end{proof}

% TikZ figure interleaved-sewing

% TikZ figure surface-word
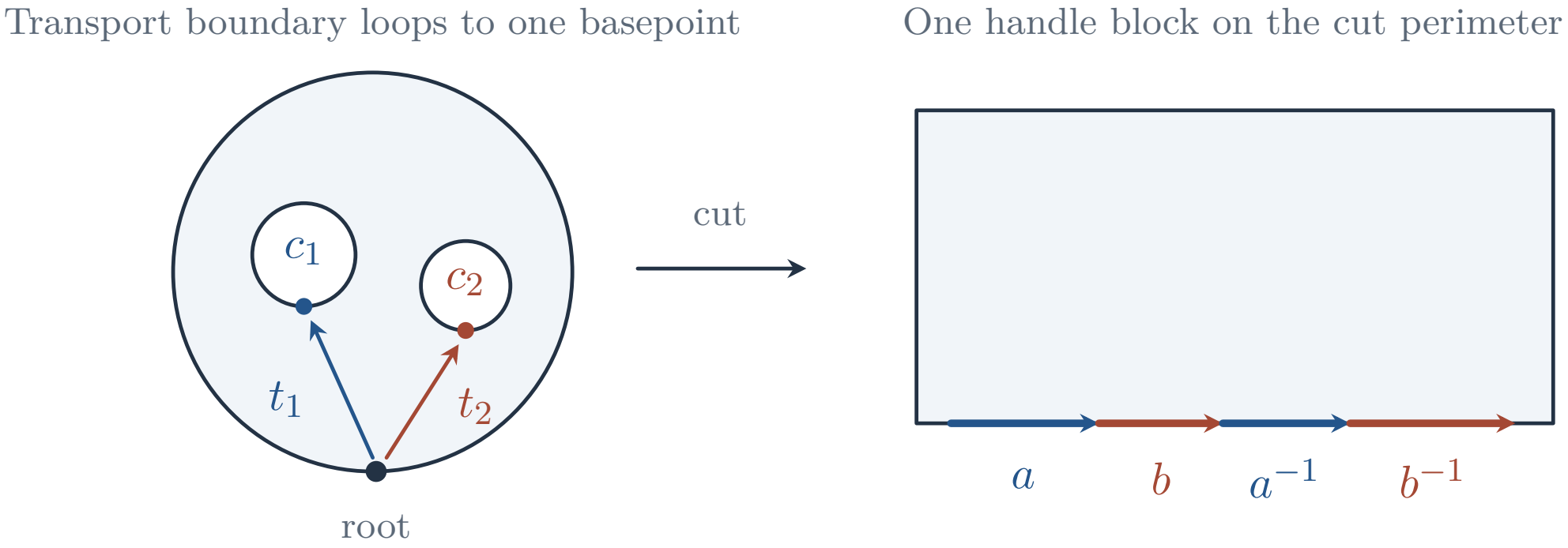
\begin{figure}[tbp]
  \centering
\begin{tikzpicture}[rsg picture]
  \path[use as bounding box] (0,0) rectangle (500,171);

  \draw[rsg surface] (115,86) circle[radius=58];
  \draw[rsg hole] (95,91) circle[radius=15];
  \draw[rsg hole] (142,82) circle[radius=13];
  \fill[rsgInk] (116,28) circle[radius=2.5pt];
  \fill[rsgBlue] (95,76) circle[radius=2pt];
  \fill[rsgRed] (142,69) circle[radius=2pt];
  \draw[rsgBlue,rsg arrow] (115,32) -- (97,72);
  \draw[rsgRed,rsg arrow] (119,32) -- (140,65);
  \node[rsgBlue] at (90,49) {\rsgmath{t_1}};
  \node[rsgRed] at (145,47) {\rsgmath{t_2}};
  \node[rsgBlue] at (95,92) {\rsgmath{c_1}};
  \node[rsgRed] at (142,83) {\rsgmath{c_2}};
  \node[rsg note] at (116,12) {root};
  \node[rsg note] at (115,158) {Transport boundary loops to one basepoint};

  \draw[rsg arrow] (192,87) -- (241,87);
  \node[rsg note] at (216,103) {cut};

  \draw[rsg surface] (273,42) rectangle (458,133);
  \foreach \start/\finish/\stroke in {283/326/rsgBlue,326/362/rsgRed,362/399/rsgBlue,399/447/rsgRed}
    \draw[\stroke,rsg arrow,line width=1.8pt] (\start,42) -- (\finish,42);
  \node[rsgBlue] at (304,26) {\rsgmath{a}};
  \node[rsgRed] at (344,26) {\rsgmath{b}};
  \node[rsgBlue] at (380,26) {\rsgmath{a^{-1}}};
  \node[rsgRed] at (423,26) {\rsgmath{b^{-1}}};
  \node[rsg note] at (365,158) {One handle block on the cut perimeter};
\end{tikzpicture}
  \caption{Two features of a cut system. Left, the paths $t_k$ move different boundary loops to a common basepoint. Right, the consecutive sides of a cut handle contribute one commutator to the disk perimeter.}\label{fig:root}
\end{figure}

For a genus-$g$ multiplication surface with one boundary component, place the root at the source of its output $w$. With the orientations of \cref{fig:disks} the exterior perimeter word is $w v^{-1}u^{-1}$. Thus, writing $K=\prod_{j=1}^g[a_j,b_j]$, the equation is $K w v^{-1}u^{-1}=e_x$. The set of products of $g$ commutators is invariant under inversion, since inversion reverses their order and changes $[a,b]$ to $[b,a]$. We obtain
\begin{equation}\label{eq:mgenus}
 w=k u v,\quad k\in\operatorname{Comm}_g(\W(A)_x),\qquad
 \operatorname{Comm}_g(H)=\left\{\prod_{j=1}^g[a_j,b_j]:a_j,b_j\in H\right\}.
\end{equation}
Here and below $u,v,w$ in a holonomy equation stand for the corresponding classes. At $g=0$ the sole value of $k$ is the identity. With just one outgoing window the exterior word is $w$, so the possible values are precisely the products of at most $g$ commutators at the output basepoint. Products of fewer than $g$ commutators are included by inserting $[e,e]$. In particular, the smallest genus realizing a based loop as the boundary of such a surface is its commutator length in the isotropy group, with infinity if no finite product works. The underlying group-theoretic interpretation of commutator length by surfaces is classical \cite{Culler}. Here it applies to the isotropy sets of the Weinstein groupoid and hence makes sense for singular quotients.

\begin{example}[The annulus]\label{ex:annulus}
Give the two boundary components of a genus-zero annulus words $u$ and $v^{-1}$ in their induced orientations. Root at the base of $u$. Equation \eqref{eq:word} reads $utv^{-1}t^{-1}=e_x$ at the base $x$ of $u$, equivalently $u=tvt^{-1}$ for some transport $t$. Thus an annulus tests conjugacy, including when $u$ and $v$ are based at different points. If one of the boundary circles is entirely free, its holonomy is the identity and the other loop must also have unit class.
\end{example}

\subsection{Sewing with prescribed seam representatives}\label{subsec:classicalseams}

Sew an outgoing window of one cut surface to an incoming window of another by their parametrizations. We allow the two windows to belong to the same component. The seam carries the same path in its common parametrization. When the two sides of the cut are read with their induced boundary orientations, the same matching condition says they carry inverse arrows. The exact use of the relation on a seam is summarized next.

\begin{theorem}\label{thm:classical}
The boundary relations $\cR_\Sigma$ form a symmetric monoidal functor from oriented open bordisms to $\Kar(\Rel)$, with interval object $(C,L_2)$. Its split form has interval object $\W(A)$. For a self-sewing, the relation on the sewn surface is the diagonal contraction over the cut seam arrow.
\end{theorem}
\begin{proof}
Suppose first that a solution exists on the sewn surface. Restrict it to the cut surfaces. The two copies of each seam match pointwise because they were restrictions of the same field. Precompose the two seam restrictions with the same endpoint-preserving reparametrization to give them sitting instants. This preserves their common arrow class. These seam classes and the prescribed exterior paths give admissible cut data by \cref{lem:fill}. Thus the exterior tuple lies in the relation obtained by eliminating the internal seam from the cut relations.

Conversely suppose there are bulk solutions on the cut surface with the prescribed exterior paths and matching seam \emph{classes}. For each seam choose one representative with sitting instants. The independent saturation supplied by \cref{lem:fill} gives new bulk solutions on the cut surfaces with that same representative on the two copies. The proof of the lemma gives product collars along these edges. With opposite boundary orientations the bundle maps on the collars therefore agree under the sewing identification. At the endpoints the sitting instants and free boundary condition make the morphisms constant. Consequently the fields glue smoothly, define an algebroid morphism by the local equations, and keep the exterior paths. This proves both ordinary composition and self-contraction. It is equivalent to the cellular van Kampen description: keep the seam edges and vertices, identify the two copies, and retain each face relation.

Independent saturation also gives $L_2^{\times n_{\rm out}}\circ\cR_\Sigma\circ L_2^{\times n_{\rm in}}=\cR_\Sigma$, as required for morphisms of the idempotent completion. The identity strip equals $L_2$ by \cref{prop:rsg}. Disjoint unions have independent solution spaces, so their exterior relations are Cartesian products and the empty union is sent to the monoidal unit. Permuting parametrized windows permutes the factors. These facts prove functoriality and monoidality.
\end{proof}

\begin{corollary}[Associativity and the relative unit]\label{cor:relassoc}
The two bracketings of $L_3$ give the same relation on three inputs and one output. Inserting $L_1$ into either input of $L_3$ gives $L_2$.
\end{corollary}
\begin{proof}
At fixed exterior paths the parenthesized products exist precisely when the three classes are composable and their ordered product is the output class. They give the same output by associativity of path concatenation modulo homotopy. A unit input is a class $e$ at the matching endpoint, so the output class equals the remaining input class. These are also obtained by sewing the two decompositions of the four-window disk or by sewing a cap to the multiplication disk, respectively.
\end{proof}

All these relational compositions project away their witnesses. For example, for exterior paths $c,c'$ with $q(c)=q(c')=h$, the set of intermediate paths in $L_2\circ L_2$ is exactly $q^{-1}(h)$. For the left bracket of a three-input multiplication the intermediate class is $q(c_1)q(c_2)$, and its path representatives again form the entire fibre. This follows immediately by fixing both exterior constraints and solving for the intermediate class. The composite $L_3\circ L_3^{\mathsf t}$ equals $L_2$, since every groupoid arrow factors as itself and a unit. Its two seam intervals separate an annulus with one fully free circle and both exterior windows on the other circle. The interleaved interval sewings in \cref{fig:bands} produce the handle relation. The Gaussian calculation in \cref{subsec:handlephase} shows what can be retained by a quantum residual state even when the exterior relation is unchanged.

\section{Formal BV--BFV kernels on surfaces}\label{sec:states}

\subsection{Superfields and the classical differential}

The Batalin--Vilkovisky (BV) formulation includes gauge parameters and variables dual to fields. To organize them, use the graded manifold $T[1]\Sigma$, whose functions are forms on $\Sigma$ and whose degree-one vector field is the de Rham differential. The target $T^*[1]M$ has coordinates $X^i$ of degree zero and odd fibre coordinates $\eta_i$ of degree one. Its degree-one symplectic form induces the Schouten bracket on multivectors, viewed as functions on the graded target. Its Hamiltonian is $\Theta=\tfrac12\pi^{ij}(X)\eta_i\eta_j$. The target Hamiltonian vector field has square zero, because applying graded Jacobi to $\{\Theta,\{\Theta,f\}\}$ expresses this square in terms of $\{\Theta,\Theta\}$, which represents $[\pi,\pi]$.

A map $T[1]\Sigma\to T^*[1]M$ is described by superfields $X_{\BV}$ and $\eta_{\BV}$. Their source $j$-form components have ghost degrees $-j$ and $1-j$, respectively. The ghost-degree-zero components are the ordinary $X$ and $\eta$ of \eqref{eq:action}. The source zero-form component of $\eta_{\BV}$ has ghost degree one and is the gauge ghost. The negative-degree coefficients are paired with fields and ghosts by the BV form. In the AKSZ action one writes \eqref{eq:action} in superfields and integrates the source two-form component. This integration over a two-dimensional source lowers the degree of the target pairing by two, giving degree $-1$. Integration over the one-dimensional boundary gives instead an even pairing of degree zero.

On the mapping space the classical differential is the sum of the source differential and the lifted target Hamiltonian vector field with their graded signs. They anticommute because they act on different arguments of the map, and each squares to zero. In the interior the BV action is its Hamiltonian. Integration by parts in the source term gives the boundary one-form, as in \eqref{eq:variation}. The induced Hamiltonian system on the boundary is called BFV, for Batalin--Fradkin--Vilkovisky. It includes the interval constraint and the gauge directions of \cref{prop:coiso}. This is the classical transgression used in the BV--BFV framework of \cite{CMRclass}.

\subsection{The master equation and finite-dimensional pushforward}

In odd Darboux coordinates $(z^i,z_i^+)$, the BV Laplacian on a half-density is the sum of the signed mixed derivatives in conjugate coordinates, with signs fixed by the odd pairing. A half-density transforms by the square root of the Berezinian. In the coordinate trivialization the mixed derivative identity is
\[
 \Delta(fg)=(\Delta f)g+(-1)^{|f|}f\Delta g+(-1)^{|f|}\{f,g\}_{\BV}.
\]
Each conjugate pair has one odd coordinate, so the square of its mixed derivative vanishes. The distinct signed summands anticommute. Therefore $\Delta^2=0$. Applying the product formula to powers of a degree-zero action gives
\[
 \Delta e^{\iu S/\hbar}=
 \left(\frac{\iu}{\hbar}\Delta S-\frac1{2\hbar^2}\{S,S\}_{\BV}\right)e^{\iu S/\hbar}.
\]
Thus $\Delta e^{\iu S/\hbar}=0$ is equivalent to the ordinary quantum master equation $\{S,S\}_{\BV}/2-\iu\hbar\Delta S=0$.

BV pushforward is integration over a Lagrangian in a residual symplectic fibre. In a product realization the total Laplacian is the sum of the base and fibre Laplacians. The base part commutes with integration. In fibre Darboux coordinates adapted to the chosen Lagrangian, the restricted fibre part is a sum of total derivatives in the Lagrangian variables. Integration by parts kills them. This gives the BV Stokes identity, valid coefficient by coefficient for the formal Gaussian integrations below. Two compatible integrations can be carried out in a common product realization. Ordinary Fubini for the coefficientwise integrations, with the graded volume factors kept in their prescribed order, gives the same pushforward. The general finite-dimensional statement, including changes of realizations, is in \cite[Section~2.2]{CMR}.

A state on a surface with boundary depends on polarized boundary fields and is a half-density in the residual variables. The quantized boundary charge is a graded operator $\Omega_\partial$. In the graph calculation its terms account for boundary contributions in the BV Stokes identity. At a fixed background we use the signs of \cite{CMWglob} and write the modified equation as $(-\iu\hbar\Delta_{\cV}+(\iu/\hbar)\Omega_\partial)Z=0$. The relative sign of the two operators is tied to the convention for the odd pairing. Globalization adds differentiation in the basepoint.

\subsection{Boundary complexes and residual fields}

Write $B_X$ for the windows with fixed position superfield $\mathbb X$, $B_E$ for those with fixed momentum superfield $\mathbb E$, and $B_0$ for the free boundary with zero tangential momentum superfield. Set $B_\eta=B_E\cup B_0$. Product collar restrictions at the endpoints define the boundary triad. The allowed $X$ fluctuations vanish along $B_X$ and the allowed $\eta$ fluctuations along $B_\eta$. The kinetic differential on both is $\dd_\Sigma$. Forms with zero pullback to the designated boundary portion give the relative de Rham complexes. The propagator construction uses the corresponding smooth collar models of these complexes.

At a constant background $x$ a minimal odd residual realization is
\begin{equation}\label{eq:res}
 \cV_{\Sigma,x}=
 H^\bullet(\Sigma,B_X)\otimes T_xM\ \oplus\
 H^\bullet(\Sigma,B_\eta)\otimes T_x^*M[1].
\end{equation}
The integration pairing is well-defined. For example, replacing an $X$ representative by the derivative of a form relative to $B_X$ changes the pairing by a boundary integral that vanishes on $B_X$ by relativity of that form and vanishes on $B_\eta$ by relativity of the other representative. Nondegeneracy is Poincar\'e--Lefschetz duality for the triad. In a triangulation, a cell relative to one portion has a transverse dual cell relative to the complementary portion. The respective boundary and coboundary matrices are adjoints under the cell pairing, with orientation signs. This gives the perfect pairing on cohomology. A position mode of source degree $j$ pairs with a momentum mode of source degree $2-j$. Their ghost degrees sum to $-j+1-(2-j)=-1$, so the pairing has degree $-1$. The basepoint $x$ parameterizes the expansions, and a degree-zero residual $X$-fluctuation remains a formal fibre direction at $x$.

A contraction of a relative complex consists of $i$, a choice of closed representatives, its cohomology projection $p$, and an operator $K$ of degree $-1$ with
\begin{equation}\label{eq:contract}
 p\circ i=\id_H,\qquad \dd K+K\dd=\id-i\circ p.
\end{equation}
Algebraically, split the complex as $H\oplus B\oplus L$, with $B=\operatorname{im}\dd$, $H$ a space of cohomology representatives, and $\dd:L\to B$ an isomorphism of degree one. Put $K|_B=(\dd|_L)^{-1}$ and $K=0$ on $H\oplus L$. Checking separately on $H,B,L$ proves \eqref{eq:contract}. The dual choice on the complementary complex gives conjugate acyclic variables. In a graph calculation $K$ must be realized by a kernel on a compactified two-point configuration space. Its exterior derivative away from the diagonal is the signed kernel of the cohomology projector, and its angular part on the blown-up diagonal has fibre integral one. These conditions express \eqref{eq:contract} at the level of kernels. The algebraic splitting establishes neither extension to the compactification nor the limiting behavior at a change of boundary condition.

\begin{lemma}\label{lem:resrank}
Suppose $\Sigma$ is connected of genus $g$ with $b\ge1$ boundary components and $B_X$ is a union of $k_X\ge1$ disjoint intervals. Then
$\dim H^1(\Sigma,B_X)=2g+b+k_X-2$. At fixed exterior pattern, adding a handle increases the dimensions of both degree-one groups in \eqref{eq:res} by two.
\end{lemma}
\begin{proof}
The pair sequence reads
\[
 0\longrightarrow H^0(\Sigma,B_X)\longrightarrow\mathbb R
 \longrightarrow\mathbb R^{k_X}\longrightarrow
 H^1(\Sigma,B_X)\longrightarrow H^1(\Sigma)\longrightarrow0,
\]
since $H^1(B_X)=0$. The degree-zero map is diagonal, hence injective with cokernel of dimension $k_X-1$. The surface retracts to a graph with $2g+b-1$ independent loops, which gives the asserted dimension. Duality gives the second group's degree-one dimension. If $B_X$ is empty the absolute group $H^1(\Sigma)$ gives the same two-mode increment directly.
\end{proof}

For example, a disk with one active $X$ interval has no degree-one residual modes. Adding a handle while leaving the exterior pattern unchanged gives two degree-one modes of each type. A strip with complementary polarizations again has no degree-one modes. Its vacuum normalization and the endpoint terms still matter for its role as an identity kernel.

\subsection{Formal coordinates and the Grothendieck connection}

Choose a formal exponential map $\varphi_x(y)$ with $\varphi_x(0)=x$ and with $y$-derivative equal to the identity at $y=0$. Its Taylor series compares functions near different expansion points, and the cotangent lift identifies the momentum components using the inverse transpose of $\partial_y\varphi_x$. The classical base-change operator is
\begin{equation}\label{eq:groth}
 D=\dd_x+R,\qquad R=-(\partial_y\varphi_x)^{-1}\dd_x\varphi_x.
\end{equation}
Indeed $D\varphi_x^i=0$ expresses that the physical point $\varphi_x(y)$ stays fixed. The square $D^2$ is a vertical vector field with two-form coefficients, annihilating all the formal coordinates $\varphi_x^i$. Invertibility of the Jacobian gives $D^2=0$, or $\dd_xR+[R,R]/2=0$. By the chain rule all jets $f(\varphi_x(y))$ are horizontal. Conversely, in coordinates the lowest fibre-degree part of $D$ is $-\dd x^i\partial_{y^i}$. The horizontality equation recursively determines every symmetric Taylor coefficient from the coefficient at $y=0$. This identifies horizontal classical sections with functions on $M$.

Use formal fields $(\widehat X,\widehat\eta)$, and let $\pi_x^\varphi$ be the formal pullback of the bivector. The two classical interactions are
\begin{equation}\label{eq:localS}
 \int_\Sigma\left(
 \tfrac12\pi_x^{\varphi,ij}(\widehat X)\widehat\eta_i\widehat\eta_j
 +R^i(x;\widehat X)\widehat\eta_i\right),
\end{equation}
in superfields. The first vertex has two outgoing momentum legs. The second has one outgoing leg and one base differential. The cotangent Hamiltonian $R^i\widehat\eta_i$ implements the change of fibre coordinates determined by \eqref{eq:groth}.

In the quantum construction the fibrewise star algebra has a connection $\mathcal D$ with inner curvature $\mathcal D^2=[F,-]_\star$. In the unscaled commutator convention the globalization theorem gives a one-form $\gamma$ and a central two-form $\omega$ solving
\begin{equation}\label{eq:quantgroth}
 F+\mathcal D\gamma+\gamma\star\gamma+\omega=0,
\end{equation}
where the factor multiplying the central term in \cite[Equation~(133) and Appendix~B]{CMWglob} is included in $\omega$. The algebraic effect is explicit: the square of $\mathcal D+[\gamma,-]_\star$ is the commutator with $F+\mathcal D\gamma+\gamma\star\gamma$. Equation \eqref{eq:quantgroth} makes this element central. In the recursive solution the leading complex is the formal resolution of \eqref{eq:groth}. In positive total fibre-and-form degree its lowest part, the Koszul complex for $-\dd x^i\partial_{y^i}$, is contracted by $-y^i\iota_{\partial_{x^i}}$ divided by that total degree. This supplies the local acyclicity used to find the flattened connection order by order. We use the existence result of formal globalization, with its chosen central normalization.

\subsection{Construction of the graph state}

First extend the fixed boundary fields into collars, then add the residual fields and choose a gauge-fixing Lagrangian in the remaining acyclic variables. The free term is the normalized Gaussian state of the kinetic action. Expand the exponential of the interactions. The boundary terms of \eqref{eq:variation}, including the Legendre term on $E$ windows, determine the linear boundary couplings. The quantum counterterms add a boundary vertex of type $\gamma(x;\widehat X)$ and a bulk vertex of type $\omega(x;\widehat X)$. They are integrated over the boundary and surface, respectively, in their corresponding source degrees. We use the coefficient and ordering conventions of \cite[Equations~(135)--(146)]{CMWglob}.

To calculate a graph, put a configuration point on the indicated source stratum for each vertex. Along every internal edge put the corresponding pullback of the propagator. At external legs insert a chosen residual representative or the boundary field. Contract the target indices against the Taylor coefficient of \eqref{eq:localS} or of the counterterm at that vertex. Integrate the top-degree part over the compactification. Each contraction contributes $\iu\hbar$ and each classical interaction $\iu/\hbar$ in the BV convention. Quantum vertices carry their indicated coefficients. Counting labelled graphs with the factorials from the interaction exponential gives a graph symmetry factor. More precisely, for given multiplicities of connected components the label assignment is the multinomial coefficient. Its factorials cancel those of the labelled expansion, leaving an exponential of connected graph weights times the free state.

Multiple boundary legs can meet at one configuration point. Composite boundary fields record coincident ends before applying $\Omega_\partial$. This is needed because a boundary-face operator can turn a product of several fields at nearby points into an insertion where the points coincide.

\subsection{Stokes' theorem and the corner correction}

\begin{definition}[Inputs for a continuum corner state]\label{def:cornerdata}
For a specified source, polarization and residual splitting we use the following hypotheses.
\begin{enumerate}
\item A propagator realizes \eqref{eq:contract} in the collar models of the complementary complexes. It extends to their compactified configuration spaces, has the normalized angular singularity on the diagonal, and has the mixed-boundary limits needed in the corner Stokes calculation. In particular the tails and heads incident to a collapsing cluster satisfy the vanishing rules on the two types of corner faces of \cite[Section~6.5.4]{CMWglob}.
\item Bulk graph integrals use a Stokes-compatible regularization. In the application of the split AKSZ theorem of \cite[Theorem~3.16]{CMWglob} we assume target unimodularity and omit tadpoles, namely edges with both ends on the same interaction vertex. For the Poisson Hamiltonian a density with $\Diver_\rho\pi=0$ kills its tadpole tensor. The omitted graphs must also be compatible with residual diagonal contractions in the chosen prescription. The alternative through one loop with a free arc is given in \cref{thm:shortloop}, under the separate ordinary-graph hypotheses there.
\item By \emph{anomaly-free bulk data} we mean that the hidden interior collision faces vanish in the sum of graphs or are canceled by specified local counterterms that preserve the master identity. Pairwise collisions encode the classical master equation. All one-edge diagonal terms must be accounted for by the regularization in item 2. The condition concerns the bulk; it places no assumption of cancellation on the endpoint defect of an interval seam.
\item The boundary counterterms from \eqref{eq:quantgroth} and the extended module of composite boundary and corner fields are defined for this propagator. We require the Stokes identities for the smooth boundary and corner faces and the corresponding Maurer--Cartan identity on the full boundary module, as in \cite[Theorems~6.6, 7.3, 7.4 and Proposition~7.5]{CMWglob}.
\end{enumerate}
\end{definition}

Appendix~C of \cite{CMWglob} gives explicit propagator formulas in its polygonal disk model, including a formula with vanishing residual cohomology. The smooth-boundary hypotheses of \cite{CMR} give a different class of propagators. On a general higher-genus source with alternating arcs, items 1--4 are hypotheses. Local charts explain the possible corner faces, while the propagator and the residual projector are global. The existence of a regularized compatible propagator on every such source and the extension of the full flatness proof to those global data require additional arguments.

Differentiating a propagator replaces it by the signed residual projector in \eqref{eq:contract}. In graphs this operation is cutting an edge into two legs decorated by dual residual representatives. Their pairing gives $\Delta_{\cV}$. In the compactification, the principal collision of two Poisson vertices joins a momentum leg at one vertex to a derivative at the other. The sum of the placements is the Jacobi tensor \eqref{eq:jacobi}. With $R$ vertices the analogous identities are $D^2=0$ and the compatibility of $D$ with the pulled-back bivector. The latter follows by differentiating the pullback while holding the physical point fixed in \eqref{eq:groth}.

% TikZ figure collision-faces
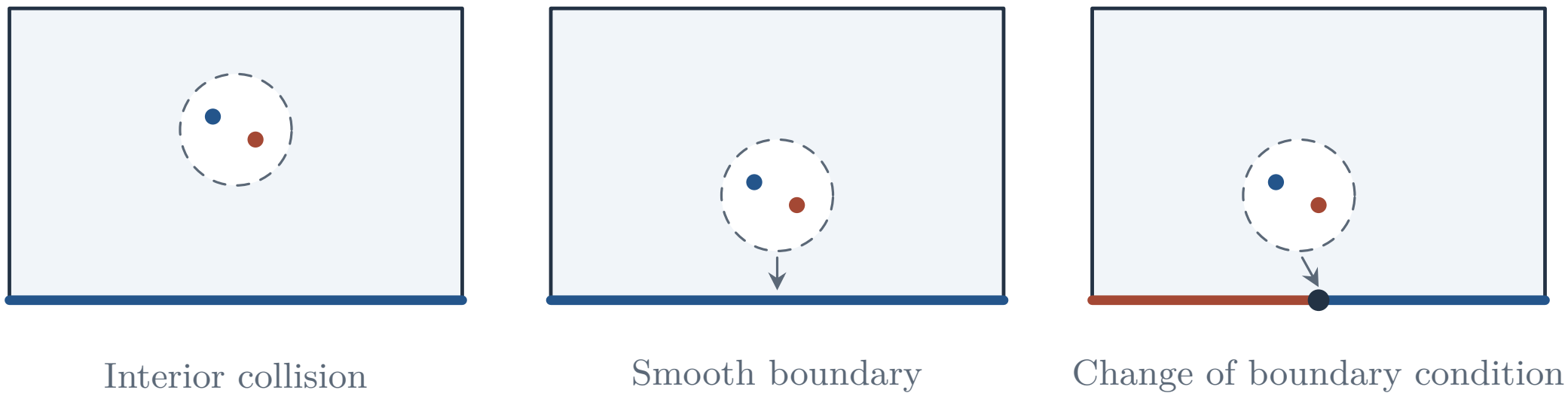
\begin{figure}[tbp]
  \centering
\begin{tikzpicture}[rsg picture]
  \path[use as bounding box] (0,0) rectangle (500,148);
  \foreach \panelstart/\panelend in {16/154,181/319,346/484}
    \draw[rsg surface] (\panelstart,34) rectangle (\panelend,123);
  \draw[rsgBlue,rsg window] (16,34) -- (154,34);
  \draw[rsgBlue,rsg window] (181,34) -- (319,34);
  \draw[rsgRed,rsg window] (346,34) -- (415,34);
  \draw[rsgBlue,rsg window] (415,34) -- (484,34);
  \fill[rsgInk] (415,34) circle[radius=2.7pt];

  \foreach \x/\y in {85/86,250/66,409/66} {
    \begin{scope}[shift={(\x,\y)}]
      \draw[rsg guide,dashed,fill=white] (0,0) circle[radius=17];
      \fill[rsgBlue] (-7,4) circle[radius=2pt];
      \fill[rsgRed] (6,-3) circle[radius=2pt];
    \end{scope}
  }
  \draw[rsg guide,rsg arrow] (250,47) -- (250,37);
  \draw[rsg guide,rsg arrow] (410,47) -- (415,38);
  \node[rsg note] at (85,11) {Interior collision};
  \node[rsg note] at (250,11) {Smooth boundary};
  \node[rsg note] at (415,11) {Change of boundary condition};
\end{tikzpicture}
  \caption{Collision faces in the graph integrals. An interior collision tests bulk identities. A smooth boundary collapse contributes to the BFV operator or to the free-boundary curvature. A collapse at a change of boundary condition has its own local corner model.}\label{fig:faces}
\end{figure}

At a polarized boundary, smooth-boundary collapses become operators in the distinguished fields. The fixed half of a conjugate pair acts by multiplication, and the other by functional differentiation with the polarization sign and a factor of $\iu\hbar$. On a free arc there is no such boundary module term. A cluster with two $R$ vertices produces the curvature $F$ on that arc. The counterterms derived from \eqref{eq:quantgroth} absorb the smooth-arc curvature, leaving endpoint contributions. This is the free-boundary and corner calculation of \cite[Sections~6--7]{CMWglob}.

We use the following precise form of that analytic input. With its anomaly-free bulk assumptions, compatible mixed-boundary propagator, counterterms and composite state space, the corrected state obeys
\begin{equation}\label{eq:cornermaster}
 \left(\dd_x-\iu\hbar\Delta_{\cV}
           +\frac{\iu}{\hbar}\Omega_{\partial}^{\rm twisted}\right)Z_\Sigma
     =\sum_C T(C)Z_\Sigma .
\end{equation}
Here $T(C)$ denotes the oriented corner insertion in this normalization. The corresponding term in the BFV charge is $-(\hbar/\iu)T(C)$, since the charge enters the differential with coefficient $\iu/\hbar$. At an $E$-free endpoint the corresponding limiting faces cancel with opposite signs. At an $X$-free endpoint the mixed propagator limit kills the edges connecting a collapsing cluster to its complement. Only entire connected graph components collapse there. Their weight factors out of the state as multiplication by an endpoint evaluation, which accounts for the form of $T(C)$. The local cancellation and the flatness of the extended module follow from \cite[Theorems~6.6, 7.3 and~7.4]{CMWglob}. The extended boundary differential is
\begin{equation}\label{eq:extended}
 D_\partial=\dd_x+\frac{\iu}{\hbar}\Omega_{\partial}^{\rm twisted}
                            -\sum_C T(C).
\end{equation}
Its square vanishes by the corner flatness theorem. Merely rewriting \eqref{eq:cornermaster} would give closedness of a particular state, while flatness is an identity on the full extended module.

\begin{proposition}[Conditional continuum master identity]\label{thm:states}
Under \cref{def:cornerdata}, the corrected surface kernel obeys
\begin{equation}\label{eq:mdqme}
 (D_\partial-\iu\hbar\Delta_{\cV})Z_\Sigma=0,\qquad
 (D_\partial-\iu\hbar\Delta_{\cV})^2=0 .
\end{equation}
The implication holds for every fixed genus in which the input data are supplied.
\end{proposition}
\begin{proof}
Move the right side of \eqref{eq:cornermaster} to the left using \eqref{eq:extended}. In a trivialization preserving the residual pairing, the residual Laplacian anticommutes with differentiation in $x$ and with the graded boundary operators acting on the separate boundary factor. The remaining squares vanish by the BV identity and by boundary flatness, respectively. Contributions at distinct boundary components sum with their boundary orientations. The genus only enters the implication through the data in \cref{def:cornerdata}, including the global residual projector and the values of the graph integrals.
\end{proof}

For the multiplication disk take $E,E$ on the inputs and $X$ on the output, with intervening free arcs. For the strip take complementary polarizations. These names refer to the classical boundary relations in \cref{prop:rsg}. The observable product of \cref{sec:disk} uses the all-free disk instead. Equating their classes by sewing requires the interval comparisons below.

\section{Sewing, the handle operator and coherence}\label{sec:sewing}

\subsection{Pairing complementary polarizations}

A quantum state on a cut surface belongs to the tensor product of its exterior boundary module, the two seam boundary modules and the residual half-densities. The two seam copies have opposite orientations. Choose the $X$ polarization on one and the $E$ polarization on the other. Since the two primitive one-forms differ by the differential of $\int_J\mathbb E_i\mathbb X^i$, the Fourier pairing on a circle $J$ uses the kernel
\begin{equation}\label{eq:fourier}
 K_J(\mathbb X,\mathbb E)
   =\exp\!\left(\frac{\iu}{\hbar}\int_J\mathbb E_i\mathbb X^i\right),
\end{equation}
with the sign fixed by the orientation of the side in position polarization. This is a formal boundary contraction, defined by the Gaussian graph pairing, with dual composite fields and normalizations in the smooth-seam theorem of Cattaneo--Mnev--Reshetikhin \cite[Sections~2.4.4, 3.6, 4 and Appendix~D]{CMR}.

The elementary reason for duality can already be seen in a finite set of modes. Differentiating the kernel in an $X$ variable produces its conjugate $E$ variable times $\iu/\hbar$. Integration by parts then sends an $X$ derivative on the first factor to multiplication by that $E$ variable on the second, with the dual sign. The analogous calculation interchanges multiplication by $X$ and differentiation in $E$. Thus the pairing intertwines the two signed representations of the linear canonical algebra. Orientation reversal uses the graded dual action on boundary charges. For homogeneous states $u,v$ and the signed seam differentials $d_J,d_{\bar J}$ the cochain pairing identity is
\begin{equation}\label{eq:duality}
 \langle d_Ju,v\rangle_J+(-1)^{|u|}\langle u,d_{\bar J}v\rangle_J=0.
\end{equation}
For the nonlinear BFV operators this identity is part of the compatible smooth-seam package and uses the boundary graph pairing. The finite-mode calculation explains the signs and the leading pairing without making an assertion about unsmeared endpoint products.

There are two reductions in sewing. The boundary Fourier pairing eliminates the two copies of the seam boundary fields. The resulting half-density still lives on a realization of the cut residual fields. A BV pushforward $P_*$ then eliminates the acyclic residual pairs of that realization to give a half-density on the residual space of the glued surface. These steps appear already in the free theory. They remain distinct for nonlinear interactions because contracting a graph along the seam can change its internal edges, while eliminating an acyclic residual pair changes the choice of representatives of its residual legs.

\begin{definition}\label{def:admissible}
An admissible smooth seam has product collars, complementary polarizations, a common formal background, the duality \eqref{eq:duality}, a common normalization of the free half-densities, and a BV pushforward from a sufficiently large cut residual realization to one for the sewn surface. If exterior windows carry corner modules, we require the contraction and the residual pushforward to commute with their signed operators and to use the same counterterm normalization on the exterior. To compare with a direct graph state we additionally require compatible cut and sewn propagators and regularizations for the smooth BF-like graph comparison.
\end{definition}

The published smooth-boundary theorem supplies the package in its setting. The last requirement in \cref{def:admissible} states how to use that package with unsewn alternating corners. In cochain computations it is the fact that a contraction on the circle factor has degree zero and acts as the identity on independent exterior variables. Comparison of a particular analytic realization to the direct alternating-boundary graph state may additionally require compatible propagators and regularizations on the whole surface.

\subsection{What happens to the residual fields under a cut}

A cellular model separates topological matching from the choice of gauge. Let $J$ be an interior two-sided circle and let $\widetilde\Sigma$ be the cut surface. Use matching cells on the two sides, and take $B$ to be an exterior boundary portion disjoint from the cut. Write $r_+,r_-$ for restriction to the two copies, identified using the seam parametrization. Before imposing complementary polarizations there is a short exact sequence
\begin{equation}\label{eq:mv}
 0\longrightarrow C^\bullet(\Sigma,B)
 \longrightarrow C^\bullet(\widetilde\Sigma,B)
 \xrightarrow{\,r_+-r_-\,} C^\bullet(J)
 \longrightarrow0 .
\end{equation}
Here $C^\bullet$ denotes cellular cochains over $\mathbb R$. To prove exactness, observe that an assignment of cochain values to the cut cells descends exactly when the two values on each pair of identified cells agree. The difference map is surjective in every degree by choosing values on just one copy of each seam cell. Both restriction maps commute with the coboundary, because the copies of the seam are subcomplexes. This gives \eqref{eq:mv}. Equivalently the complex on the uncut surface is represented by the shifted mapping cone of $r_+-r_-$. For a degreewise surjective map $f:U^\bullet\to V^\bullet$, the shifted cone has degree-$n$ variables $(u,v)\in U^n\oplus V^{n-1}$ and differential $(\dd u,f(u)-\dd v)$. The inclusion of $\ker f$ sends $u$ to $(u,0)$. The quotient by this inclusion is $V^n\oplus V^{n-1}$ with differential $(\dd w,w-\dd v)$ and contracting homotopy $(w,v)\mapsto(v,0)$. Indeed the sum of their two composites is $(w,v)$. This proves the quasi-isomorphism with the kernel and explains the use of the cone before choosing residual representatives.

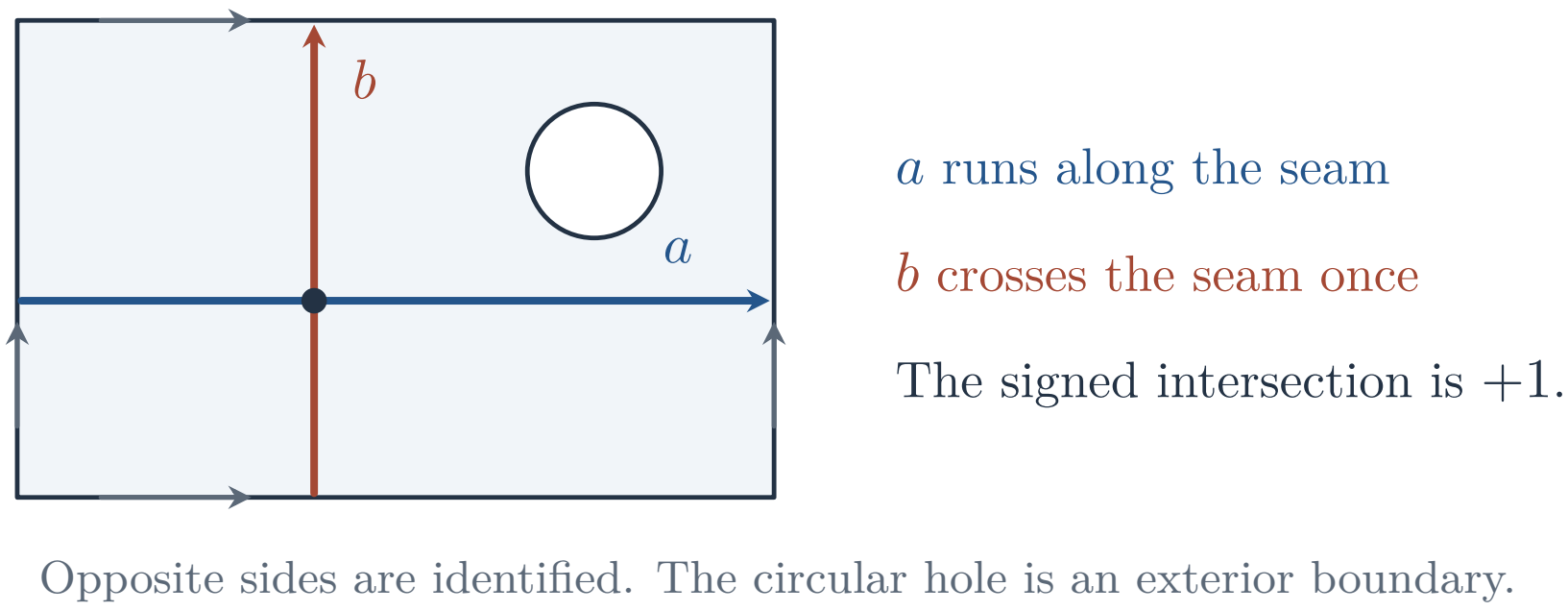
\begin{figure}[tbp]
  \centering
\begin{tikzpicture}[rsg picture]
  \path[use as bounding box] (0,0) rectangle (500,156);
  \draw[rsg surface] (68,28) rectangle (249,142);
  \draw[rsg hole] (206,106) circle[radius=16];
  \foreach \y in {28,142}
    \draw[rsgMuted,rsg arrow] (88,\y) -- (124,\y);
  \foreach \x in {68,249}
    \draw[rsgMuted,rsg arrow] (\x,45) -- (\x,70);
  \draw[rsgBlue,rsg arrow,line width=1.5pt] (69,75) -- (248,75);
  \draw[rsgRed,rsg arrow,line width=1.5pt] (139,29) -- (139,141);
  \fill[rsgInk] (139,75) circle[radius=2.5pt];
  \node[rsgBlue] at (226,87) {\rsgmath{a}};
  \node[rsgRed] at (151,128) {\rsgmath{b}};

  \node[rsgBlue,anchor=west] at (273,106) {\rsgmath{a} runs along the seam};
  \node[rsgRed,anchor=west] at (273,82) {\rsgmath{b} crosses the seam once};
  \node[anchor=west] at (273,55) {The signed intersection is \rsgmath{+1}.};
  \node[rsg note] at (250,8)
    {Opposite sides are identified. The circular hole is an exterior boundary.};
\end{tikzpicture}
  \caption{The two handle cycles in the square model of a punctured torus. The blue cycle goes along the chosen seam and the red cycle crosses it once. Their intersection gives the contribution of this handle to the degree-one pairing.}\label{fig:cycles}
\end{figure}

If the cut is nonseparating and $B=\varnothing$, the cut surface is connected. The two restrictions of its constant function to $J$ agree, so the $H^0$ difference vanishes. Exactness injects $H^0(J)$ into $H^1(\Sigma)$. In a collar $(-\varepsilon,\varepsilon)\times J$ this class can be represented by a closed form $f(s)\dd s$ supported in the collar, where $\int f(s)\dd s=1$. It integrates to one along a crossing curve and zero along the seam. Cutting the collar makes this form exact, with primitives whose restrictions differ by one. This realizes the connecting homomorphism explicitly. The long exact sequence gives
\[
 0\longrightarrow H^0(J)\longrightarrow H^1(\Sigma)
 \longrightarrow \ker\!\left(H^1(\widetilde\Sigma)\to H^1(J)\right)
 \longrightarrow0.
\]
When there is exterior boundary, $H^2(\Sigma)=0$ makes the restriction difference onto $H^1(J)$ surjective. A second independent class has nonzero integral along $J$. For example, take the degree-one class dual to a curve crossing $J$ once. The connecting class described above integrates to zero along $J$. The seam and crossing cycles intersect once, as shown in \cref{fig:cycles}. They admit degree-one dual forms supported in the handle interior if the exterior boundary is fixed. This is the topological origin of the conjugate residual pairs. On a closed source the $H^2$ term must be retained in the same long exact sequence.

% TikZ figure handle-cycles

The sequence \eqref{eq:mv} uses matching rather than complementary conditions on the cut. In the quantum construction one uses complementary boundary variables before Fourier contraction. After contracting, the first linear constraint is again equality of the two restrictions. It is therefore the kernel or cone in \eqref{eq:mv}, with the two complementary relative complexes paired by integration, that guides the choice of enlarged residual model. The propagator gluing theorem matches that model and projects onto a preferred residual space. The rank statement of \cref{lem:resrank} shows that setting all seam zero modes to zero before contraction would in general give the wrong residual complex.

\subsection{The smooth handle operator}

Let $\operatorname{Contr}_J$ denote contraction of the two closed seam factors. For a self-sewing one may implement it by inserting a cylinder. Cut the surface along $J$, and glue the two ends of a cylinder to the two new boundary components. Inserting this cylinder gives a surface diffeomorphic to the original by changing the width of a collar of $J$. In the sewing formula this turns self-sewing into a gluing of two surfaces along a disjoint union of smooth circles. With the normalized cylinder state it represents the contraction of the two dual circle factors. If a residual model for the cylinder is retained, its variables are included in the following pushforward.

% TikZ figure circle-sewing
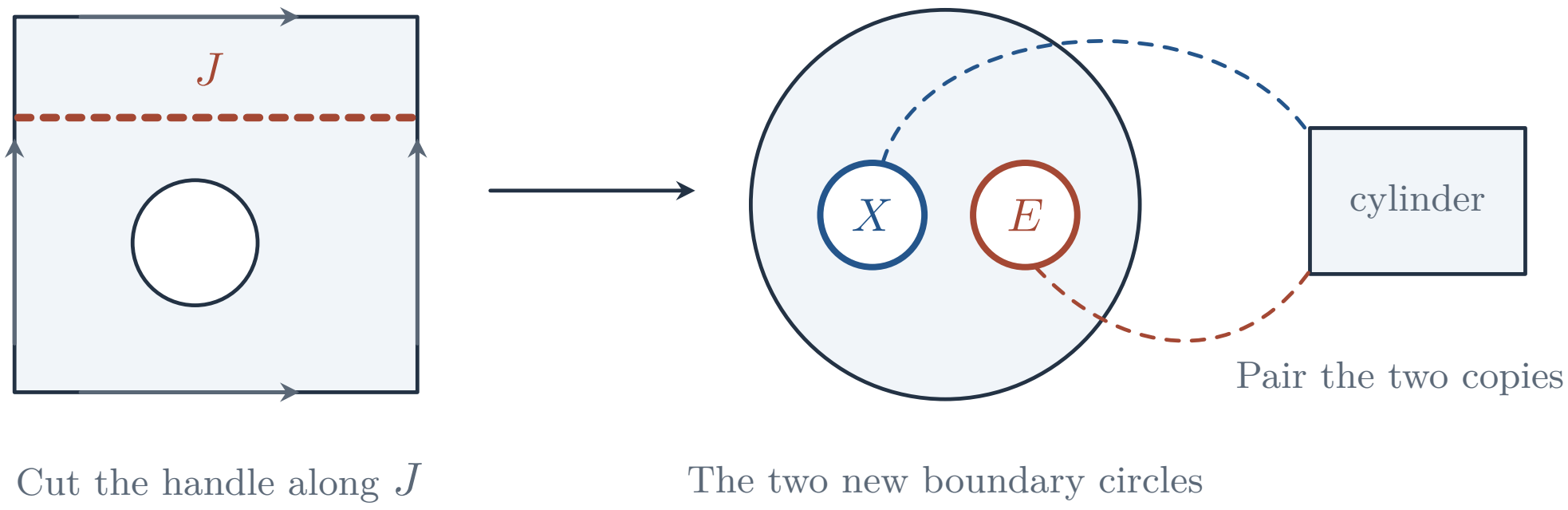
\begin{figure}[tbp]
  \centering
\begin{tikzpicture}[rsg picture]
  \path[use as bounding box] (0,0) rectangle (500,168);
  \draw[rsg surface] (32,38) rectangle (148,146);
  \draw[rsg hole] (84,81) circle[radius=18];
  \foreach \y in {38,146}
    \draw[rsgMuted,rsg arrow] (51,\y) -- (114,\y);
  \foreach \x in {32,148}
    \draw[rsgMuted,rsg arrow] (\x,52) -- (\x,111);
  \draw[rsgRed,dashed,line width=1.8pt] (33,117) -- (147,117);
  \node[rsgRed] at (88,131) {\rsgmath{J}};
  \node[rsg note] at (91,12) {Cut the handle along \rsgmath{J}};
  \draw[rsg arrow] (169,96) -- (228,96);

  \draw[rsg surface] (300,92) circle[radius=56];
  \draw[rsgBlue,rsg hole,line width=1.5pt] (279,89) circle[radius=15];
  \draw[rsgRed,rsg hole,line width=1.5pt] (323,89) circle[radius=15];
  \node[rsgBlue] at (279,89) {\rsgmath{X}};
  \node[rsgRed] at (323,89) {\rsgmath{E}};
  \node[rsg note] at (300,12) {The two new boundary circles};

  \draw[rsg surface] (405,72) rectangle (467,114);
  \node[rsg note] at (436,93) {cylinder};
  \draw[rsgBlue,dashed] (282,104) .. controls (294,145) and (377,153) .. (405,112);
  \draw[rsgRed,dashed] (326,74) .. controls (349,49) and (384,43) .. (405,73);
  \node[rsg note] at (431,42) {Pair the two copies};
\end{tikzpicture}
  \caption{A nonseparating circle cut on a once-punctured torus. The top and bottom sides of the square are identified, as are the left and right sides. Cutting along $J$ gives the genus-zero surface in the middle, with two new boundary circles. Complementary polarizations allow their pairing, shown with an intervening cylinder.}\label{fig:circle}
\end{figure}

\begin{proposition}[Conditional smooth handle contraction]\label{thm:smooth}
Under \cref{def:admissible} and the master-equation hypotheses of \cref{thm:states}, the smooth handle contraction
\begin{equation}\label{eq:self}
 Z^{\rm sew}_\Sigma=P_*\operatorname{Contr}_J Z_{\widetilde\Sigma}
\end{equation}
is closed for the combined exterior-boundary and sewn-residual differential. With the propagator and residual comparison of the smooth BF-like sewing theorem it is the state of the sewn surface in the glued gauge. For $g$ disjoint handle cuts with connected genus-zero complement, one obtains
\begin{equation}\label{eq:iter}
 Z^{\rm sew}_{\Sigma_{g,b}}=
    P_*\operatorname{Contr}_{J_1}\cdots\operatorname{Contr}_{J_g}
                            Z_{\Sigma_{0,b+2g}}.
\end{equation}
For the fixed cut system and compatible enlargements, the cohomology class is independent of the order of the contractions.
\end{proposition}
\begin{proof}
On the cut state, decompose the total differential into the exterior differential, the signed operators on the two copies of the seam, and the residual Laplacian. Apply the contraction to the cut master equation. The two seam terms cancel by \eqref{eq:duality}. For a varying formal background the identity uses the same $x$ on the two sides and the graded Leibniz rule for its covariant pairing. The exterior boundary operator passes through the contraction by \cref{def:admissible}. Applying BV Stokes to the remaining residual term gives
\[
 (D_{\rm ext}-\iu\hbar\Delta_{\rm sewn})\,
        P_*\operatorname{Contr}_J Z
  =P_*\operatorname{Contr}_J
        (D_{\rm cut}-\iu\hbar\Delta_{\rm cut})Z ,
\]
where $D_{\rm cut}$ includes both seam differentials. This proves closedness and also shows that a coboundary on the cut side is sent to a coboundary on the sewn side.

The identification with the sewn state uses the smooth-seam graph comparison. At the level of an edge joining opposite sides, the paired boundary legs concatenate the propagators from its endpoints to the seam. Its elementary contribution is the integral over $J$ of the two propagators, with the sign of the seam pairing. There are also projector terms when an edge stays on one side but its residual endpoints change under the matching. The construction in \cite[Appendix~D]{CMR} sums these terms and gives the propagator of the glued realization. Its proof checks the diagonal normalization and the cohomology projector equation \eqref{eq:contract} for the sewn complex. Wick contractions after the boundary pairing therefore give the corresponding terms of the graph expansion in that realization. The free half-density normalization and the projection of the residual modes follow from the free sewing rule. This is the analytic sewing theorem used in the second assertion. The cylinder realization gives the same formula when the cut is nonseparating.

For several disjoint cuts, contractions are degree-zero maps on independent boundary variables. Their order can therefore be exchanged. Choose a common enlarged residual model and compatible fibre splittings. The total projection can be taken once at the end by BV Fubini, giving \eqref{eq:iter}. Changing the compatible model is governed by the residual comparison in the sewing theorem, which induces the same class. This proof makes no comparison between two different cut systems that involve endpoint moves.
\end{proof}

\subsection{The interval seam and its endpoint equation}\label{subsec:interval}

In a cut along an interval, each of its endpoints is on the free boundary. The cut surface has two copies of this endpoint, each with an extension of the boundary module. Pairing only the fields in the interior of the interval does not tell us how those modules pair. The analogous classically allowed cut with interleaved intervals in \cref{fig:bands} is another presentation of a handle of \eqref{eq:self}, so this comparison enters the higher-genus question directly.

% TikZ figure interval-endpoints
\begin{figure}[tbp]
  \centering
\begin{tikzpicture}[rsg picture]
  \path[use as bounding box] (0,0) rectangle (500,144);
  \draw[rsg surface] (57,31) rectangle (194,123);
  \draw[rsg surface] (305,31) rectangle (442,123);
  \draw[rsgBlue,rsg window] (194,31) -- (194,123);
  \draw[rsgRed,rsg window] (305,31) -- (305,123);
  \foreach \x in {194,305}
    \fill[rsgInk] (\x,31) circle[radius=3pt] (\x,123) circle[radius=3pt];
  \draw[rsgMuted,rsg arrow] (206,77) -- (294,77);
  \node at (250,92) {pair \rsgmath{X} and \rsgmath{E}};
  \foreach \y in {31,123}
    \draw[rsg guide,dashed] (198,\y) -- (301,\y);
  \node[rsg note] at (250,134) {upper endpoints};
  \node[rsg note] at (250,16) {lower endpoints};
  \node[rsg note] at (124,49) {free boundary};
  \node[rsg note] at (376,49) {free boundary};
\end{tikzpicture}
  \caption{Complementary polarized windows on the two sides of an interval seam. The horizontal dashed lines mark the endpoint pairs that must also be contracted. These points are the interfaces between the polarized windows and the free boundary.}\label{fig:endpoints}
\end{figure}
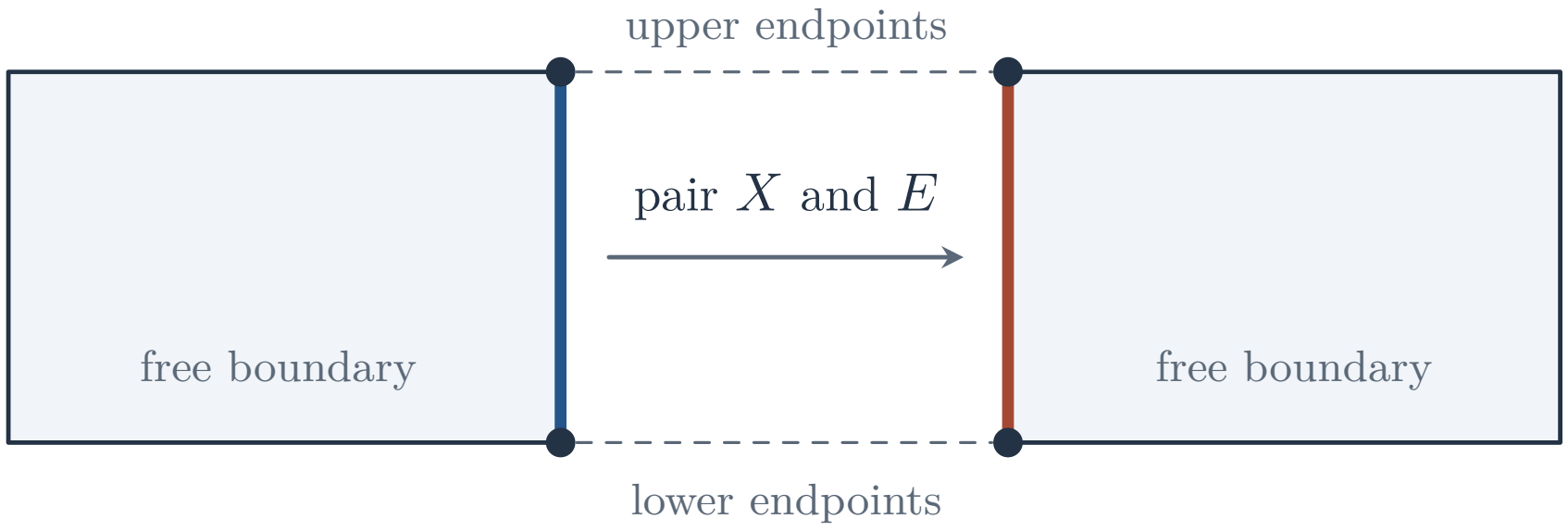

Even in the kinetic formula the importance of endpoints can be seen by applying the source de Rham differential to the Fourier generator. With the graded product convention for the superfields, integration by parts on the oriented interval takes the form
\[
 \int_I \dd_I(\mathbb E_i\mathbb X^i)^{(0)}
 = (\mathbb E_i\mathbb X^i)^{(0)}\big|_{\partial_+ I}
      -(\mathbb E_i\mathbb X^i)^{(0)}\big|_{\partial_- I}.
\]
The superscript $(0)$ denotes the source zero-form component evaluated at an endpoint. The corresponding integral on a circle is zero. The free boundary condition sets the pullback of the momentum superfield to zero on the free arcs. The quantum operators in \eqref{eq:extended} can also contain composites at the endpoints. Hence classical vanishing alone does not determine the signed limits of the quantum terms. At a given cut one must include the effect of its corner multipliers on both sides of the seam pairing and the endpoint terms coming from the boundary operators when integrating by parts.

Let $d_{\rm cut}$ and $d_{\rm sewn}$ denote the full differentials of the complexes at the cut and after sewing. An interval contraction includes the Fourier pairing, the residual pushforward, and whatever endpoint pairing is chosen. If $\mathcal C_I$ denotes a proposed degree-zero contraction, its defect is the degree-one map
\begin{equation}\label{eq:defect}
 \mathcal A_I=d_{\rm sewn}\mathcal C_I-\mathcal C_I d_{\rm cut}.
\end{equation}
Once the duality in the interior of the interval has been verified and the residual pushforward commutes with the Laplacian, the remaining defect is supported at the endpoints. To verify support, test the pairing with boundary insertions supported in an open subinterval away from either endpoint. Integrations by parts then have no boundary terms and the local smooth pairing gives cancellation there. Thus the terms unseen by these tests are the endpoint action and collision terms, including the multiplier terms from \eqref{eq:extended}.

\begin{proposition}[Filtered endpoint equation]\label{prop:defect}
The defect satisfies $d_{\rm sewn}\mathcal A_I+\mathcal A_I d_{\rm cut}=0$. Fix a filtration preserved by the differentials and fix a leading Fourier pairing. Suppose $\mathcal C_I$ is constructed through order $N-1$ and its first remaining defect has degree $N$ in the filtration. Its order-$N$ coefficient is a degree-one cocycle in the associated graded map complex. A permitted order-$N$ correction exists precisely when this cocycle is exact in the complex of permitted corrections and defects, assuming that complex is preserved by the map differential.
\end{proposition}
\begin{proof}
For a homogeneous map $F$ use the map differential $\delta F=d_{\rm sewn}F-(-1)^{|F|}Fd_{\rm cut}$. By expanding $\delta^2 F$, the two cross terms cancel and the other terms vanish by the squares of the two state differentials. This proves $\delta\mathcal A_I=0$. At leading remaining order, only the induced graded differential $\delta_0$ acts on the coefficient of the defect. A correction $C_N$ modifies that coefficient by $\delta_0 C_N$. Thus a correction exists exactly when the negative of the coefficient is a coboundary among the allowed corrections. The condition that the leading Fourier pairing is fixed prevents replacing the entire proposed pairing by zero. The support and allowed normalizations are part of the endpoint problem.
\end{proof}

For example, with $d_{\rm cut}=d_{{\rm cut},0}+\nu d_{{\rm cut},1}+\cdots$ and analogous notation for the sewn complex, the first comparison equation, when the zeroth-order pairing $C_0$ is a cochain map, is
\begin{equation}\label{eq:firstdefect}
 d_{{\rm sewn},0} C_1-C_1d_{{\rm cut},0}
   = C_0d_{{\rm cut},1}-d_{{\rm sewn},1}C_0 .
\end{equation}
Multiplying out $d_{\rm sewn}(C_0+\nu C_1)-(C_0+\nu C_1)d_{\rm cut}$ proves this formula. It distinguishes the concrete first obstruction from the unfiltered identity $\mathcal A_I=\delta\mathcal C_I$, which is tautologically exact in the unrestricted map complex. In higher orders the terms already chosen give additional known inhomogeneous terms.

\begin{corollary}[Conditional open representation]\label{cor:quantumrep}
Suppose the interval contractions are cochain maps, compare to direct states for each sewn surface, and have coherent comparison maps for changes of cut system. Then on cohomology the strip and disk kernels obey the open bordism composition laws, and higher-genus kernels are their sewn surface operations. In particular the two parenthesizations of multiplication agree and the relative unit is the strip class.
\end{corollary}
\begin{proof}
With a cochain pairing, replacing a representative by a coboundary changes its sewn value by a coboundary. By the comparison assumption a cut decomposition therefore represents the direct class of the glued surface. Applying this first to two consecutive strips gives the direct strip class. The two bracketings of a product give the same four-window disk, hence the same class. Gluing a unit disk to either input of a multiplication disk gives the strip. The same argument applies to a positive-genus surface after either a set of interval cuts or a set of smooth circle cuts. The coherence assumption identifies the comparison maps for such decompositions, so iterated sewing yields the same operation on the assigned cohomology classes.
\end{proof}

The individual corner master equation supplies the complexes and their closed states. It does not prove \eqref{eq:firstdefect} for a proposed interval pairing, nor the comparison with a direct sewn state. This is the additional problem in the nonconstant extension of the original alternating-disk construction. In particular moving a seam past a handle compares cuts with endpoints, so the order-independence for disjoint circle contractions in \cref{thm:smooth} does not establish that move.

\subsection{The first interaction on a finite-mode interval}\label{subsec:intervalmodel}

Take base-form degree zero at a fixed formal background and write $\lambda\pi$ for the interaction. The globalized multiplier $T(C)$ has base-form degree one because each connected contribution contains one $R$ or one $\gamma$ vertex \cite[Section~6.5.4]{CMWglob}. It acts by zero on the quotient by positive base-form degree. We calculate the ordering correction and endpoint condition in that quotient. The filtration is by $\lambda$, independent of the formal parameter $\nu=\iu\hbar$.

Use the oriented interval $0\leq t\leq1$. For context on other interval discretizations see \cite{BS}. At cutoff $N\geq1$ let the position and momentum source spaces be the subcomplexes
\begin{equation}\label{eq:boundarymodes}
\begin{array}{ll}
 U^0=\mathbb R[t]_{\leq N},&
 U^1=\mathbb R[t]_{\leq N-1}\,\dd t,\\[2pt]
 V^0=t(1-t)\mathbb R[t]_{\leq N-1},&
 V^1=\mathbb R[t]_{\leq N}\,\dd t .
\end{array}
\end{equation}
Writing $\mathbb X=q+\dd t\,\xi$ and $\mathbb E=c+\dd t\,a$ with $\dd t$ on the left, the coefficients $q,\xi,c,a$ belong to $U^0,U^1/\dd t,V^0,V^1/\dd t$ respectively and have ghost numbers $0,-1,1,0$. Target indices are suppressed. The ghost $c$ vanishes at both endpoints. Differentiation preserves the two complexes in \eqref{eq:boundarymodes}. The integration pairing between $U^0$ and $V^1$ is nondegenerate by the polynomial $L^2$ pairing. The one between $U^1$ and $V^0$ uses the positive weight $t(1-t)$ on the interior and is likewise nondegenerate. Denote the scalar bases of $U^0$ and $U^1/\dd t$ by $u_\alpha$ and $w_\beta$, with integral duals $v^\alpha$ and $h^\beta$ in $V^1/\dd t$ and $V^0$. Put
\begin{equation}\label{eq:boundarytraces}
 K_{0,N}(t)=\sum_\alpha u_\alpha(t)v^\alpha(t),\qquad
 K_{1,N}(t)=\sum_\beta w_\beta(t)h^\beta(t).
\end{equation}
These functions are independent of the two basis choices.

In the paired mode coordinates the even bracket is chosen by $[P,Q]_{\rm gr}=\nu$ after quantization, with $Q$ denoting the position coordinates and $P$ their dual momentum coordinates. The ordered coordinate expression for the Fourier generator is $\int_I (a_i q^i+\xi^i c_i)\,\dd t$. The kinetic and interaction symbols are
\begin{align}
 S_{I,0}&=-\int_I c_i\partial_t q^i\,\dd t,\label{eq:kinfinite}\\
 S_{I,1}&=\int_I\left(\pi^{ij}(q)a_i c_j
                +\tfrac12\partial_k\pi^{ij}(q)\xi^k c_i c_j\right)\dd t .
 \label{eq:poifinite}
\end{align}
We include the constant background in $q$ and take the Taylor series of $\pi$ there. These symbols are obtained by taking the source one-form parts of $\mathbb E_i\dd_I\mathbb X^i$ and $\frac12\pi^{ij}(\mathbb X)\mathbb E_i\mathbb E_j$, with the stated order of $\dd t$. Products in the integral are ordinary products of fields. The spaces in \eqref{eq:boundarymodes} only restrict the individual fields.

Let $\operatorname{Op}_X^{\rm W}$ be the graded Weyl representation. Let $\operatorname{Op}_X^{\rm n}$ put position coordinates to the left and momentum coordinates to the right as $\nu$ times left derivatives. Define the momentum module as the continuous graded dual in the formal position variables, degree by degree, using the algebraic Fourier pairing. Its basic functionals pair with Taylor coefficients at the origin and their exterior-algebra analogues for the odd modes. Integrating against the formal Fourier generator identifies these functionals with the corresponding momentum variables and derivatives. One may work over $\mathbb R((\nu))$ for this identification. The pairing itself is evaluation with the graded tensor sign. On the oppositely oriented interval we take the graded transpose differential, equivalently the Weyl quantization transported by this Fourier generator.

\begin{proposition}[First-order finite-mode charge and its dual]\label{prop:intervalmodel}
Set $D_X=\nu^{-1}\operatorname{Op}_X^{\rm W}(S_{I,0}+\lambda S_{I,1})$ and let $D_E$ be its signed Fourier dual. Both square to zero modulo $\lambda^2$. Their Fourier evaluation is a degree-zero cochain pairing modulo $\lambda^2$. In position normal order the same differential is obtained by adding to $\nu^{-1}\operatorname{Op}_X^{\rm n}(S_{I,0}+\lambda S_{I,1})$ the operator
\begin{equation}\label{eq:normal-correction}
 \frac{\lambda}{2}\operatorname{Op}_X^{\rm n}\!
 \left(\int_I (K_{0,N}-K_{1,N})(t)\,
          \partial_i\pi^{ij}(q(t))\,c_j(t)\,\dd t\right).
\end{equation}
Its symbol in the divided charge has prefactor $\lambda/2$. In position representation it is of order $\lambda\nu$ because each remaining $c$ is represented by $\nu$ times a left derivative in $\xi$. The bare normal-ordered operator has a pairing defect equal to minus the insertion of \eqref{eq:normal-correction} against the fixed Weyl-ordered dual. For a flat target density with $\partial_i\pi^{ij}=0$ the correction vanishes for every cutoff.
\end{proposition}
\begin{proof}
The Hamiltonian vector field of $S_{I,0}$ has $Q_0q=Q_0c=0$ and $Q_0\xi=-\partial_t q$, $Q_0a=-\partial_t c$. Integration by parts here has zero end term because $c(0)=c(1)=0$. The variations lie in the finite-mode spaces by \eqref{eq:boundarymodes}, so this is also the Hamiltonian vector field of the restriction of $S_{I,0}$. It squares to zero, and $\{S_{I,0},S_{I,0}\}=0$ since the bracket pairs $q$ with $a$ and $\xi$ with $c$. Applying $Q_0$ to \eqref{eq:poifinite} gives
\[
 Q_0 S_{I,1}
 =-\int_I\left(\pi^{ij}(q)\partial_t c_i\,c_j
        +\tfrac12\partial_k\pi^{ij}(q)\partial_t q^k\,c_i c_j\right)\dd t
 =-\tfrac12\left[\pi^{ij}(q)c_i c_j\right]_0^1=0 .
\]
Here the two terms obtained by differentiating $c_i c_j$ agree by the antisymmetry of $\pi$ and the odd parity of $c$. This evaluates the endpoint term of the first interaction. The corresponding kinetic Fourier boundary term is $[c_i q^i]_0^1=0$.

For Weyl operators the commutator with a quadratic Hamiltonian is precisely $\nu$ times the Weyl operator of its Poisson bracket. Indeed its commutator with a linear generator acts by the corresponding linear Hamiltonian vector field. Both actions extend as graded derivations on symmetrized products of linear generators, proving the identity in every polynomial degree and hence formally. Applying it to $S_{I,0}$ gives $D_X^2=0$ modulo $\lambda^2$. Define the signed dual by $(D_Ev)(u)=-(-1)^{|v|}v(D_Xu)$ and the evaluation of $(u,v)$ by $(-1)^{|u||v|}v(u)$. Direct substitution cancels the two contributions in the signed cochain identity. In canonical coordinates the evaluation interchanges multiplication and differentiation with the orientation signs. This is the finite-dimensional identity for the Fourier generator and identifies the dual with the corresponding momentum Weyl representation. It also gives $D_E^2=0$ modulo $\lambda^2$.

To compute the last assertion, move all momenta in each symmetrized operator to the right. For an even conjugate pair the contraction from exchanging the two factors is $+\nu/2$, and for an odd conjugate pair symmetrization of $\xi c$ gives $\xi\nu\partial_\xi-\nu/2$. Thus one contraction is $\nu/2$ times the sum of mixed symbol derivatives $\partial_P\partial_Q$ with sign $(-1)^{|Q|}$. In \eqref{eq:poifinite} there is at most one contractible pair in each monomial: its first term has only one $a$ and no $\xi$, and its second term has only one $\xi$ and no $a$. The even contraction is $K_{0,N}\partial_i\pi^{ij}c_j$, obtained by differentiating the $a_i$ and its conjugate $q^i$. The odd contraction is $-K_{1,N}\partial_i\pi^{ij}c_j$. The two left derivatives of the $c_i c_j$ product give equal contributions by antisymmetry and cancel the factor $1/2$ in that term. $S_{I,0}$ has no ordering contraction. Dividing the resulting operator by $\nu$ proves \eqref{eq:normal-correction}, and subtracting it from the cochain identity gives the claimed defect for bare normal order.
\end{proof}

% TikZ figure interval-modes
\begin{figure}[tbp]
  \centering
\begin{tikzpicture}[rsg picture]
  \path[use as bounding box] (0,0) rectangle (510,144);
  \draw[rsgBlue,rsg window] (103,105) -- (401,105);
  \draw[rsgRed,rsg window] (103,43) -- (401,43);
  \foreach \x in {103,401}{
    \draw[rsg guide,dashed] (\x,49)--(\x,99);
    \fill[rsgInk] (\x,43) circle[radius=2.2pt] (\x,105) circle[radius=2.2pt];
  }
  \draw[rsgMuted,rsg arrow] (250,52)--(250,94);
  \node[anchor=west] at (266,73) {Fourier pairing};
  \node at (251,123) {\rsgmath{U^\bullet}, position};
  \node at (251,23) {\rsgmath{V^\bullet}, momentum};
  \node[anchor=east] at (94,75) {\rsgmath{c(0)=0}};
  \node[anchor=west] at (410,75) {\rsgmath{c(1)=0}};
\end{tikzpicture}
  \caption{The interval calculation pairs the two mode complexes along the seam. The momentum ghost has zero trace at both endpoints, so the kinetic Stokes term and the first classical interaction endpoint term vanish. The quantum contraction compares even and odd dual mode sums along the interval.}\label{fig:interval-modes}
\end{figure}
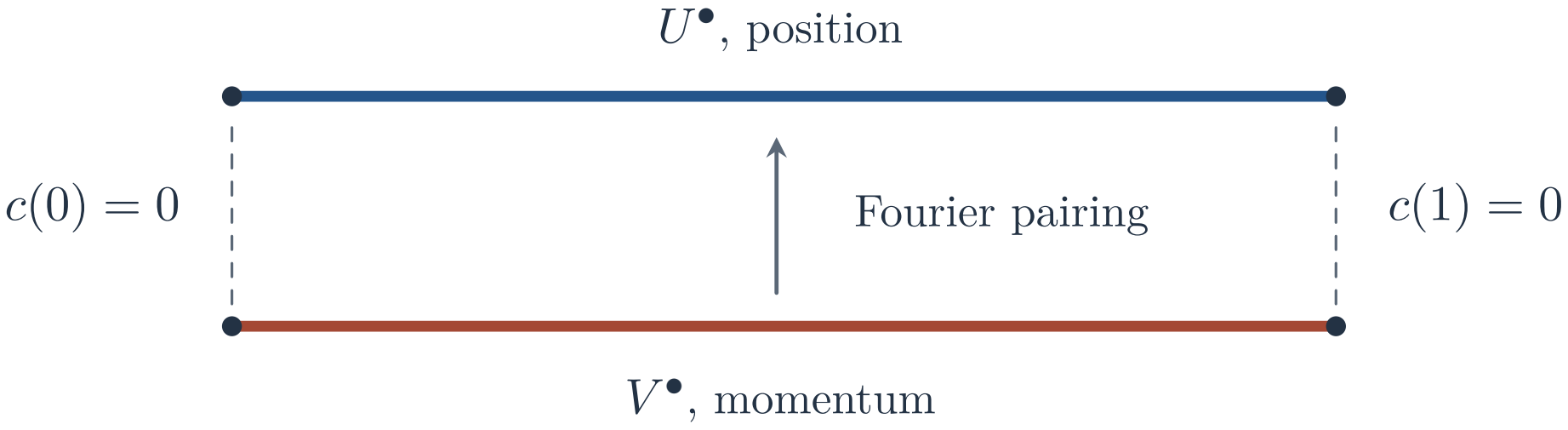

For instance at $N=1$ one can take $K_{0,1}=1+3(2t-1)^2$ and $K_{1,1}=6t(1-t)$. For $\pi=y\partial_x\wedge\partial_y$ and $c_x(t)=\widehat c_x\,t(1-t)$ the symbol integral in \eqref{eq:normal-correction} equals $-\widehat c_x/15$ (the $j=y$ term is zero). Indeed $\partial_i\pi^{ix}=-1$ and integrating $(4-18t(1-t))t(1-t)$ gives $1/15$. The ordering correction can therefore be present even though all classical endpoint values of $c$ vanish. In every cutoff the integral of $K_{0,N}-K_{1,N}$ is $(N+1)-N=1$ by duality, while the local integral against $\partial_i\pi^{ij}(q)c_j$ depends on the mode data.

The finite cochain equality uses the signed transpose by construction. The computation identifies that transpose in Fourier coordinates, checks nilpotence to first order, and gives the correction for a specified normal ordering. For three such intervals the three degree-zero evaluations pair the dual complexes independently. To use these pairings on a continuum disk state one still needs a comparison of the state spaces, the composite insertions, and the positive base-form operators.

\begin{proposition}[Distribution of the ordering trace]\label{prop:mode-trace}
Let $P_n$ be the Legendre polynomials with $P_n(1)=1$. For the mode spaces of \eqref{eq:boundarymodes},
\begin{equation}\label{eq:trace-legendre}
 K_{0,N}(t)-K_{1,N}(t)=
 \tfrac12\partial_t\bigl(P_N(2t-1)P_{N+1}(2t-1)\bigr).
\end{equation}
Consequently the distributional limit on the closed interval is $\tfrac12(\delta_0+\delta_1)$. In particular the ordering integral in \eqref{eq:normal-correction} tends to zero on fixed smooth tests $f=\partial_i\pi^{ij}(q)c_j$ with $c|_{\partial I}=0$. The same conclusion holds for a sequence of such tests uniformly bounded in $C^1$.
\end{proposition}
\begin{proof}
Put $z=2t-1$, $v=t(1-t)$ and $u_n(t)=\sqrt{2n+1}\,P_n(z)$. These $u_n$ are orthonormal for $\int_0^1\dd t$. The Legendre differential equation gives $-(v u_n')'=n(n+1)u_n$, where the primes on $u_n$ differentiate in $t$. Integration by parts with $v(0)=v(1)=0$ shows that $u'_n/\sqrt{n(n+1)}$, $1\leq n\leq N$, are orthonormal for the weight $v$ on $\mathbb R[t]_{\leq N-1}$. Their integral duals are the same polynomials multiplied by $v$. Thus \eqref{eq:boundarytraces} gives
\[
 K_{0,N}-K_{1,N}
  =1-\partial_t\sum_{n=1}^N\frac{v u_n u'_n}{n(n+1)} .
\]
The Legendre recurrence and derivative identity give
\[
 \frac{v u_n u'_n}{n(n+1)}
 =\tfrac12 P_n(z)\bigl(P_{n-1}(z)-P_{n+1}(z)\bigr).
\]
To see this, substitute $(1-z^2)P'_n(z)=n(P_{n-1}(z)-zP_n(z))$ and use $(2n+1)zP_n(z)=nP_{n-1}(z)+(n+1)P_{n+1}(z)$. The sum telescopes to $\tfrac12(z-P_N(z)P_{N+1}(z))$, proving \eqref{eq:trace-legendre}. Integration by parts gives
\[
 \int_0^1(K_{0,N}-K_{1,N})f\,\dd t
  =\frac{f(0)+f(1)}2
   -\frac12\int_0^1 P_N(2t-1)P_{N+1}(2t-1)f'(t)\,\dd t .
\]
We used $P_n(-1)=(-1)^n$. By Cauchy--Schwarz the last term has absolute value at most
\[
 \frac{\|f'\|_\infty}{2\sqrt{(2N+1)(2N+3)}}.
\]
This proves both limits.
\end{proof}

This limit identifies a boundary distribution for the ordering trace on regular tests. Graph observables can involve singular collision kernels or evaluations of products of insertions. Convergence on bounded $C^1$ tests does not establish the limit on those composites.

\subsection{Transfer of the interval charge through second order}\label{subsec:intervaltransfer}

The mode spaces in \eqref{eq:boundarymodes} are subcomplexes, but the nonlinear field does not preserve them. The failure can already be seen at $N=1$. Let $v(t)=t(1-t)$ and take a constant position field $(x,y)$ and ghosts $c_i(t)=v(t)\widehat c_i$. The projection of $v$ to $U^0$ is the constant $a_*=1/6$ by symmetry about $t=1/2$. The projection of $v^2$ to $V^0$ is $b_* v$, with $b_*=\int v^2/\int v=1/5$, because it must pair correctly with the constant test in $U^1$. For the linear bracket $\pi=y\partial_x\wedge\partial_y$ the projected interaction $Q_{1,N}$ differentiates the position field by the $U^0$ projection of $(y c_y,-y c_x)$ and the ghost field by the $V^0$ projection of $(0,c_xc_y)$. At the indicated configuration these variations remain constant in position and in the span of $v$ in the ghost slot. The odd Leibniz rule gives
\begin{equation}\label{eq:naive-failure}
 Q_{1,1}^2x
   =a_*(b_*-a_*)y\widehat c_x\widehat c_y
   =\frac{y}{180}\widehat c_x\widehat c_y .
\end{equation}
The two terms would cancel for the unprojected fields by Jacobi. The required correction must account for the modes removed by projection.

\paragraph{The free contraction.}
For a cutoff $M\geq N$, let $\mathcal F_M$ be the graded phase space of \eqref{eq:boundarymodes} and $\mathcal F_M=\mathcal F_N\oplus L_{M,N}$ its orthogonal splitting for the even symplectic pairing. The projection of a position field is characterized by pairing with the small momentum modes, and conversely. The complementary pairings are nondegenerate because both $\mathcal F_M$ and $\mathcal F_N$ have nondegenerate pairings. Differentiation preserves the splitting. Indeed, the differential preserves each small subcomplex, and the integration pairing intertwines the two differentials up to the graded Stokes sign, with no boundary term since the momentum complex is relative. Thus a differential of a vector orthogonal to the small space remains orthogonal. The absolute polynomial complex has just the constants in cohomology. The relative one has just the integral in source degree one: the derivative maps the relative zero-forms isomorphically onto the one-forms of integral zero. Both statements hold at every cutoff, and their identifications commute with inclusion. It follows that the complement is acyclic. Concretely its source differential in either complex is an isomorphism from the complementary zero-forms to the complementary one-forms. Its inverse takes an antiderivative and selects the unique primitive in the complement. This inverse is compatible as $M$ increases.

Write $Q_0=\{S_{I,0},-\}$ on symbols. Choose pairs of linear functions $u,v$ on $L_{M,N}$ with $Q_0u=v$ and $Q_0v=0$ using the complementary isomorphisms. They can be chosen separately in the position and momentum slots. Define the degree-$-1$ derivation $\kappa$ of the symbol algebra by $\kappa v=u$, $\kappa u=0$, with zero action on the small symbols. The graded commutator $Q_0\kappa+\kappa Q_0$ is the Euler operator counting complementary factors, as one sees first on a linear function and then by the derivation rule. On positive complementary degree $r$ put $h=\kappa/r$. Thus $Q_0h+hQ_0=1$ there. The maps $\kappa$ and $h$ preserve the number of momentum factors because the free differential pairs within each slot.

Use the notation $S_{1,M}$ for the restriction of \eqref{eq:poifinite} to $\mathcal F_M$. Write $S_{1,M}=A+B$ where $A$ is the pullback of $S_{1,N}$ to the larger space and $B$ vanishes on $\mathcal F_N$. Let $B_{[1]}$ denote its part linear in the complementary variables, with coefficients that are formal functions on $\mathcal F_N$. All formulas below are coefficientwise in the Taylor series of the target tensor. For each coefficient, one can take $M$ sufficiently large that the Hamiltonian field of the untruncated interaction at the small fields lies in $\mathcal F_M$. Indeed the formulas differentiate only in target coordinates, and every coefficient is a polynomial in $t$. The momentum zero-form component vanishes at the endpoints since it has two ghost factors. Division by $v$ therefore gives a polynomial of bounded degree in that component as well.

\begin{theorem}[Transferred Weyl charge]\label{thm:intervaltransfer}
For each $N$, put
\begin{equation}\label{eq:s2-transfer}
 S_{2,N}=\frac12\left.\{h B_{[1]},B_{[1]}\}_{M}\right|_{\mathcal F_N},
 \qquad
 S_N=S_{I,0}|_{\mathcal F_N}+\lambda S_{1,N}+\lambda^2 S_{2,N}.
\end{equation}
The formula stabilizes coefficientwise as $M$ increases. It gives $\{S_N,S_N\}_N=0\bmod\lambda^3$. The operator $D_{X,N}=\nu^{-1}\operatorname{Op}_X^{\rm W}(S_N)$ squares to zero modulo $\lambda^3$, and its $\lambda^2$ term in position representation is of order $\lambda^2\nu^2$. Its signed Fourier dual gives a second-order cochain evaluation.
\end{theorem}

\begin{proof}
The Stokes calculation of \cref{prop:intervalmodel} gives $Q_0 S_{1,M}=0$ at every cutoff. As $Q_0$ preserves complementary degree, this gives $Q_0B_{[1]}=0$ and $Q_0h B_{[1]}=B_{[1]}$.

For the full interval, the self-bracket of the interaction is zero. To verify this, write the interaction as the integral of the target Hamiltonian $\Theta=\frac12\pi^{ij}(X)E_iE_j$. Differentiating this integral twice in the bracket pairs the two target derivatives at the same source point, so the bracket is the integral of the target self-bracket. It is zero by Jacobi. There is no integration by parts in this calculation, and the momentum zero-form variation is quadratic in the momentum ghost and preserves its endpoint condition. On the small fields, the large-cutoff projection leaves the full Hamiltonian field unchanged in every coefficient under consideration, by the polynomial bound above. Hence $\{S_{1,M},S_{1,M}\}_M$ restricts to zero there. In that restriction the cross-brackets of $A$ and $B$ vanish. The bracket between terms of $B$ can survive evaluation at zero complement only by contracting two linear complementary factors. Therefore
\[
  \{S_{1,N},S_{1,N}\}_N
    +\left.\{B_{[1]},B_{[1]}\}_M\right|_{\mathcal F_N}=0 .
\]
Taking $Q_0$ of \eqref{eq:s2-transfer} now gives $Q_0S_{2,N}=-\{S_{1,N},S_{1,N}\}_N/2$. This proves the classical master identity. It also explains the term as the order-$\lambda^2$ restriction of the canonical change generated to first order by $hB$. The first-order variation removes $B$ because $\{hB,S_{I,0}\}=-B$. At second order the two terms of the conjugation give $\{hB,A\}+\frac12\{hB,B\}$, of which precisely \eqref{eq:s2-transfer} survives the restriction. Stabilization follows because the linear complementary derivatives of $S_1$ already have finite mode representatives at each fixed target degree and the complementary inverse differential is compatible with increasing $M$.

It remains to check the quantum bracket at this order. The quadratic $S_{I,0}$ has exact Weyl commutator with any symbol, as in \cref{prop:intervalmodel}. The graded commutator of two Weyl operators is a sum over odd numbers of conjugate contractions: switching the two symbols supplies the Koszul sign of the graded commutator and reverses the contraction tensor. This also follows by multiplying their formal generating exponentials using the canonical commutation relations. For a pair of first terms $\pi(q)a c$ of \eqref{eq:poifinite}, at most the two $a$ factors can contract, since neither term contains $\xi$. For one term of each type, at most one $a$ and one $\xi$ can be contracted. For two terms of type $\partial\pi(q)\xi c c$, at most the two $\xi$ factors can be contracted. Thus the only odd contraction number available in the commutator is one. In particular
\[
   [\operatorname{Op}_X^{\rm W}(S_{1,N}),\operatorname{Op}_X^{\rm W}(S_{1,N})]_{\rm gr}
      =\nu\operatorname{Op}_X^{\rm W}(\{S_{1,N},S_{1,N}\}_N).
\]
Together with the classical identity this proves $D_{X,N}^2=0\bmod\lambda^3$. The symbol $S_{2,N}$ is cubic in momenta: each input symbol has two momentum factors, $h$ preserves their number, and the bracket contracts one. A Weyl symbol with three momentum factors produces a factor $\nu^3$ in position representation, also in each reordered term, because every commuted momentum contributes a factor $\nu$. Dividing by $\nu$ gives the stated order. The signed duality proof is unchanged at second order.
\end{proof}

% TikZ figure interval-transfer
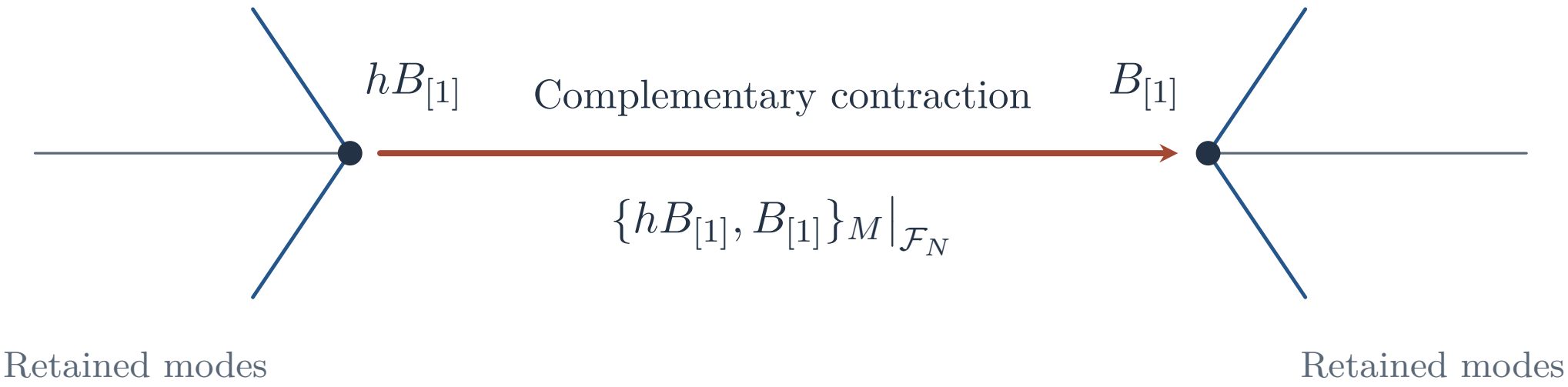
\begin{figure}[tbp]
  \centering
\begin{tikzpicture}[rsg picture]
  \path[use as bounding box] (0,0) rectangle (508,147);
  \draw[rsg guide] (31,77)--(125,77) (381,77)--(476,77);
  \draw[rsgBlue] (96,120)--(125,77)--(96,34);
  \draw[rsgBlue] (410,120)--(381,77)--(410,34);
  \draw[rsgRed, line width=1.5pt,rsg arrow] (134,77)--(372,77);
  \fill[rsgInk] (125,77) circle[radius=3pt] (381,77) circle[radius=3pt];
  \node[above=3pt] at (144,81) {\rsgmath{h B_{[1]}}};
  \node[above=3pt] at (362,81) {\rsgmath{B_{[1]}}};
  \node[above=5pt] at (254,77) {Complementary contraction};
  \node[below=6pt] at (254,77) {\rsgmath{\{h B_{[1]},B_{[1]}\}_{M}\big|_{\mathcal F_N}}};
  \node[rsg note] at (61,14) {Retained modes};
  \node[rsg note] at (448,14) {Retained modes};
\end{tikzpicture}
  \caption{The two vertices in the correction meet along one complementary contraction. The inverse free differential is applied at one end before taking the bracket. The remaining legs belong to the retained interval modes.}\label{fig:interval-transfer}
\end{figure}

For an explicit term in the repair of \eqref{eq:naive-failure}, use the basis $\ell_n(t)=P_n(2t-1)$ in $U^0$ and $\ell'_n(t)\dd t$ in $U^1$. The corresponding dual bases are $(2n+1)\ell_n(t)\dd t$ and $h_n(t)=(2n+1)v(t)\ell'_n(t)/(n(n+1))$. In particular $c_{i,1}=\widehat c_i/3$. Write $a_{i,n}$ and $y_n$ for the momentum one-form coefficient and the $y$-coordinate coefficient, respectively. The linear complementary terms
\[
 \tfrac12 y_0a_{x,1}c_{y,2}
 \quad\text{and}\quad
 -\tfrac1{10}y_2a_{x,0}c_{y,1}
\]
have weights $\int_0^1 3\ell_1h_2\,\dd t=1/2$ and $\int_0^1\ell_2h_1\,\dd t=-1/10$. Applying $h$ replaces $c_{y,2}$ by $a_{y,2}$ and $y_2$ by $-\xi^y_2$. The even and odd complementary contractions both give $-y_0a_{x,0}a_{x,1}c_{y,1}/20$ before the factor $1/2$ in \eqref{eq:s2-transfer}. The resulting term gives $-y_0a_{x,1}c_{y,1}/20$ in the correction to $Qx$. Since $Q_0a_{x,1}=c_{x,1}$ in these bases, its $Q_0$-variation cancels $y_0\widehat c_x\widehat c_y/180$. This displays the cancellation of the coefficient tested in \eqref{eq:naive-failure}.

The new term in \eqref{eq:s2-transfer} is a classical homotopy-transfer term. The quantum statement at this order follows because Weyl quantization of the commutator brings no triple contractions. This is an interval counterpart of the transfer constructions in Mnev's discrete BF theory and cellular BV--BFV theory \cite{MnevDiscrete,CMRcell}. Bandiera--Sch\"atz transfer the interval de Rham product to Whitney forms as a homotopy-commutative algebra \cite{BS}. Here the contraction uses a paired polynomial phase space and the Hamiltonian bracket on its complement. The gauge comparison in \cref{subsec:wheel-gauge} specifies what a separate binary disk calculation would have to establish.

\section{One-loop regularization along a free boundary arc}\label{sec:obstruction}

\subsection{The modular vector field}

For a smooth positive density $\rho$ write $\mathcal L_Y\rho=(\Diver_\rho Y)\rho$. With $X_f(g)=\{f,g\}$ define
\begin{equation}\label{eq:mod}
 \mathcal X_\rho(f)=\Diver_\rho X_f .
\end{equation}
This is a derivation of pointwise multiplication. Indeed, use $X_{fg}=fX_g+gX_f$ and $\Diver_\rho(fY)=f\Diver_\rho Y+Y(f)$. The cross terms cancel since $X_g(f)+X_f(g)=0$. It also preserves the Poisson bracket. Jacobi gives $X_{\{f,g\}}=[X_f,X_g]$, and the identity for commutators of Lie derivatives acting on $\rho$ gives
\[
 \Diver_\rho[X_f,X_g]=X_f(\Diver_\rho X_g)-X_g(\Diver_\rho X_f)
 =\{f,\mathcal X_\rho(g)\}+\{\mathcal X_\rho(f),g\}.
\]
The space of such Poisson vector fields modulo Hamiltonian fields is the first Poisson cohomology $H^1_\pi(M)$. Replacing $\rho$ by $e^h\rho$ gives $\mathcal X_{e^h\rho}(f)=\mathcal X_\rho(f)+X_f(h)=\mathcal X_\rho(f)-X_h(f)$. Therefore $[\mathcal X_\rho]$ is independent of the density. This is the modular class of Weinstein \cite{Weinstein}. It vanishes exactly when a smooth positive density has $\mathcal X_\rho=0$, the unimodularity condition.

\subsection{The relative diagonal and the modular tadpole}\label{subsec:relmod}

Use the source boundary triad of \cref{lem:resrank}. Choose smooth dual relative representatives $u_j\in\Omega^{p_j}(\Sigma,B_X)$ and $v^j\in\Omega^{2-p_j}(\Sigma,B_\eta)$ with $\int_\Sigma u_i\wedge v^j=\delta_i^{\,j}$ in the matching degrees. Define the signed diagonal projector form by
\begin{equation}\label{eq:rel-diagonal}
 e_K=\sum_j(-1)^{p_j}u_j\wedge v^j.
\end{equation}
This is the restriction to the source diagonal of the signed projector tensor, in the order of the two factors fixed in this formula. In particular
\begin{equation}\label{eq:rel-euler}
 \int_\Sigma e_K=\chi(\Sigma,B_X)=2-2g-b-k_X
\end{equation}
if $B_X$ is a disjoint union of $k_X$ intervals and $\Sigma$ has $b$ boundary components. The first equality follows by pairing the summands and taking the alternating sum. The second follows by counting relative cells, since $\chi(B_X)=k_X$. Thus a disk with one $X$-window has trace zero and a once-punctured genus-$g$ source with that same window has trace $-2g$. Both kinds of mixed boundary may be nonempty. Then $H^0(\Sigma,B_\eta)=0$, because a relative closed zero-form is constant on the connected surface and zero on $B_\eta$. The constant momentum ghost used in the closed calculation in \cref{sec:closed-appendix} is therefore absent from the mixed residual space.

For a vector field $Y$ on $M$, let $O_Y$ be the evaluation of the degree-one target function $Y^i(X)\eta_i$ on the AKSZ superfields. Write $O_Y^{(p)}$ for its component of source form degree $p$ and ghost number $1-p$. In particular $O_Y^{(0)}=Y^i(X^{(0)})\eta_i^{(0)}$. In the classical complex used here $Q$ acts in the bulk by the source de Rham differential and the target Poisson differential. Along active boundary arcs it acts on the pullbacks as well. The imposed boundary condition is the vanishing of the pullback of the entire momentum superfield on the free arcs. It is preserved by $Q$: the source term is a tangential derivative of that pullback, and the target term in $Q\eta$ is quadratic in $\eta$. If $Y$ is a Poisson vector field, its target function is Poisson-closed. The chain rule for superfields then gives the descent identities
\begin{equation}\label{eq:reldescent}
 Q O_Y^{(0)}=0,\qquad
 Q O_Y^{(1)}=\dd_\Sigma O_Y^{(0)},\qquad
 Q O_Y^{(2)}=\dd_\Sigma O_Y^{(1)}.
\end{equation}
Here the component signs are chosen so that the source differential appears with the indicated signs. Equivalently, apply the source part of $Q$ to the evaluation of the target function, and apply the target part to the target function before evaluation. The latter contribution is zero because $[\pi,Y]=0$.

The diagonal modular term at a single self-contracted Poisson vertex, when its source factor is regularized by the diagonal of the residual projector, is a multiple of
\[
 \mathcal A_{\rm diag}=\int_\Sigma e_K\,O_{\mathcal X_\rho}^{(0)} .
\]
Indeed the self-contraction differentiates the Poisson coefficient once in $X$ and removes one momentum leg. The two choices of leg give the same contraction by skew-symmetry, canceling the factor $1/2$ at the vertex. With the density term the target tensor in coordinates is $r^{-1}\partial_i(r\pi^{ij})\eta_j$, where $r$ is the density coefficient. This is $-\mathcal X_\rho^j\eta_j$ in our conventions. Moving the signed source factor to the diagonal gives \eqref{eq:rel-diagonal}. Since that factor has form degree two, only the zero-form part of the remaining observable can contribute. The overall coefficient depends on the BV normalization and will play no role in proving exactness. The same argument below applies to any smooth two-form representative of this diagonal term. For the origin of the diagonal equation for a short-loop regularization see \cite[Remark~4.7]{CMR}.

\begin{theorem}[Relative primitive for the local modular term]\label{thm:relmod}
Let $\Sigma$ be a connected compact oriented surface with a free boundary arc. Fix an open interval $J$ whose closure lies in that arc. For any smooth two-form $e$ and any Poisson vector field $Y$ there is a smooth one-form $\alpha$ with $\dd_\Sigma\alpha=e$ and boundary trace supported in $J$ such that
\begin{equation}\label{eq:mod-counterterm}
 Q\int_\Sigma\alpha\wedge O_Y^{(1)}
   =\int_\Sigma e\, O_Y^{(0)} .
\end{equation}
In particular the local diagonal modular cocycle is exact, including on a once-punctured torus with one $X$-window and a free complementary arc. The primitive works for a nonzero modular class and a nonzero relative trace. If there is no free arc and the primitive is required to have zero boundary trace, such a source primitive exists exactly when $\int_\Sigma e=0$.
\end{theorem}
\begin{proof}
Choose a smooth one-form $\beta$ supported in $J$ with boundary integral $\int_\Sigma e$. Extend it to a one-form $\widetilde\beta$ by pullback in a collar followed by a cutoff in the normal coordinate. The top form $e-\dd_\Sigma\widetilde\beta$ has integral zero by Stokes. Integration identifies $H^2(\Sigma,\partial\Sigma)$ with $\mathbb R$ by relative de Rham theory and Poincar\'e--Lefschetz duality. Hence $e-\dd_\Sigma\widetilde\beta=\dd_\Sigma\alpha_0$ with $\alpha_0$ of zero boundary trace. Put $\alpha=\alpha_0+\widetilde\beta$. By descent and the product rule,
\[
 Q\int_\Sigma\alpha\wedge O_Y^{(1)}
 =\int_\Sigma\alpha\wedge\dd_\Sigma O_Y^{(0)}
 =\int_\Sigma e\,O_Y^{(0)}
      -\int_{\partial\Sigma}\alpha\,O_Y^{(0)} .
\]
The last term vanishes because $\alpha$ restricts to zero off $J$ and $\eta^{(0)}$ vanishes on $J$. The trace is zero near every corner. This proves \eqref{eq:mod-counterterm}. If zero boundary trace is required on the entire boundary, Stokes gives necessity of the zero integral, and the same relative cohomology argument with $\widetilde\beta=0$ gives sufficiency.
\end{proof}

% TikZ figure relative-modular
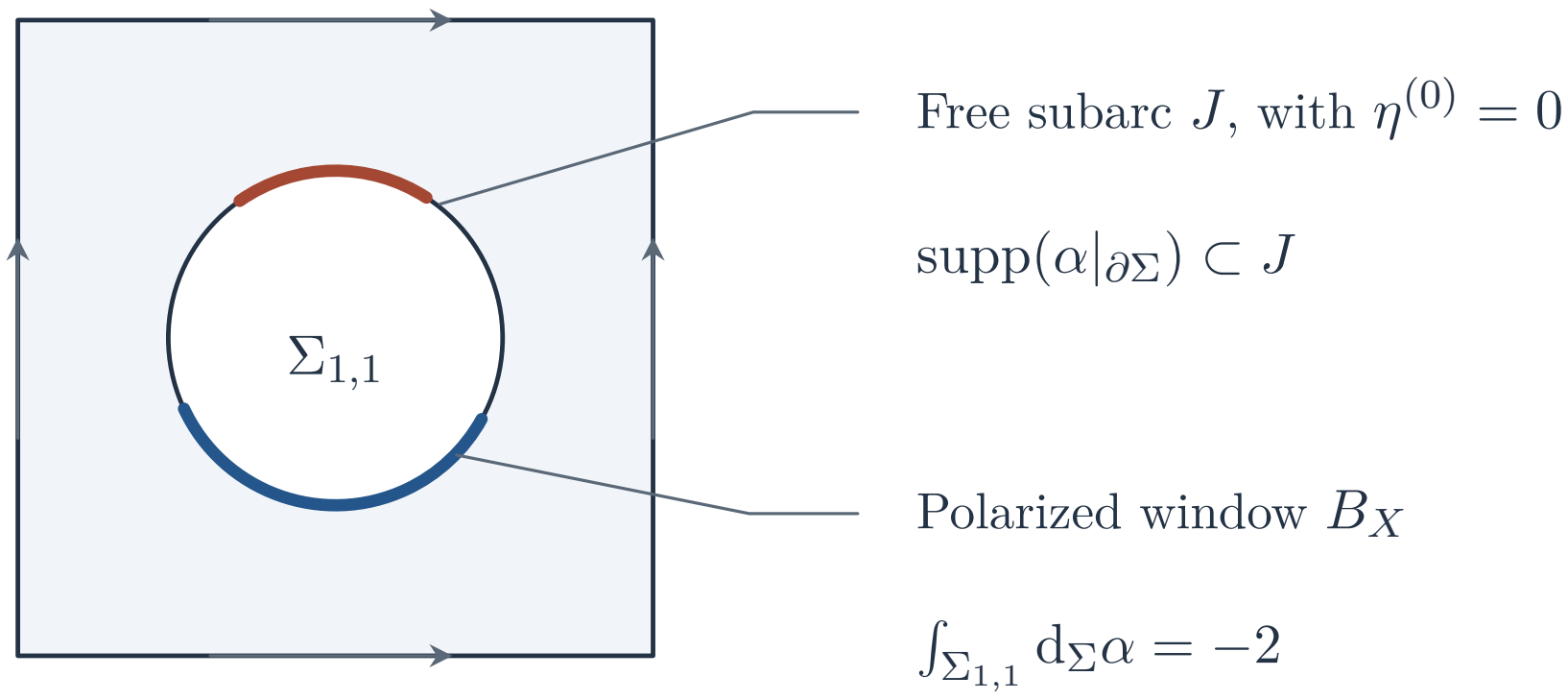
\begin{figure}[tbp]
  \centering
\begin{tikzpicture}[rsg picture]
  \path[use as bounding box] (0,0) rectangle (505,192);
  \draw[rsg surface] (47,24) rectangle (199,176);
  \draw[rsg hole] (123,100) circle[radius=40];
  \draw[rsgBlue,rsg window] (123,100) ++(205:40) arc[start angle=205,end angle=331,radius=40];
  \draw[rsgRed,rsg window] (123,100) ++(57:40) arc[start angle=57,end angle=125,radius=40];
  \foreach \y in {24,176}
    \draw[rsg guide,rsg arrow] (93,\y)--(151,\y);
  \foreach \x in {47,199}
    \draw[rsg guide,rsg arrow] (\x,76)--(\x,124);
  \node at (123,94) {\rsgmath{\Sigma_{1,1}}};
  \draw[rsgRed,rsg guide] (148,132) -- (223,154) -- (248,154);
  \draw[rsgBlue,rsg guide] (152,72) -- (222,58) -- (248,58);
  \node[anchor=west] at (257,155) {Free subarc \rsgmath{J}, with \rsgmath{\eta^{(0)}=0}};
  \node[anchor=west] at (257,119) {\rsgmath{\operatorname{supp}(\alpha|_{\partial\Sigma})\subset J}};
  \node[anchor=west] at (257,58) {Polarized window \rsgmath{B_X}};
  \node[anchor=west] at (257,24) {\rsgmath{\int_{\Sigma_{1,1}}\dd_\Sigma\alpha=-2}};
\end{tikzpicture}
  \caption{The relative modular primitive on a once-punctured torus, shown as a square with opposite sides identified. The red subarc $J$ lies inside the free boundary, where $\eta^{(0)}=0$. The boundary trace of $\alpha$ can be supported there, even though the integral of the diagonal two-form is $-2$.}\label{fig:relative-modular}
\end{figure}

Changing $\alpha$ at fixed $e$ changes the primitive functional by a $Q$-closed term. If the change is $\dd_\Sigma f$ with $f$ zero on the polarized boundary, the change is $Q$-exact. In fact use the last descent identity in \eqref{eq:reldescent} and Stokes on $f O_Y^{(1)}$; the boundary term vanishes on polarized arcs because $f=0$ and on free arcs because the pullback of $O_Y^{(1)}$ is zero. With a fixed coefficient in the master identity, adding the opposite multiple of the primitive cancels the displayed local one-loop term. The theorem identifies a class in the classical complex of local functionals. Showing that a regularized globalized corner state has only this modular term at one loop, and following the primitive through polarization and quantum sewing, require the corresponding graph and boundary identities.

\begin{corollary}[Local modular representatives across a cut]\label{cor:modular-cut}
Let $\widetilde\Sigma$ be obtained by cutting $\Sigma$ along a collared interior circle or a collared interval with endpoints on free arcs. Give one new copy of the seam position polarization and the other momentum polarization. Assume the new position boundary piece is disjoint from the exterior position pieces. Then
\begin{equation}\label{eq:mod-cut-euler}
 \chi(\widetilde\Sigma,B_X^{\mathrm{cut}})=\chi(\Sigma,B_X).
\end{equation}
If each cut component has an exterior free subarc away from the seam, there are smooth representatives of the cut and sewn diagonal classes with compatible source primitives supported away from the seam. For these representatives the local counterterm in \eqref{eq:mod-counterterm} adds under sewing of matching smooth fields.
\end{corollary}
\begin{proof}
Use a finite cell decomposition with the seam a subcomplex and write $J$ for that subcomplex. Sewing identifies the two copies cell by cell, so $\chi(\widetilde\Sigma)=\chi(\Sigma)+\chi(J)$. Exactly one extra copy belongs to $B_X^{\rm cut}$, so $\chi(B_X^{\rm cut})=\chi(B_X)+\chi(J)$. Subtract these identities to prove \eqref{eq:mod-cut-euler}.

On each cut component choose a one-form on its boundary, supported in the given free subarc, whose integral equals the component's relative Euler characteristic. Pull it into an exterior collar and cut it off before the seam. The result $\alpha_i$ is smooth and zero near the seam. Its exterior derivative has the same integral as the original diagonal form of that component, so it represents the same relative top class. The forms $\alpha_i$ glue smoothly by zero near the seam to $\alpha$ on the sewn surface. By \eqref{eq:mod-cut-euler}, $\dd_\Sigma\alpha$ has the integral of the sewn diagonal and hence represents its relative class. For matching smooth fields the observable density restricts to the same expression on each cut piece. Additivity of integration thus gives $\int_\Sigma\alpha\wedge O_Y^{(1)}=\sum_i\int_{\widetilde\Sigma_i}\alpha_i\wedge O_Y^{(1)}$. Replacing either chosen top form by another representative changes its diagonal observable by a $Q$-coboundary, by the same descent calculation with the relative primitive of the difference. This proves the claimed classical compatibility.
\end{proof}

\subsection{Dependence on the short-loop primitive}\label{subsec:alpha-ambiguity}

Write $F_{\alpha,Y}=\int_\Sigma\alpha\wedge O_Y^{(1)}$. We first fix $e_K$ and $\rho$, so the change between two choices $\alpha,\alpha'$ is $F_{\beta,Y}$ with $\beta=\alpha'-\alpha$ closed and $Y=\mathcal X_\rho$. The descent identities in \eqref{eq:reldescent} apply to any Poisson vector field. In the graph expansion through one loop, replacing $\alpha$ by $\alpha+\beta$ changes precisely the graphs with one short loop: collapsing that edge to its target contraction gives a tree insertion of $F_{\beta,Y}$, with the same overall normalization as the short-loop edge. Thus the classical cohomology calculation below controls the local interaction used to change the regularization. It does not require an identification of classical observables with quantum state cohomology.

\begin{proposition}[Handle classes of the primitive]\label{prop:alpha-ambiguity}
Fix a free subarc $J$ as in \cref{thm:relmod}. The differences of primitives with boundary trace supported in $J$, modulo exact differences $\dd f$ with $f|_{\partial\Sigma}$ supported in $J$, form $H^1(\Sigma,\partial\Sigma)$. Their insertions define a linear map
\begin{equation}\label{eq:alpha-map}
 H^1(\Sigma,\partial\Sigma)\longrightarrow H^0_Q,\qquad
 [\beta]\longmapsto [F_{\beta,Y}],
\end{equation}
where $H^0_Q$ denotes degree-zero classical BV cohomology with the prescribed free boundary condition. If $\Sigma$ has one boundary component, the parameter space has dimension $2g$. In this case, for the target $\pi=y^2\partial_x\wedge\partial_y$ with the flat density, the map in \eqref{eq:alpha-map} is injective in the smooth or formal classical BV complex near $y=0$. The assertion concerns the local insertion before quantum pushforward.
\end{proposition}
\begin{proof}
Stokes gives $\int_{\partial\Sigma}\beta=0$. Its trace is supported in one interval, so it has integral zero on that interval and is the derivative of a function supported there. Extend that function to $f$ on $\Sigma$ by a collar and cutoff. Then $\beta-\dd f$ has zero boundary trace. A form of zero trace that is the derivative of a function with trace supported in $J$ has a relative primitive: the boundary value of the function is constant on each boundary component and supported in a proper arc, hence is zero. This proves the identification with relative cohomology.

For a closed relative representative, descent gives $QF_{\beta,Y}=-\int_{\partial\Sigma}\beta\,O_Y^{(0)}=0$. More generally the same vanishing holds for trace supported in $J$ since $\eta^{(0)}$ vanishes on the free arc. For an exact change the identity is
\begin{equation}\label{eq:beta-exact}
 F_{\dd f,Y}
  =\int_{\partial\Sigma} f\,O_Y^{(1)}
      - Q\int_\Sigma f\,O_Y^{(2)}.
\end{equation}
The boundary term vanishes if $f$ has trace supported in $J$, since the pullback of the full momentum superfield to $J$ is zero. This gives \eqref{eq:alpha-map}. For one boundary component the map $H^0(\Sigma)\to H^0(\partial\Sigma)$ is an isomorphism and $H^1(\Sigma)\to H^1(\partial\Sigma)$ is zero, as the oriented boundary is null homologous in $\Sigma$. The exact sequence of the pair then identifies $H^1(\Sigma,\partial\Sigma)$ with $H^1(\Sigma)$.

For this case, take a nonzero relative class $[\beta]$. By duality choose a closed one-form $\tau$ supported away from the boundary such that $m=\int_\Sigma\beta\wedge\tau\ne0$. One can use relative representatives for $\tau$ by the isomorphism just proved, and make them zero on a collar by subtracting the derivative of a collar primitive. Consider the superfield locus
\[
 X^{(0)}=(x,y)\ \text{constant},\quad
 X^{(1)}=\xi\tau,\qquad
 \eta^{(1)}=b\tau,\qquad
 X^{(2)}=\eta^{(0)}=\eta^{(2)}=0 .
\]
Here $b$ has degree zero and $\xi$ has degree $-1$. For variations with fixed background this statement is read in the formal neighborhood of a point with $y=0$, allowing the constant position value to vary formally. The locus obeys the free boundary condition. The source derivatives are zero and every product with two copies of $\tau$ vanishes. Substituting into the AKSZ differential gives $Q(x,y)=Qb=0$ and $Q\xi=\pm\pi^\sharp b$ with the common sign determined by the superfield convention. Thus restriction is a cochain map. Every coboundary on this locus is divisible by $y^2$ because $Q$ differentiates only in the $\xi$ variables with coefficients divisible by $y^2$. But the restriction of $F_{\beta,\mathcal X_\rho}$ is $2m y b_x$, up to the common component sign. It is not divisible by $y^2$ as a smooth germ or formal series. Therefore the original class is nonzero for every nonzero $[\beta]$.
\end{proof}

The $2g$ parameters classify source choices in the one-boundary case. For the stated target they give $2g$ independent classical BV classes. The argument uses descent for Poisson observables as in \cite[Section~4]{BMZ}, with the relative boundary condition. Even in the example, transferring the nonvanishing statement to the quantum state space requires control of the BV pushforward. One may choose a representative of the primitive by prescribing its boundary trace and its periods on a basis of handle cycles. For a single boundary, two choices with those data differ by a relative exact form by the exact sequence above.

The insertion paired with an interior cycle $\gamma$ can also be written as $\int_\gamma O_Y^{(1)}$. Indeed, take a tubular annulus about an oriented embedded representative and let $\beta=\psi(t)\dd t$ be a representative of its relative Poincar\'e dual, with $t$ the oriented normal coordinate and $\int\psi(t)\dd t=1$. The surface integral with $\beta$ is the weighted average of the integrals over the parallel circles $\gamma_t$. By Stokes and \eqref{eq:reldescent}, the difference between the integrals over $\gamma_t$ and $\gamma$ is $Q$ applied to the integral of $O_Y^{(2)}$ over the intervening annulus, with its induced orientation. Averaging proves the equality of classes. A cycle written as a linear combination of embedded curves is handled by linearity.

\paragraph{Moving the supporting arc.}
If $J$ and $J'$ lie in the same connected free arc, the trace of the difference has integral zero on that free arc. Its boundary primitive can be chosen supported in the free arc, so the exact correction in \eqref{eq:beta-exact} again contributes zero in cohomology. Thus moving the support within the free arc introduces only the relative class of the interior difference. For a move between distinct free arcs on the same boundary component, a boundary primitive can have nonzero constant values on intervening polarized arcs. The term $\int_{\partial\Sigma}f O_Y^{(1)}$ in \eqref{eq:beta-exact} is then the boundary contribution to comparing the normalizations. For arcs on different boundary components, the trace of $\beta=\alpha'-\alpha$ has periods $-\int_\Sigma e_K$ and $+\int_\Sigma e_K$ on the old and new components, respectively. Unless that integral is zero these periods persist under exact shifts, so $\beta$ cannot be corrected to a relative form. Its insertion is still $Q$-closed, because the trace lies on the union of the two free arcs.

\paragraph{Changing the target density.}
Under $\rho\mapsto e^h\rho$, the vector field changes to $Y-X_h$ by \eqref{eq:mod}. Write $h^{(0)}=h(X^{(0)})$ and let $H_h^{(1)}$ be the first descendant of $h(X)$, with signs chosen so that $QH_h^{(1)}=\dd_\Sigma h^{(0)}-O_{X_h}^{(1)}$. This follows by applying the source and target differentials to $h(X)$, using $Qh^{(0)}=O_{X_h}^{(0)}$ and the component convention of \eqref{eq:reldescent}. For fixed $e_K$ and $\alpha$ this gives
\begin{equation}\label{eq:rho-change-alpha}
 F_{\alpha,Y-X_h}-F_{\alpha,Y}
  = Q\int_\Sigma\alpha\wedge H_h^{(1)}
    -\int_\Sigma e_K h^{(0)}
    +\int_{\partial\Sigma}\alpha\,h^{(0)}.
\end{equation}
The last integral has support in $J$. On this free arc $\dd_\Sigma h^{(0)}$ is $Q$-exact after pullback because the target momentum term vanishes. Consequently the boundary integral is cohomologous on the arc to $(\int_J\alpha)h^{(0)}(p)$ at any point $p$ of $J$, by integrating the exact difference along the segment from $p$ to the variable point of evaluation. Formula \eqref{eq:rho-change-alpha} also has the bulk term. A density comparison of quantum states must account for that term together with the change of the BV half-density trivialization. Applied to a closed relative form $\beta$ in place of $\alpha$, the same formula has neither bulk nor boundary term. Thus the map in \eqref{eq:alpha-map} only depends on the Poisson cohomology class of $Y$, and it vanishes for a Hamiltonian $Y$. Its kernel for a general non-Hamiltonian $Y$ requires a target calculation.

\subsection{Short-loop regularization in the one-loop master identity}\label{subsec:shortloop}

A tadpole, or short loop, is an edge with both ends at the same interaction vertex. The diagonal prescription of \cite[Remark~4.7 and footnote~36]{CMR} assigns a one-form to this edge. Its exterior derivative is the coincident residual projector, with the same sign as for an ordinary cut edge. On a surface with a free arc, \cref{thm:relmod} gives such a form with the required control on its boundary trace. We check the collision faces of the graphs containing this additional edge. A loop order refers to the first Betti number of a connected graph, with a short loop counted as one. The master identity through one loop means the corresponding Stokes identity on trees and one-loop connected graphs, after the usual grouping of the terms obtained by cutting and inserting edges in the state. Products of these connected terms are included by the exponential prescription.

\paragraph{Ordinary-graph hypotheses.}
Use a mixed propagator realizing \eqref{eq:contract}, smooth up to the compactified faces under consideration, with the normalized angle on an interior pair face. Its pullback is zero when the momentum end lies on a free arc. The remaining hypotheses are the ordinary, distinct-vertex part of the BV--BFV graph calculation through one loop. The principal pair and hidden interior faces obey the usual bulk identities, smooth polarized boundary faces give the boundary differential, and alternating corner faces obey the local corner identities. These are local identities with the external attachments of the collapsing subgraph retained. The graph and operator spaces use the ordinary composite boundary evaluations of \cref{def:cornerdata}. These hypotheses include existence of the mixed propagator and of the ordinary graph integrations on the source. They leave the coincident-projector contribution of a cut with both ends on one vertex to the calculation below. The principal pair identity and the ordinary cut-edge rule are those in the perturbative Stokes proof of \cite[Section~4.2]{CMR} and \cite[Sections~3.3 and~6.5]{CMWglob}. At fixed background we work in base-form degree zero. For the affine extension below, use ordinary-graph identities also with the translation Grothendieck vertices and differentiation in the base.

\begin{theorem}[One-loop short-loop extension]\label{thm:shortloop}
Let $\Sigma$ have a free arc and suppose the ordinary-graph hypotheses above hold. At a fixed target background, all Poisson tensors admit the following modification of the graph state through one loop. Use coordinates for a positive density $\rho$ in which the density is constant, and assign the short loop the primitive $\alpha$ of $e_K$ from \cref{thm:relmod}, with the sign of the ordinary oriented kernel. In this prescription the state obeys the fixed-background modified master equation through one loop, with the ordinary boundary and corner operators of the given mixed problem. The short-loop sector contributes no new smooth-boundary or corner operator at this order. For a target with a flat torsion-free affine connection and a parallel positive density, the same assertion holds for the differential master equation in all base-form degrees with the affine formal exponential and background-independent source data.
\end{theorem}

\begin{proof}
Choose local coordinates for $\rho$ at the background. If the density initially has coefficient $r>0$, one can replace the first coordinate by a local antiderivative of $r$ in that coordinate, keeping the others fixed. Its Jacobian is $r$ and the new density is constant. The elementary same-vertex Wick contraction of the Poisson interaction then has the target factor of \eqref{eq:mod-counterterm}, namely the evaluation of $Y=\mathcal X_\rho$ with the common sign for the ordered edge. It leaves one momentum slot. A short loop supplies the form $\alpha$ multiplying that insertion. Its sign and normalization are fixed by applying the ordinary cut-edge convention at coincident ends. In particular differentiating $\alpha$ reproduces $e_K$, and cutting the short loop gives two dual residual slots at the same vertex. The latter are the missing diagonal terms of the residual Laplacian. To check their multiplicity, choose the $X$ slot and one of the two $\eta$ slots in the vertex. The two choices of $\eta$ give the same coefficient by antisymmetry, canceling the $1/2$ in $\Theta=\frac12\pi^{ij}(X)\eta_i\eta_j$. The dual residual sum is exactly \eqref{eq:rel-diagonal}. The same local contraction applies with other legs attached because those legs simply differentiate or evaluate the remaining vertex tensor.

Every connected graph with a short loop and at most one loop has exactly one short loop. Its ordinary edges form a tree on the component's vertices. A collapse that omits the marked vertex has the ordinary tree-face computation, with $\alpha$ on an uncollapsed vertex. A collapse containing the marked vertex pulls $\alpha$ back from the point of collapse, so $\alpha$ supplies no degree along the collision fibre.

For an interior collision of $k$ distinct vertices the fibre has dimension $2k-3$. It is the configuration of $k$ points in the plane modulo translations and positive dilation. At most $k-1$ ordinary edges can be internal to the collapsing subgraph. All exterior attachments restrict from the quotient graph, so only internal ordinary propagators can supply fibre degree. Thus $k\geq3$ gives zero. For $k=2$, the single angular integral is the ordinary principal pair calculation, with the marked tensor a vector field instead of a bivector. The two placements of the ordinary edge give the two terms in the target bracket of the Hamiltonians of $\pi$ and $Y$. Equivalently, in target coordinates the placements differentiate $\pi$ along $Y$, and differentiate $Y$ on either momentum index of $\pi$. The signed sum is the Lie derivative $\mathcal L_Y\pi$ times $\alpha$. It vanishes because the modular vector field is Poisson, as shown before \eqref{eq:rel-diagonal}.

For a collapse at a smooth polarized arc, the marked vertex pulls back the zero trace of $\alpha$ on that arc. On a smooth free arc with no boundary vertices, a cluster containing $k$ bulk vertices has fibre dimension $2k-2$, so the same tree bound gives zero for $k\geq2$. For $k=1$ the marked insertion still has a momentum end. Its restriction to the arc is zero for a residual, a homogeneous fluctuation, or an ordinary edge, by the relative momentum condition and the propagator hypothesis. There is no boundary momentum source on a free arc. At a corner, the evaluation map of the marked vertex is the map to that fixed source point, and the pullback of $\alpha$ is zero in all degrees. This accounts for all collision faces containing the marked vertex. The other differentiated ordinary edges, bulk Jacobi terms, and boundary terms are precisely those handled by the ordinary-graph hypotheses. The Stokes equation therefore gives the modified master identity at this loop order.

For the affine extension write $\varphi_x(y)=x+y$. Then $R=-\dd x^i\partial_{y^i}$ has constant coefficients in the fibre variables and zero divergence for the parallel density. The fibrewise Poisson tensor and modular field are the Taylor series at $x+y$. Consequently
\[
  (\dd_x+[R,-])\pi^\varphi=0,\qquad
  (\dd_x+[R,-])Y^\varphi=0.
\]
In the formality expression for the deformed connection, a constant vector field has no incoming edges. In every higher term of the connection, and in each curvature graph with two constant vector vertices and at least one Poisson vertex, fix a different bulk vertex to remove translation and dilation. The chosen constant vector vertex then has a two-dimensional position variable and just one propagator depending on it. The integrand has insufficient degree in that variable and the weight vanishes. The curvature graph with two constant vector vertices and no other vertices vanishes because an edge between those vertices would differentiate a constant. Thus the quantum connection is the affine connection and the curvature tensor is zero. We take $\gamma$ and the central two-form to be zero in \eqref{eq:quantgroth}. In particular no extra $\gamma$-vertices lie on the free arcs. A short loop at an $R$ vertex has zero weight by zero divergence. A principal pair of the marked vertex with an $R$ vertex gives $[R,Y^\varphi]$, and differentiation of the marked tensor in the base gives $\dd_xY^\varphi$. These two terms cancel by the second displayed identity. The remaining face analysis is unchanged, since $\alpha$ and the source kernel are independent of the background. Affine overlap maps have constant linear part, so the target index contractions and the density computation agree on overlaps.
\end{proof}

% TikZ figure short-loop-faces
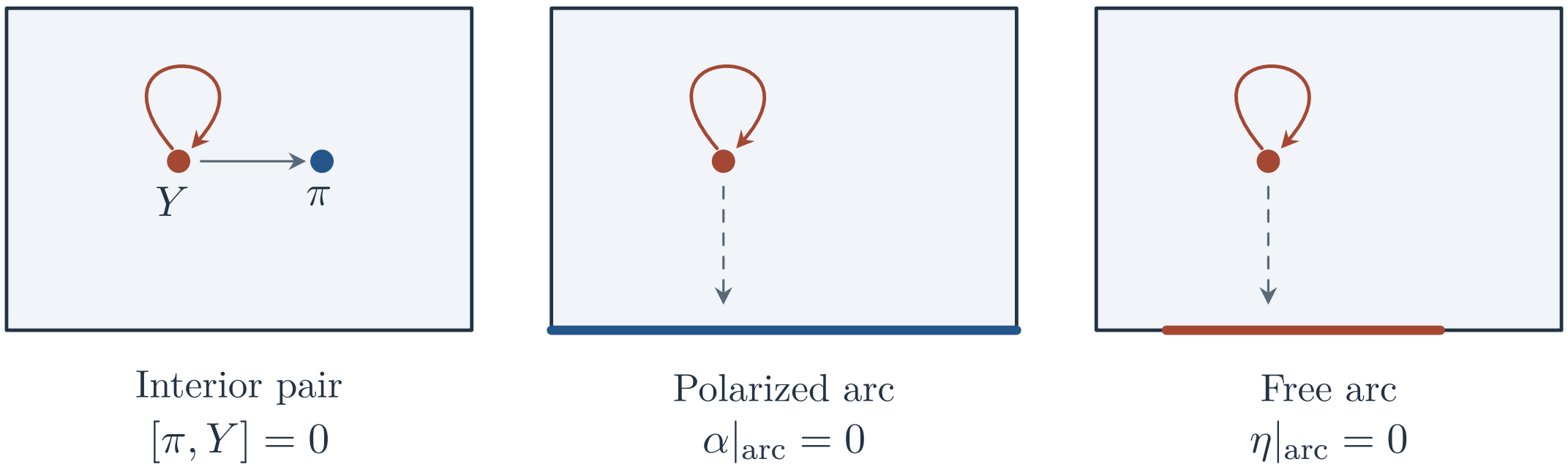
\begin{figure}[tbp]
  \centering
\begin{tikzpicture}[rsg picture]
  \path[use as bounding box] (0,0) rectangle (508,172);
  \foreach \x in {10,181,352}
    \draw[rsg surface] (\x,43) rectangle ++(146,101);
  \foreach \x in {10,181,352}{%
    \fill[rsgRed] (\x+54,96) circle[radius=3pt];
    \draw[rsgRed,rsg arrow] (\x+52,100)
       .. controls (\x+22,135) and (\x+87,133) .. (\x+58,100);
  }
  \fill[rsgBlue] (109,96) circle[radius=3pt];
  \draw[rsg guide,rsg arrow] (71,96)--(104,96);
  \node[below] at (62,93) {\rsgmath{Y}};
  \node[below] at (108,93) {\rsgmath{\pi}};
  \node at (83,25) {Interior pair};
  \node at (83,8) {\rsgmath{[\pi,Y]=0}};
  \draw[rsgBlue,rsg window] (181,43)--(327,43);
  \draw[rsg guide,dashed,rsg arrow] (235,88)--(235,51);
  \node at (254,25) {Polarized arc};
  \node at (254,8) {\rsgmath{\alpha|_{\rm arc}=0}};
  \draw[rsgRed,rsg window] (374,43)--(460,43);
  \draw[rsg guide,dashed,rsg arrow] (406,88)--(406,51);
  \node at (425,25) {Free arc};
  \node at (425,8) {\rsgmath{\eta|_{\rm arc}=0}};
\end{tikzpicture}
  \caption{The regularizing form is pulled back from the position of the marked vertex. At an interior pair face the angular integral gives the bracket with $Y=\mathcal X_\rho$. The trace of the form is zero at polarized arcs, and the remaining momentum end has zero pullback on a free arc.}\label{fig:short-loop-faces}
\end{figure}

For example, on the once-punctured torus with one $X$-window the integral of $e_K$ is $-2$. One can take the target $\mathbb R^2$ with the flat density and $\pi=y^2\partial_x\wedge\partial_y$. Here $\mathcal X_\rho=2y\partial_x$. It is not generated by a smooth Hamiltonian near $y=0$, since realizing it would require $\partial_y f=-2/y$ off that line. Hence neither the source trace nor the target modular class is zero. The theorem applies whenever the ordinary mixed propagator data for that source are supplied. Its assertion is a one-loop master identity under those data. Further loops can have several cycles incident to a marked cluster, and nonlinear formal changes of coordinates can require $\gamma$-vertices on a free arc. Those cases require a separate compatibility proof.

\subsection{An explicit mixed gauge with one polarized window}\label{subsec:reflection}

We verify the mixed-data hypotheses of \cref{thm:shortloop} on a connected source whose boundary consists of one $X$-window $I_X$ and one free arc $I_F$ meeting at two right-angle corners. We choose the right-angle structure as part of the source geometry. The construction uses the closed Hodge propagator and extends the reflection construction of \cite[Appendix~B]{CMR} to two adjoining arcs.

\paragraph{Four copies and the relative complexes.}
Give the source a metric that is product along the open arcs and flat in quadrant charts at the two corners. Such a choice is made first in the corner charts and collars and extended to the interior by a partition of unity. Let $G=(\mathbb Z/2)^2$ with generators $s_X,s_F$. Take one copy of $\Sigma$ for each $g\in G$ and identify a point of $I_X$ in copy $g$ with the same point in $gs_X$, and similarly along $I_F$ using $s_F$. Around a corner the four quadrants assemble to a disk. Product collars and the flat corner charts therefore give a smooth closed surface $\widehat\Sigma$. The two reflections are isometries. Orient the pieces by the character $\epsilon$ with $\epsilon(s_X)=\epsilon(s_F)=-1$, so it records orientation reversal. At genus one the resulting closed surface has genus four: interior cells occur four times, arc cells twice, and the two endpoints once. Thus $\chi(\widehat\Sigma)=4\chi(\Sigma)-2=-6$.

Use the character $\chi_X$ with $\chi_X(s_X)=-1$, $\chi_X(s_F)=1$, and put $\chi_\eta=\epsilon\chi_X$. Restriction of forms with character $\chi_X$ identifies their cohomology with $H^\bullet(\Sigma,I_X)$, and the $\chi_\eta$ character gives $H^\bullet(\Sigma,I_F)$. Here and below the arcs in a pair include their endpoints. To verify the claim, use a triangulation of the source containing the two arcs as subcomplexes and extend it by reflection. A cellular cochain of character $\chi_X$ is determined by its values on one copy, and the cells fixed by $s_X$ must have value zero. Cells of the other open arc impose no condition. At a corner at least one stabilizer has negative character, so that value is zero as well. Conversely these relative cochains extend uniquely by the character, and extension commutes with the cellular coboundary. The de Rham isomorphism commutes with restrictions and reflections, giving the cohomological statement for forms. The reflected smooth forms give a collar model with those relative cohomologies and the required vanishing traces.

% TikZ figure reflection-double
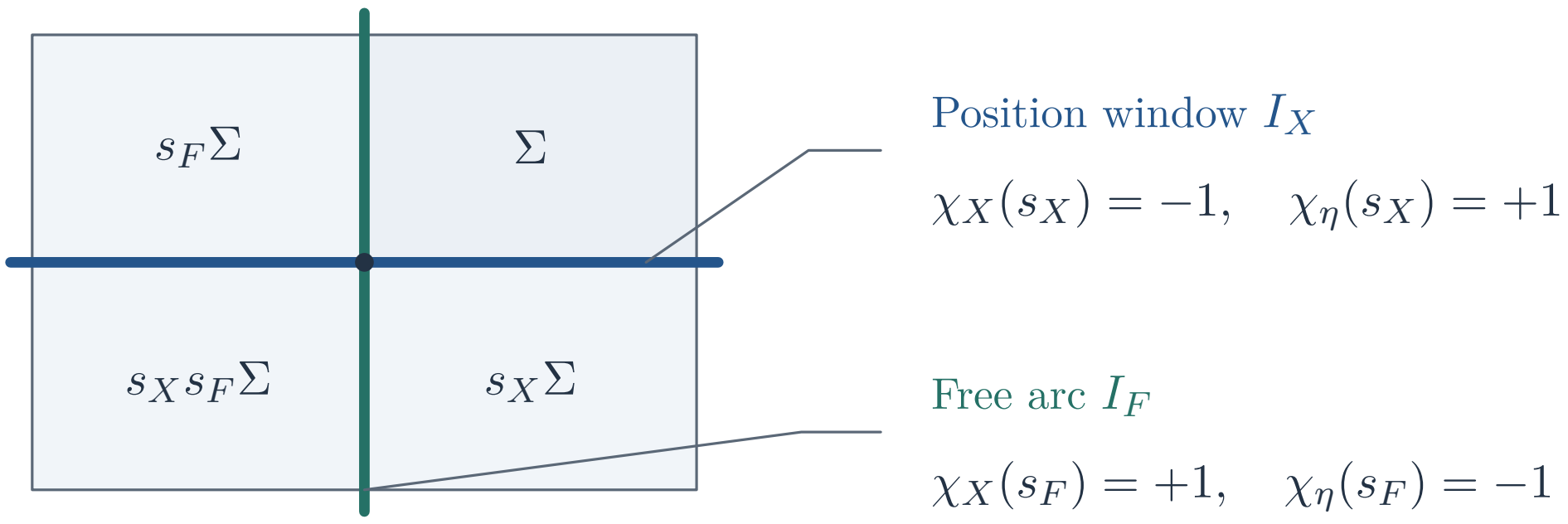
\begin{figure}[tbp]
  \centering
\begin{tikzpicture}[rsg picture]
  \path[use as bounding box] (0,0) rectangle (505,163);
  \fill[rsgFill] (25,18) rectangle (209,144);
  \fill[rsgBlue!9] (117,81) rectangle (209,144);
  \draw[rsg guide] (25,18) rectangle (209,144);
  \draw[rsgBlue,rsg window] (19,81)--(215,81);
  \draw[rsgGreen,rsg window] (117,12)--(117,150);
  \fill[rsgInk] (117,81) circle[radius=2.6];
  \node at (163,113) {\rsgmath{\Sigma}};
  \node at (163,48) {\rsgmath{s_X\Sigma}};
  \node at (71,113) {\rsgmath{s_F\Sigma}};
  \node at (71,48) {\rsgmath{s_Xs_F\Sigma}};
  \draw[rsgBlue,rsg guide] (195,81)--(240,112)--(260,112);
  \draw[rsgGreen,rsg guide] (117,18)--(238,34)--(260,34);
  \node[anchor=west,text=rsgBlue] at (269,122) {Position window \rsgmath{I_X}};
  \node[anchor=west] at (269,97) {\rsgmath{\chi_X(s_X)=-1,\quad \chi_\eta(s_X)=+1}};
  \node[anchor=west,text=rsgGreen] at (269,44) {Free arc \rsgmath{I_F}};
  \node[anchor=west] at (269,19) {\rsgmath{\chi_X(s_F)=+1,\quad \chi_\eta(s_F)=-1}};
\end{tikzpicture}
  \caption{At each switch between $I_X$ and $I_F$, the four copies form an ordinary smooth disk. The position character is odd across $I_X$ and the momentum character is odd across $I_F$.}\label{fig:reflection-double}
\end{figure}

\paragraph{The image kernel.}
Let $\widehat P$ be the closed Hodge propagator of $\widehat\Sigma$, using the orientation and metric just fixed. The closed construction gives the harmonic projector identity and a smooth extension to the blown-up diagonal with normalized angular part; in dimension two the kernel is symmetric under exchange of its arguments \cite[Remark~3.7 and Appendices~A--B]{CMR}. It is equivariant as a kernel for $d^*G_{\rm Hodge}$ under each isometry, so as a differential form it transforms by $\epsilon(g)$ under simultaneous pullback of the arguments. The orientation character here comes from integration in the second variable. On the chamber put
\begin{equation}\label{eq:image-kernel}
 P(p,q)=\sum_{g\in G}\chi_\eta(g)(\id\times g)^*\widehat P(p,q).
\end{equation}
In this formula $p$ is the position end and $q$ is the momentum end. The kernel acts on the position complex by integration over $q$. In fact, integrating $\widehat P$ on an extended $\chi_X$ form is an integral over the four chambers, and pulling each chamber back to $\Sigma$ supplies $\epsilon(g)\chi_X(g)=\chi_\eta(g)$, giving \eqref{eq:image-kernel}. In particular there is no averaging factor. Oddness in $p$ on $I_X$ and in $q$ on $I_F$ follows from equivariance. At a corner, either end paired with a point away from the corner has zero pullback because the two reflections both fix that corner. The same parity restriction applies to the harmonic projector. Normalizing the restricted dual harmonic representatives uses
\[
 \int_{\widehat\Sigma}\widehat u\wedge\widehat v
       =4\int_\Sigma u\wedge v ,
\]
since $\chi_X\chi_\eta=\epsilon$. Thus the differential of $P$ is the relative projector kernel with the normalization of \eqref{eq:contract}. On the interior pair diagonal only the identity summand is singular, so its vertical angular part still has integral one.

Here are the local limits used in the graph integrals. In a flat wall chart the relevant summands are the identity and the reflection in the wall. On the smooth boundary cluster face they give the standard half-plane difference or sum of angles, with sign determined by which end is relative. The tangential restriction of the basic part of the angular connection is zero at the wall: that part is odd under reflection, which fixes the wall tangent. Other image summands are smooth at that face and give only basic terms. Their total at two points on the wall vanishes by the oddness of the relative end, with respect to the stabilizer of the wall. At a corner take complex quadrant coordinates with $s_X:q\mapsto\bar q$ and $s_F:q\mapsto-\bar q$. The limiting fibre kernel is
\begin{equation}\label{eq:quadrant-angle}
 \frac1{2\pi}\dd\arg
 \frac{(p-q)(p-\bar q)}{(p+\bar q)(p+q)} .
\end{equation}
The four signs follow from $\chi_\eta(s_X)=1$ and $\chi_\eta(s_F)=-1$. The common angular sign is that of the chosen ordered closed kernel. This is the two-wall propagator, after choosing which coordinate wall is called position, of \cite[Appendix~C]{CMWglob}. One can read off the two traces directly. For real $p$ the ratio is $\lvert p-q\rvert^2/\lvert p+q\rvert^2$, so its argument is constant wherever it is defined. For purely imaginary $q$ we have $\bar q=-q$, and the ratio is one.

For clarity, these formulas extend as one-forms on the source configuration spaces used for Stokes. In a collision chart the lifted angle for an image depends on the normalized difference $p-gq$. If its limiting point is on a reflecting wall or at a corner fixed by $g$, a common cluster scale factors out of that difference. Its first nonzero normalized value is the difference of the corresponding shape points, with one reflected. It can vanish at a smaller scale only when the shape points coincide on the fixed wall or corner. In quadrant coordinates this follows componentwise: a reflected normal coordinate changes a difference of two nonnegative coordinates into their sum. The sum can be zero only when both approach that wall. These are the nested bulk, wall and corner collapses in the compactification of \cite[Appendix~A]{CMWglob}. In each such chart repeat the factorization at the nested scale until the pair separates. The remaining direction is smooth, as is the lift to the closed two-point blowup. Because the kernel extends there, every image term extends on the source collision charts. Terms for which the reflected point has a different limit are already smooth. This verifies smoothness also at intersections of faces, where nested scales are independent. In particular the ordinary and regularized graph products have finite integrals on the compactifications.

\paragraph{Ordinary Stokes faces through one loop.}
We record the check for the fixed-background state. One may also retain the translation $R$ of an affine target with parallel density. There are no $\gamma$-vertices or central-curvature vertices in this choice, by the affine calculation in \cref{thm:shortloop}. The ordinary edge and external-field differentiations give the residual Laplacian contributions with distinct endpoints and the kinetic boundary operator by the kernel identity and Stokes. On $I_X$ an ordinary boundary vertex is a fixed position field coupled to momentum, so its propagating ends are all momentum ends. No ordinary edge joins two such boundary vertices. The only exterior attachments at the ends of the window that could give kinetic endpoint terms are momentum evaluations, and these have zero trace at the corners.

For interior collisions of $k\geq4$ vertices, at most $k$ edges can be internal at this loop order, which is fewer than the required $2k-3$ fibre directions. For $k=3$ the possible top fibre product contains three planar angle forms and its integral vanishes by the planar hidden-face lemma of \cite[Section~7.3.1]{Kont}. The other factors are basic on the collision face. For an interior pair, one internal edge gives the target Hamiltonian bracket. The two-edge case gives zero: the restriction to the interior diagonal of $P(p,q)$ agrees with that of $P(q,p)$. For the identity image this follows from symmetry. For other images fixing no interior point their contribution is their pullback under $p\mapsto(p,gp)$. If $g$ reverses orientation this pullback is zero by symmetry and simultaneous equivariance, since swapping $(p,gp)$ gives $(gp,p)$. If $g$ preserves orientation the two pullbacks agree. Thus two opposed ordinary propagators have the same restriction and their wedge vanishes. The sum of the single-edge pair terms vanishes by Jacobi. With the affine $R$ vertices, the pair terms with one $R$ combine with the base differential by $(\dd_x+[R,-])\pi^\varphi=0$, while two $R$ vertices commute.

On the free arc there are no boundary vertices. A cluster of $k$ ordinary bulk vertices has fibre dimension $2k-2$ and at most $k$ internal edges. For $k\geq3$ the weight is zero by degree. A two-vertex cluster with two edges can only be an opposed pair of Poisson vertices, because no edge can differentiate the constant coefficients of $R$. Each Poisson vertex then still has an outgoing momentum end, whose evaluation on the free arc is zero. For a single vertex the momentum trace gives the same vanishing. On the polarized arc the half-plane limit proved above is the one in the usual smooth-boundary configuration-space formula in the position representation \cite[Sections~5.2.2 and~5.3.2]{CMWglob}. In each collapse its internal edge forms give that boundary coefficient; the external factors restrict to the quotient graph, with coincident boundary products read in the composite boundary module. This is exactly the smooth-arc boundary operator. In the affine case the same identification applies with a constant translation vertex. There is no curvature term on the free arc: in base degree zero there are no Grothendieck contributions, and in the affine case the deformed connection has zero curvature.

Finally, a corner cluster with $k$ bulk and $l$ boundary vertices has dimension $2k+l-1$. For $k\geq2$ at most $k+l$ edges can be internal, so the face vanishes. For $k=1$, an incident boundary vertex can connect to the sole bulk vertex by at most one edge of nonzero weight. Two edges would have the same direction since only $X$-vertices are present on the active arc, and their one-forms wedge to zero. Thus there are at most $l$ effective edges, again too few. For $k=0$ a nonzero fibre term could only have $l=1$. An incident propagator to a vertex outside the cluster vanishes when the boundary vertex reaches the corner, as shown above. A direct kinetic or residual momentum evaluation vanishes there by continuity from the free arc. This accounts for all the corners in this one-window source, with no extra operator at the indicated orders.

\begin{corollary}[A punctured-torus one-loop state]\label{cor:punctured-torus}
On the right-angle once-punctured torus with one $X$-window and one free arc, the kernel \eqref{eq:image-kernel} and the primitive of \cref{thm:relmod} give the fixed-background modified master identity through one loop for every Poisson tensor. In the affine setup of \cref{thm:shortloop} they give the differential master identity through one loop. This includes $\pi=y^2\partial_x\wedge\partial_y$ with the flat density, for which the target is nonunimodular and $\int_\Sigma e_K=-2$.
\end{corollary}
\begin{proof}
The construction of \eqref{eq:image-kernel} supplies the mixed contraction, the local limits and the free momentum trace. The preceding face computation supplies the ordinary Stokes identities for this source and loop truncation. The new short-loop faces are the ones treated in \cref{thm:shortloop}. Combining the two Stokes calculations proves the state identity. The same proof applies at any genus with the stated two arcs on the sole boundary component.
\end{proof}

\section{From individual kernels to a quantum bordism representation}\label{sec:open}

\subsection{Comparing the two disk constructions}

The two disk calculations use different boundary conditions. The observable disk of \cref{sec:disk} fixes a background on a free boundary and inserts functions at marked points. The alternating disk of \cref{sec:states} keeps fields along intervals and is already an element of an extended boundary module. A comparison requires states representing the observable insertions on the two input windows, a corresponding evaluation on the output, and a contraction for each of the three interval seams. Let $Z_{D_3}$ be the three-window state, and let $\Psi_f,\Psi_g,\Psi_x$ be states representing the two observables and the output evaluation, respectively. The proposed comparison has the form
\[
 \bigl[\mathcal C_{I_1,I_2,I_0}
         (Z_{D_3}\otimes\Psi_f\otimes\Psi_g\otimes\Psi_x)\bigr]
     = [Z_{D;f,g,x}].
\]
Here $\mathcal C_{I_1,I_2,I_0}$ pairs the three interval seams and $Z_{D;f,g,x}$ is the direct observable state. Each contraction must be a cochain map in the sense of \eqref{eq:defect}, with the chosen normalization of the strip. One must then compare the contracted graph expansion with the direct disk calculation. In the constant case the calculation of \cite{CMWconst} verifies the comparison and fixes the normalization. With nonconstant $\pi$, derivative vertices interact with both ends of the seam and the local master equation supplies the endpoint operators. It remains to identify the action of the contraction on those operators.

One can specify the observable target of this comparison through order $\nu^2$. In the coordinate convention of \eqref{eq:star}, write $f_i=\partial_i f$ and $f_{ik}=\partial_i\partial_k f$. Equation~(3) of \cite{Dito}, rescaled to the first-order coefficient $\pi/2$, gives the three contributions
\begin{align}
 B_{2,{\rm K}}(f,g)
   &=\tfrac18\pi^{ij}\pi^{kl}f_{ik}g_{jl}\nonumber\\
   &\quad+\tfrac1{12}\pi^{ij}\partial_j\pi^{kl}
                      (f_{ik}g_l-f_k g_{il})\nonumber\\
   &\quad-\tfrac1{24}(\partial_l\pi^{ij})(\partial_j\pi^{kl}) f_i g_k .
 \label{eq:second-observable}
\end{align}
The first term is the product of two normalized single vertices, with the $1/2!$ from the exponential. The second has one internal edge, with the two placements on opposite sides giving the two indicated derivatives. The last term has two internal edges in the two-cycle. If both input functions are coordinate functions, the first two terms are zero, so this test isolates the two-cycle tensor. A change of second-order observable coordinates $T=\id+\nu^2 A+O(\nu^3)$ changes the coefficient by $(Af)g+f(Ag)-A(fg)$ when passing to $T^{-1}(Tf\star Tg)$. This follows by expansion and makes the gauge dependence of the comparison explicit. In particular, \cref{thm:pbw} verifies \eqref{eq:second-observable} after the specified gauge for the reduced linear disk. For general nonlinear $\pi$, the formula specifies the coefficients to be obtained from the actual corner states after the endpoint comparison.

\subsection{What the coordinate comparison fixes}\label{subsec:wheel-gauge}

The transferred interval differential \eqref{eq:s2-transfer} has the same two-vertex coupling order as the cycle in \eqref{eq:second-observable}. The comparison also needs an output normalization for a binary disk amplitude. The ambiguity can be measured on coordinate functions even after the individual coordinate insertions have been fixed. In the following calculation the scale $\lambda$ multiplies $\pi$ in the disk product as it does in the interval charge.

\begin{proposition}[Coordinate test for a disk comparison]\label{prop:wheel-gauge}
Let $W^{ik}=\partial_l\pi^{ij}\,\partial_j\pi^{kl}$ in a coordinate chart. A comparison of binary products on the degree-zero finite-mode cohomology that admits changes of output identification by cochain automorphisms allows
\[
 B_2(x^i,x^k)\longmapsto B_2(x^i,x^k)-2sW^{ik}
\]
for any coordinate-independent scalar $s$, with the coefficient taken at $(\lambda\nu)^2$. The change fixes the individual coordinate functions to this order. Hence the interval master identity and the comparison on individual insertions leave the cycle normalization undetermined. The angular disk value is $-W^{ik}/24$ by \eqref{eq:second-observable}.
\end{proposition}
\begin{proof}
Let $i$ include functions of the constant position modes into the position module. The module has only nonpositive ghost degrees and the differential raises ghost degree, so $D_{X,N}i=0$. At $\lambda=0$, $D_0$ pairs every odd $\xi$ coordinate with a nonconstant position coordinate by an invertible linear change of basis. In these paired coordinates it is the Koszul differential. Let $p_0$ put the paired coordinates to zero. Define a homotopy $H$ by sending the nonconstant position coordinate in each pair back to its odd coordinate, extending as a graded derivation, and dividing by the total number of paired coordinates in a monomial of positive paired degree. It satisfies $D_0H+HD_0=1-ip_0$ and $Hi=0$, by the Euler-operator computation used for the complementary contraction. The inclusion induces an isomorphism in cohomology at each associated graded degree of the finite $\lambda$ filtration, so the long exact sequences of the filtration give the same assertion modulo $\lambda^3$.

Write the differential as $D_0+\lambda D_1+\lambda^2D_2$, and set
\[
 p_1=-p_0D_1H,\qquad
 p_2=-(p_0D_2+p_1D_1)H,\qquad
 p_\lambda=p_0+\lambda p_1+\lambda^2p_2.
\]
To see that $p_\lambda$ is a cochain retraction modulo $\lambda^3$, first use $p_0D_0=0$ and $D_0D_1+D_1D_0=0$ to get $(p_0D_1)D_0=0$. Since also $(p_0D_1)i=0$, the identity for $H$ gives $p_1D_0=-p_0D_1$. Then $(p_0D_2+p_1D_1)D_0=0$ follows from $D_0D_2+D_2D_0+D_1^2=0$ and the identity just obtained. This expression also annihilates $i$, so the same calculation gives $p_2D_0=-p_0D_2-p_1D_1$. Thus $p_\lambda D_{X,N}=0$ to the claimed order. The identity $p_\lambda i=1$ follows from $Hi=0$.

The tensor $W^{ik}$ is symmetric by the trace identity for the matrices with entries $\partial_l\pi^{ij}$. Consider the change of coordinate identification
\[
 T_s=\id+s(\lambda\nu)^2W^{ik}\partial_i\partial_k .
\]
It lifts to the cochain automorphism $\id+i(T_s-\id)p_\lambda$, with inverse obtained using $T_s^{-1}$, because $p_\lambda i=1$. Passing from a product $*$ to $T_s^{-1}(T_sf*T_sg)$ changes the second coefficient by the Hochschild coboundary of $sW^{ik}\partial_i\partial_k$. For $f=x^i$ and $g=x^k$ the input corrections vanish. The operator on $x^ix^k$ gives $2sW^{ik}$, proving the stated change. In the reduced linear model the fixed PBW--Duflo normalization picks the angular value, as in \cref{thm:pbw}. For a nonlinear continuum disk one would need the composite-field comparison to pick an output normalization from the states.
\end{proof}

\begin{proposition}[Second-order disk comparison up to gauge]\label{prop:antisymmetric-disk}
Let $*$ and $*'$ be two differential products associative through order $\nu^2$ with the same normalized first coefficient $B_1(f,g)=\{f,g\}/2$. Write $A=B_2'-B_2$. The skew difference
\[
 A^{-}(f,g)=A(f,g)-A(g,f)
\]
is a biderivation. The products are equivalent through order $\nu^2$ by an equivalence of the form $T=\exp(\nu V+\nu^2D)$ if and only if $A^-=[\pi,V]$ for some vector field $V$. If the first-order identification is fixed and $T=\id+O(\nu^2)$, the condition is $A^-=0$. If both products extend associatively through order $\nu^3$, then $A^-$ is a Poisson cocycle.
\end{proposition}
\begin{proof}
The order-two associativity equations have the same inhomogeneous term, formed from $B_1$. Their difference says that $A$ is a Hochschild $2$-cocycle. Skew-symmetrizing this cocycle in the two slots gives a derivation in each slot. Equivalently its bivector is the Hochschild--Kostant--Rosenberg representative of the class, up to the fixed factor between full skew and half skew. The differential Hochschild--Kostant--Rosenberg theorem also says that a symmetric differential $2$-cocycle is a Hochschild coboundary \cite[Section~4.6]{Kont}.

Any $T=\id+\nu T_1+O(\nu^2)$ preserving $B_1$ has $T_1$ a derivation by the order-one comparison, hence $T_1=V$. Use exponential coordinates for $T$, absorbing its second coefficient into $D$. Expanding $T^{-1}(Tf*Tg)$ gives the change $\delta D-\mathcal L_V B_1$ at order two. The ordinary product contributes no other terms because $\exp(\nu V)$ acts on it as an algebra automorphism. The coboundary $\delta D$ is symmetric, and the full skew of $-\mathcal L_V B_1$ is $-\mathcal L_V\pi=[\pi,V]$. This proves necessity. When the equality holds, subtracting this change leaves a symmetric Hochschild cocycle, which determines $D$ by the preceding paragraph. For the last assertion, subtract the order-three associativity equations and take the Hochschild class. The Gerstenhaber bracket of the class of $B_1$ with that of $A$ must vanish. Under the same identification this gives $[\pi,A^-]=0$.
\end{proof}

For the angular Kontsevich product the full skew vanishes at order two. In \eqref{eq:second-observable} the first term is symmetric by interchanging both slots of the bivectors, the second by swapping $k,l$ and commuting ordinary derivatives, and the last by symmetry of $W$. The wheel therefore contributes only to the symmetric gauge. The binary comparison must determine the skew class from the sewn disk, including how its first-order identification is chosen.

\begin{problem}[Continuum interval and corner comparison]\label{prob:endpoint}
Identify the transferred polynomial operators with the renormalized continuum boundary and corner operators, including the positive base-form terms. Compare the resulting contraction with a direct three-window disk state. Through order $\nu^2$ determine whether the skew coefficient of the sewn product is a Poisson coboundary, or vanishes if the identification is fixed through first order, under the hypotheses of \cref{prop:antisymmetric-disk}.
\end{problem}

The continuum right-hand side of \eqref{eq:firstdefect} must include the corner multipliers and boundary composites. The next sewing tests are the two cuts of the four-window disk and the interval and circle cuts of a once-punctured torus. The latter comparison includes the relative short-loop form on each side.

\subsection{Closed amplitudes and modular transport}

The contact between the modular class and a closed completion can be tested in two ways. A closed residual amplitude has the Euler-factor obstruction of \cref{thm:modular}. A density-based cyclic cap has the first-order obstruction of \cref{prop:trace}. These are independent tests on different pieces of the construction. In particular a master state for the torus alone does not automatically define a density-based cyclic cap.

\begin{problem}[Modular sewing]\label{prob:modular}
Construct a twisted boundary module and a sewing pairing for nonunimodular targets. Require its leading density-based modular action to have infinitesimal generator $-\mathcal X_\rho$ and specify how the twist is transported along a general cut system.
\end{problem}

Candidate coefficients include the dualizing bimodule of \cite{Dolg} and the cyclic chain complexes of \cite{CFW}. Caps and coevaluations would need to agree with the interval and circle operations.

\section{Discussion}

The collared filling theorem realizes classical sewing on representatives even when the Weinstein groupoid is singular. For the right-angle punctured torus the reflected kernel and relative primitive give a one-loop master state, and the handle periods can change its local modular insertion. The interval transfer controls the polynomial boundary differential through second order. A comparison with continuum sewing must still identify the corner operators and calculate the skew class of the resulting binary disk operation.

\appendix

\section{Disk quantization and the multiplication germ}\label{sec:disk}

\subsection{Boundary observables and the local graph expansion}

A deformation quantization is an associative unital product $f\star g=fg+\sum_{n\ge1}\nu^n B_n(f,g)$ on $C^\infty(M)[[\nu]]$. Its coefficients $B_n$ are bidifferential operators and $(f\star g-g\star f)/\nu=\{f,g\}+O(\nu)$. In the normalization used here $B_1(f,g)=\{f,g\}/2$. Associativity at order one is the Leibniz rule: the coefficient of $\nu$ in the associator is
\[
 B_1(f,g)h+B_1(fg,h)-fB_1(g,h)-B_1(f,gh),
\]
which vanishes after expanding the two derivatives of products. At higher order the Jacobi identity and identities among the graph weights supply the relations.

On the disk with $\eta_{\rm tan}=0$ all around the boundary, choose cyclically ordered points $z_1,z_2,z_0$. Insert $f(X(z_1))$ and $g(X(z_2))$, and expand about $X=x,\eta=0$, fixing the background by $X(z_0)=x$ in the observable calculation. These backgrounds solve both field equations and the free boundary condition. In local coordinates expand $\pi^{ij}(X)=\pi^{ij}(x)+\partial_k\pi^{ij}(x)(X^k-x^k)+\cdots$. Each coefficient gives a vertex with two outgoing $\eta$-legs and as many incoming $X$-legs as derivatives of $\pi$. Pairing an $\eta$ with an $X$ gives a directed edge. A leg ending at $z_1$ differentiates $f$, a leg ending at $z_2$ differentiates $g$, and a leg ending at another Poisson vertex differentiates the tensor there. This explains both why the diagrams evaluate to bidifferential operations and why a constant tensor has no internal edges between Poisson vertices.

\begin{figure}[tbp]
  \centering
\begin{tikzpicture}[rsg picture,
  external/.style={circle,fill=rsgGreen,inner sep=0pt,minimum size=4.8pt},
  internal/.style={circle,fill=rsgBlue,inner sep=0pt,minimum size=5.6pt},
  edge/.style={rsg arrow,shorten >=1.1pt,shorten <=.65pt}]
  \path[use as bounding box] (0,0) rectangle (500,160);
  \foreach \offset/\diagram in {9/one,179/tree,349/cycle} {
    \begin{scope}[shift={(\offset,0)}]
      \draw[rsg guide] (8,37) -- (136,37);
      \node[external,label={[rsgGreen]below:\rsgmath{f}}] (\diagram-f) at (37,37) {};
      \node[external,label={[rsgGreen]below:\rsgmath{g}}] (\diagram-g) at (111,37) {};
    \end{scope}
  }

  \node[internal] (one-p) at (83,107) {};
  \draw[edge] (one-p) -- (one-f);
  \draw[edge] (one-p) -- (one-g);
  \node[rsg note] at (82,7) {One vertex};

  \node[internal] (tree-p) at (230,118) {};
  \node[internal] (tree-q) at (279,83) {};
  \draw[edge,rsgBlue] (tree-p) -- (tree-q);
  \draw[edge] (tree-p) -- (tree-f);
  \draw[edge] (tree-q) -- (tree-f);
  \draw[edge] (tree-q) -- (tree-g);
  \node[rsg note] at (250,7) {Two-vertex tree};

  \node[internal] (loop-p) at (397,102) {};
  \node[internal] (loop-q) at (449,102) {};
  \draw[edge,rsgRed] (loop-p) to[bend left=35] (loop-q);
  \draw[edge,rsgRed] (loop-q) to[bend left=35] (loop-p);
  \draw[edge] (loop-p) -- (cycle-f);
  \draw[edge] (loop-q) -- (cycle-g);
  \node[rsg note] at (421,7) {Two-vertex cycle};
\end{tikzpicture}
  \caption{Representative disk graphs. The exterior vertices are the two observables, and arrows ending on them act by differentiation. The first two internal graphs are trees. The last has a two-cycle and belongs to the one-loop part of the amplitude.}\label{fig:graphs}
\end{figure}
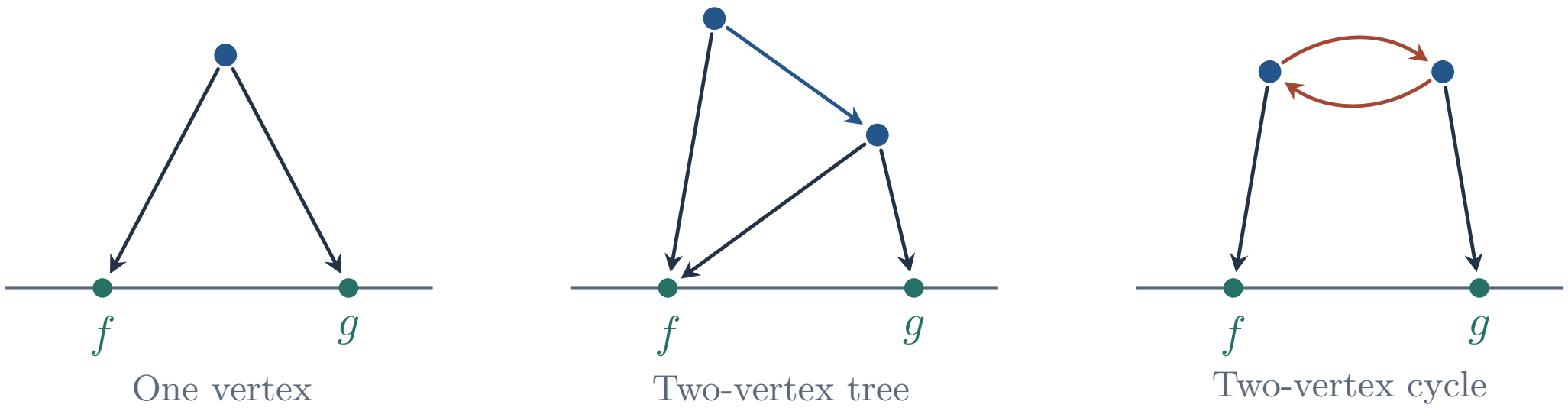

Map $z_0$ to infinity and the other points to $0$ and $1$ on the real boundary of the upper half-plane. A representative of the angle form along $z\to w$ is
\begin{equation}\label{eq:angle}
 \frac1{2\pi}\dd\arg\left(\frac{w-z}{w-\bar z}\right).
\end{equation}
The graph configuration integral is the integral of the ordered wedge of these forms over the positions of the internal vertices. The two boundary vertices are held fixed. The compactification retains the relative directions and scales of approaching points. This gives well-defined angle-form integrals and permits Stokes' theorem at colliding configurations. \Cref{fig:graphs} shows the first graphs that distinguish the phase from the amplitude.

% TikZ figure disk-graphs

Here is the first weight directly. For one bulk point $z=u+\iu v$, set $\vartheta_j=\arg(x_j-z)$ with $x_1=0$, $x_2=1$ and $-\pi<\vartheta_j<0$. The ratio in \eqref{eq:angle} for $w=x_j$ has angle $2\vartheta_j$. The map $z\mapsto(\vartheta_1,\vartheta_2)$ is an orientation-preserving bijection onto the triangle $-\pi<\vartheta_1<\vartheta_2<0$. Indeed $u=x_j+v\cot\vartheta_j$ and the two equations determine $v>0$ uniquely. The determinant of the two argument gradients is $v(x_2-x_1)/(|x_1-z|^2|x_2-z|^2)>0$. The integral is therefore $1/\pi^2$ times the area $\pi^2/2$, giving the weight $1/2$. With the two outgoing legs normalized once per bivector, the result is
\begin{equation}\label{eq:star}
 f\star g=fg+\tfrac{\nu}{2}\pi^{ij}\partial_i f\,\partial_j g+O(\nu^2).
\end{equation}

The Cattaneo--Felder theorem identifies this perturbative observable calculation with the Kontsevich graph series \cite{CFpath}. Kontsevich's formality theorem provides the identities of its graph maps $U_n$. The consequence used here is that $B=\sum_{n\ge1}\nu^n U_n(\pi,\ldots,\pi)/n!$ solves the Hochschild Maurer--Cartan equation \cite{Kont}. To see why that suffices, denote pointwise multiplication by $m_0$. The Hochschild differential is the graded commutator with $m_0$, so $[m_0,B]+[B,B]/2=0$ is $[m_0+B,m_0+B]=0$. On three inputs the latter bracket is twice the associator. The normalized graph maps vanish on a constant input for nonempty interaction terms, giving the unit. Globalization by Cattaneo--Felder--Tomassini compares the formal fibrewise products and identifies the horizontal sections with $C^\infty(M)[[\nu]]$, so the product exists on every smooth Poisson manifold \cite{CFT}. This observable result requires no unimodularity assumption. The later alternating-corner master equation has additional hypotheses.

\subsection{The Fourier symbol}

We use formal exponential test functions $e_p(y)=\exp(p\cdot y/\nu)$ in a coordinate domain, interpreting their product by first extracting the phase $\exp((p+q)\cdot x/\nu)$. Use Kontsevich's angular propagator and let $w_\Gamma(x,p,q)$ denote the weight with its tensor contraction after an edge landing on the first or second observable is assigned a factor of $p$ or $q$, respectively. Include the symmetry factor and the normalization of the two outgoing edges at a Poisson vertex in $w_\Gamma$. A connected graph below means that the graph induced on the internal vertices is connected, with its external legs still attached to the two labelled observables.

\begin{theorem}\label{thm:disk}
Let $\mathcal G_\ell$ be the internally connected graphs with loop number $\ell$. The formal Fourier symbol of the product satisfies
\begin{equation}\label{eq:symbol}
\begin{aligned}
 (e_p\star e_q)(x)&=e^{S_\pi(x,p,q)/\nu} a_\pi(x,p,q;\nu),\\
 S_\pi(x,p,q)&=x\cdot(p+q)+\sum_{\Gamma\in\mathcal G_0}w_\Gamma(x,p,q),\\
 \log a_\pi(x,p,q;\nu)&=\sum_{\ell\ge1}\nu^{\ell-1}
            \sum_{\Gamma\in\mathcal G_\ell}w_\Gamma(x,p,q).
\end{aligned}
\end{equation}
Here $\ell$ is the first Betti number of the internal graph, counting edge multiplicities. The equations
\begin{equation}\label{eq:phase}
 x_1=\partial_p S_\pi,\qquad x_2=\partial_q S_\pi,\qquad
 p_{\rm out}=\partial_x S_\pi
\end{equation}
give the signed formal graph of local groupoid multiplication in the coordinates of \cite{CDF}, with conventions matched to \eqref{eq:star}. Its unit is the zero section and the reduced strip is the diagonal. The kernel with symbol \eqref{eq:symbol} composes associatively as a formal bidifferential product.
\end{theorem}
\begin{proof}
A graph with $n$ internal vertices and $r$ internal edges has $2n-r$ external derivatives. It acquires the factor $\nu^n\nu^{-(2n-r)}=\nu^{r-n}$ on the exponential functions. For a connected internal graph, $r-n=\ell-1$. The integral weights multiply over the internally connected components. Indeed, the two external vertices are fixed and the product of the smaller configuration spaces differs from the full open configuration space by the intercomponent diagonals. The integrands factor there, and the compactified integrals of the smooth angle forms give the same integral by disregarding these measure-zero diagonals. Tensor contractions factor as well, since differentiation of either exponential produces another scalar momentum. Counting labelled internal vertices gives the exponential of the sum of connected terms. At fixed $\ell$ and total momentum degree $d$, one has $d=n+1-\ell$, so this decomposition is well-defined as a formal momentum series, including its loop-zero part in the phase.

The connected tree formula identifies the phase with the generating function for local symplectic groupoid multiplication \cite{CDF,Cab}. In particular $S_\pi=x\cdot(p+q)+\tfrac12\pi^{ij}(x)p_iq_j+O((p,q)^3)$. To check the signs in \eqref{eq:phase}, write $\dd S_\pi=x_1\cdot\dd p+x_2\cdot\dd q+p_{\rm out}\cdot\dd x$. Subtract $\dd(p\cdot x_1+q\cdot x_2)$ to obtain the signed output-minus-input canonical one-form on the graph. Its exterior derivative vanishes there. The mixed variables $(x,p,q)$ give half the dimension of the ambient product, so these equations define a Lagrangian germ. The unit and diagonal agree with the split relations of \cref{prop:rsg} near the units. Finally, evaluation and composition of the symbols are those of the corresponding formal bidifferential operations. Associativity and the unit follow from formality.
\end{proof}

The first nonconstant tree correction is the cubic term in this phase. In the normalization of \eqref{eq:star},
\[
 S_\pi(x,p,q)=x\cdot(p+q)+\tfrac12\pi^{ij}p_iq_j
     +\tfrac1{12}\pi^{ij}\partial_j\pi^{kl}
                  (p_i p_kq_l-p_kq_iq_l)+O((p,q)^4).
\]
It is the part with three derivatives on the external observables at two internal vertices. The two-vertex tree contributes this term to the exponent, whereas an internal two-cycle contributes to the amplitude at order $\nu^0$. The latter order receives all one-loop terms, whose exponential defines the leading symbol. In the canonical coordinate half-density trivialization it gives the Kontsevich enhancement studied in \cite[Theorem~3.7]{CLV}.

The disk calculation gives the product on target observables and a local kernel on the split groupoid germ. The alternating three-window disk is a different boundary value problem. A comparison of the two calculations for nonconstant $\pi$ would identify their classes by gluing the corner kernels to the observable disks. We give the precise sewing requirement in \cref{sec:sewing}. The constant-Poisson identification is the calculation in \cite{CMWconst}.

\subsection{Reading the generating function as multiplication}

It is useful to extract the endpoint maps from the phase. Unitality gives $S_\pi(x,p,0)=p\cdot x$ and $S_\pi(x,0,q)=q\cdot x$. For example, these identities follow from the exponential product with one input equal to one, since the formal connected expansion then has no interaction. If the second input is a unit, the equations in \eqref{eq:phase} make the output identical to the first input and place the unit at the target of that input. Similarly a unit in the first slot is at the source of the second input. In the left-to-right convention this gives
\[
 s(x,p)=\left.\partial_r S_\pi(x,r,p)\right|_{r=0},
 \qquad
 t(x,p)=\left.\partial_r S_\pi(x,p,r)\right|_{r=0}.
\]
For a constant tensor these become $s(x,p)=x-\pi^\sharp p/2$ and $t(x,p)=x+\pi^\sharp p/2$. Changing from the midpoint $x$ to the source coordinate recovers \cref{ex:constantflow}.

One can also see the elimination of an intermediate arrow directly in phase coordinates. Denote $S_\pi(x,p,q)$ by $S(p,q;x)$ in the following display. For the left bracket on three inputs use the function
\[
 S(p,q;y)+S(k,r;x)-k\cdot y .
\]
The matching equations are obtained by differentiating in the intermediate variables $y,k$. They say $k=\partial_y S(p,q;y)$ and $y=\partial_k S(k,r;x)$, hence identify the intermediate output and input in both momentum and position. At $p=q=r=0$ the function of $k,y$ is $k\cdot(x-y)$ by unitality. The critical point is $(0,x)$ and its Hessian in $(k,y)$ has zero diagonal blocks and both off-diagonal blocks equal to $-\id$. Thus the implicit-function computation gives a unique formal solution degree by degree in the exterior momenta. The differential of its stationary value has no terms from the eliminated variables, so it generates the composed relation. The right bracket has the same expression with the intermediate arrow between the last two inputs. Associativity of the formal multiplication graph, supplied by the generating-function theorem, gives equality of their differentials, and the values agree at zero momenta. This is the phase-level version of eliminating a seam. The disk quantum product additionally composes the amplitudes in \eqref{eq:symbol}.

\section{Closed surfaces and scalar traces}\label{sec:closed-appendix}

\subsection{The cohomological AKSZ model}

Let $H=H^\bullet(\Sigma_g;\mathbb R)$ with its cup product and trace $\int_{\Sigma_g}$. This is a graded Frobenius algebra: multiplication followed by the trace is a nondegenerate pairing, by Poincar\'e duality. In the cohomological model replace the source de Rham algebra by $H$ with differential zero. Denote the superfields by $X_{\rm res},\eta_{\rm res}$ and their source-degree-zero components by $(x,b)$. The action is
\begin{equation}\label{eq:closedaction}
 S_0=\int_{\Sigma_g}
    \tfrac12\pi^{ij}(X_{\rm res})(\eta_{\rm res})_i(\eta_{\rm res})_j .
\end{equation}
Its Hamiltonian differential is the target Hamiltonian field evaluated with coefficients in $H$. To check this, differentiate the action and pair against an arbitrary variation using the Frobenius pairing. The chain rule gives the target derivatives, and the dual basis of $H$ picks out their coefficients. Its square vanishes by Jacobi for the target Hamiltonian.

Choose a basis $1,\alpha_r,\beta_r,v$ of $H$, where $\int_{\Sigma_g}v=1$ and the degree-one basis is symplectic, with $\int_{\Sigma_g}\alpha_r\beta_s=\delta_{rs}$. The right dual basis is $v,\beta_r,-\alpha_r,1$. The signed diagonal contraction in $H$ is
\begin{equation}\label{eq:euler-element}
 \sum_e(-1)^{|e|}e e^\vee=(2-2g)v .
\end{equation}
The two even terms contribute $v$ each. Each odd pair contributes $-\alpha_r\beta_r+\beta_r\alpha_r=-2v$. This is the Frobenius Euler element.

\begin{lemma}\label{lem:modcalc}
The finite-dimensional BV contraction for the density induced by $\rho$ gives
\begin{equation}\label{eq:deltaS}
 \Delta_\rho S_0=c(2-2g)\,(\mathcal X_\rho)^i(x)b_i
\end{equation}
for a fixed nonzero scalar $c$ depending on the normalization of the odd Laplacian.
\end{lemma}
\begin{proof}
In dual coordinates for the Frobenius pairing, the mixed derivative contracts the $X$ coefficient along $e$ with the $\eta$ coefficient along $e^\vee$. The target derivative is a divergence contraction, and the two source slots multiply to $e e^\vee$. Its sign is $(-1)^{|e|}$ because the parity of the target linearization is shifted by $|e|$ when taking the diagonal supertrace on that copy of the target fields. Summing gives \eqref{eq:euler-element}. Multiplication by the top-degree class $v$ eliminates positive-source-degree terms in the remaining target coefficient. In a flat coordinate density the latter is proportional to $\partial_i\pi^{ij}(x)b_j$.

For the density term, a coordinate change on the target with even Jacobian $J$ has odd cotangent Jacobian $J^{-\mathsf t}$. Its Berezinian is $(\det J)^2$. On the expanded residual coordinates the change is triangular by source degree. Its diagonal blocks are the same target Jacobians, with parity reversed on odd source degrees. The product is $(\det J)^{2(2-2g)}$. Writing $\rho=r(x)|\dd x^1\cdots\dd x^n|$ locally, the induced residual Berezinian has coefficient $r(x)^{2(2-2g)}$. Its logarithmic derivative supplies the density term in the BV generator. By applying \eqref{eq:mod} to coordinate functions and using skew-symmetry of $\pi$, one obtains $r^{-1}\partial_i(r\pi^{ij})=-(\mathcal X_\rho)^j$. The overall sign is included in $c$. The coefficient is nonzero for the Darboux mixed derivative. The coordinate computation of \cite[Section~4, following Equation~(4.33)]{BMZ} is the same expression in a convention with a factor of $g-1$.
\end{proof}

\begin{theorem}\label{thm:modular}
At genus $g\ne1$, the given action in the closed cohomological model admits an ordinary quantum master extension $S_0+O(\hbar)$ precisely when the modular class vanishes. In that case one can choose an invariant density and take the master action to be $S_0$. At genus one the cohomological action itself solves the equation for all $\pi$.
\end{theorem}
\begin{proof}
The first-order equation is $\{S_0,S_1\}_{\BV}=\iu\Delta_\rho S_0$. The locus on which only $(x,b)$ are nonzero is invariant under the classical differential: evaluating the target differential on source constants gives source constants. Its restriction is the target Poisson differential on functions on $T^*[1]M$. Thus restriction of the first-order equation forces the class on its right side, $\iu c(2-2g)[\mathcal X_\rho]$, to vanish. At $g\ne1$ this requires unimodularity. Conversely, taking an invariant density makes \eqref{eq:deltaS} zero everywhere. Combined with the classical master equation this solves the full quantum equation in this model with no further terms. Changing back to a reference density amounts to expressing the same state in a different residual half-density trivialization. At genus one the Euler factor gives zero for any $\rho$, proving the last assertion.
\end{proof}

Bonechi--Cattaneo--Mnev study the full closed perturbative effective action using formal geometry \cite{BCM}. The calculation here concerns the specified cohomological action. A punctured torus with polarized windows has Euler characteristic $-1$ and includes the boundary differential of \cref{thm:states}; the closed torus equation alone gives no statement about these boundary terms.

\subsection{The scalar cap and the modular twist}

An ordinary cap used as a cyclic functional on disk observables has to obey $\tau(f\star g)=\tau(g\star f)$. A test for such a cap already occurs in the first coefficient of the product.

\begin{proposition}\label{prop:trace}
If the leading trace on compactly supported inputs is $\tau_0(f)=\int f\rho$ for a smooth positive density, then $\mathcal X_\rho=0$. More generally a twisted trace
\begin{equation}\label{eq:twist}
 \tau(f\star g)=\tau(g\star\sigma(f)),\qquad
 \sigma=\id+\nu D+O(\nu^2)
\end{equation}
with that leading density requires $D=-\mathcal X_\rho$.
\end{proposition}
\begin{proof}
At coefficient $\nu$ the order-one part of $\tau$ appears on $fg$ and $gf$ and cancels. The difference $B_1(f,g)-B_1(g,f)$ is $\{f,g\}$, so the equation is
$\int\{f,g\}\rho=\int gD(f)\rho$. The left side is $\int X_f(g)\rho$. Integrating by parts for compactly supported functions gives $-\int g\mathcal X_\rho(f)\rho$ by definition of the divergence. Arbitrary $g$ give the operator identity, and the ordinary trace is the case $D=0$.
\end{proof}

Cyclic formality supplies traces for suitable products when the target is unimodular \cite{FS,CFcyc,CFW,Mtrace}. A compatible coevaluation and the corresponding sewing identities are separate operations in an open-closed theory \cite{LP}. In algebraic deformation quantization the modular automorphism twists the dualizing bimodule \cite{Dolg}. Formula \eqref{eq:twist} derives the infinitesimal datum a twisted density-based sewing must match. A module-valued pairing and its coherences require further data.

\section{Comparison with the reduced linear-Poisson model}\label{sec:linearhol}

Let $\mathsf{g}$ be a finite-dimensional real Lie algebra and give $\mathsf{g}^*$ its linear Poisson bracket $\{x^i,x^j\}=c^{ij}_k x^k$. In the classical action, integrate $\eta_i\wedge\dd X^i$ by parts. Up to the boundary Legendre term this writes the action as $\int_\Sigma\langle X,F_\eta\rangle$, with $F_\eta=\dd\eta+[\eta,\eta]/2$. Thus the linear target is the two-dimensional BF case of the Poisson sigma model. Flatness makes based holonomies on a disk multiply in boundary order. Their corner framings record the endpoints, so one keeps a group element for a window. A change of the common frame acts on the holonomies by conjugation. Iraso--Mnev derive the BCH algebra of a $\beta$-corner in \cite[Proposition~4.9 and (4.38)]{IM}, where the chain-map property and the unit fix the product. We recall the corresponding holonomy convolution to fix its disk and handle normalizations. A map from the graph states of \cref{sec:states} to those distributions would require a separate field-theoretic reduction and comparison with their boundary operators.

\subsection{The three-window disk and the second-order gauge}

Let $G$ integrate $\mathsf{g}$. For compactly supported distributions define $T*S=m_*(T\otimes S)$, where $m$ is group multiplication. Pushforward is defined by testing against $F\circ m$ for a smooth test $F$. Distributions supported at the identity $e_G$ form a subalgebra. The strip acts by the identity. Its normalization is equivalently the condition that $\delta_{e_G}$ is the convolution unit. With the path order of \cref{sec:classical}, the three-window model sends two delta distributions at $a,b$ to $\delta_{ab}$. The two contractions of two three-window disks give the same distribution because $m(m(a,b),c)=m(a,m(b,c))$. The same statement holds for distributions by pushforward of their tensor product.

\begin{proposition}[Reduced BCH product and the PBW--Duflo comparison]\label{thm:pbw}
Use the scaled exponential $\exp(\nu p)$ to Fourier-transform distributions near the identity of $G$ to polynomial symbols on $\mathsf{g}^*$. In Poincar\'e--Birkhoff--Witt normalization the reduced disk convolution induces the product
\begin{equation}\label{eq:pbw-bch}
 E_p\star_{\rm PBW}E_q=E_{\operatorname{BCH}_{\nu}(p,q)},\qquad
 E_p(x)=\exp\langle x,p\rangle,\qquad
 \operatorname{BCH}_{\nu}(p,q)=\nu^{-1}\log(\exp(\nu p)\exp(\nu q)).
\end{equation}
Write $K_{ij}=\operatorname{tr}(\operatorname{ad}_{e_i}\operatorname{ad}_{e_j})$ in a basis $e_i$ of $\mathsf{g}$. The product for Kontsevich's angular propagator is related to \eqref{eq:pbw-bch} on polynomial symbols by
\begin{align}
 f\star_{\rm K}g&=T^{-1}(Tf\star_{\rm PBW}Tg),\label{eq:pbw-gauge}\\
 T&=1+\tfrac{\nu^2}{48}K_{ij}\partial_i\partial_j+O(\nu^4),\\
 B_{2,{\rm K}}(f,g)-B_{2,{\rm PBW}}(f,g)
   &=-\tfrac1{24}K_{ij}\partial_i f\,\partial_j g.\label{eq:pbw-difference}
\end{align}
The coefficient \eqref{eq:pbw-difference} is the contribution of the two-vertex cycle in the observable disk.
\end{proposition}
\begin{proof}
For $p\in\mathsf{g}$, the positive first derivative $L_p$ of the point mass $\delta_{\exp(tp)}$ at $t=0$ satisfies $[L_p,L_q]=L_{[p,q]}$ under convolution. This follows by testing the mixed derivative of the group commutator $\exp(tp)\exp(sq)\exp(-tp)\exp(-sq)$ against a function at $e_G$. Sending the linear function $\langle x,p\rangle$ to $\nu L_p$ and symmetrizing products is the Rees version of the Poincar\'e--Birkhoff--Witt map, with a factor $\nu^d$ on a degree-$d$ symbol. The principal symbol of the symmetrized distribution in exponential coordinates is the corresponding symmetric tensor, so the map is injective and identifies polynomials with this normalized algebra of derivatives. Expanded as a formal series in $p$, the symbol $E_p$ maps to the Taylor expansion of $\delta_{\exp(\nu p)}$. Group multiplication of the two delta distributions proves \eqref{eq:pbw-bch}. Comparing powers of $p$ and $q$ makes the identity an equality on polynomial inputs.

In the angular-propagator convention the PBW--Duflo comparison on the dual of a Lie algebra identifies the equivalence in \eqref{eq:pbw-gauge} with the constant-coefficient operator having symbol
\[
 j^{1/2}(\nu p),\qquad
 j^{1/2}(y)=\det\nolimits_{\mathsf{g}}^{1/2}
 \left(\frac{\sinh(\operatorname{ad}_y/2)}{\operatorname{ad}_y/2}\right).
\]
Here the determinant is the formal one with constant term one. The all-orders comparison for the angular product is \cite[Section~8.3.4]{Kont} and \cite[Theorem~3.2, (2)]{Rossi}. The determinant expansion \cite[(3)]{Rossi} includes a factor $\exp(-\operatorname{tr}(\operatorname{ad}_y)/4)$, whose linear coefficient may be set to zero as explained after the proof there. Indeed the linear trace is a Lie algebra character, and translation by such a character preserves the linear Poisson tensor and its angular graph product. For the second-order claim alone, the inverse of Dito's equivalence in \cite[Theorem~3]{Dito} gives the same operator in the normalization \eqref{eq:star}. The expansion $\sinh(z/2)/(z/2)=1+z^2/24+O(z^4)$ and $\log\det=\operatorname{tr}\log$ give the coefficient of $T$. At order $\nu^2$ the change in $T^{-1}(Tf\star_{\rm PBW}Tg)$ is
\[
 \tfrac1{48}K_{ij}\bigl(
      (\partial_i\partial_j f)g+f(\partial_i\partial_j g)
      -\partial_i\partial_j(fg)\bigr)
 =-\tfrac1{24}K_{ij}(\partial_i f)(\partial_j g).
\]
The symmetry of $K$ comes from cyclicity of the trace. To see the graph type directly, two internal vertices have four outgoing legs. At momentum degree two there must be two internal contractions. With one derivative allowed at each linear Poisson vertex, they form a two-cycle. The target contraction is $\partial_l\pi^{ij}\partial_j\pi^{kl}=c_l^{ij}c_j^{kl}=K_{ik}$. The other terms come from the product of the one-vertex weights and the two-vertex trees. Indeed $\operatorname{BCH}_\nu=p+q+\nu[p,q]/2+\nu^2([p,[p,q]]+[q,[q,p]])/12+O(\nu^3)$, as follows by multiplying the two exponential series and taking their logarithm through cubic degree. Expanding \eqref{eq:pbw-bch} gives these product and tree terms with the same first-order and cubic phase coefficients as \eqref{eq:symbol}. The cycle coefficient also agrees with the angular two-vertex weights in \cite[Equation~(3), with the first-order normalization rescaled]{Dito}.
\end{proof}

\subsection{A compact-group handle and its successive sewings}

Suppose $G$ is compact and connected and normalize its Haar measure $dg$ to have mass one. The character computation below is the zero-area two-dimensional Yang--Mills calculation of \cite{Witten} in based holonomy form. For the boundary conventions and gluing character integrals see \cite[Section~4.7, (4.67)--(4.68)]{IM}. For an ordered pair of based handle holonomies $a,b\in G$, use the commutator map $\kappa(a,b)=aba^{-1}b^{-1}$. Put $\mu=\kappa_*(dg\otimes dg)$ and $\mu^{*0}=\delta_{e_G}$. On a surface of genus $g$ with a single boundary, ordered inputs, and one designated output, define the reduced holonomy operation
\begin{equation}\label{eq:holonomy-sew}
 \mathsf M_{g,n}(T_1,\dots,T_n)=\mu^{*g}*T_1*\cdots*T_n.
\end{equation}
Here $n$ is the number of inputs; $n=0$ denotes just the designated output. The $T_i$ may be finite measures or distributions on the compact group. The exterior word of \cref{prop:word} would insert the inverse of the product of commutators. The law of one commutator is the law of its inverse, by swapping the two handle cycles. Inverting a product also reverses its independent factors and hence preserves their joint law.

\begin{proposition}[Sewing in the compact holonomy model]\label{prop:holonomy-handle}
The operations \eqref{eq:holonomy-sew} obey all insertions of a designated output into an input of another operation of this type. Adding an interleaved handle in the based cut presentation acts by convolution with $\mu$. For a $d$-dimensional irreducible unitary representation $\rho$ of $G$,
\begin{equation}\label{eq:holonomy-character}
 \int_G \rho(h)\,\dd\mu^{*g}(h)=d^{-2g}\id_\rho .
\end{equation}
\end{proposition}
\begin{proof}
The measure $\mu$ is invariant under conjugation, because simultaneous conjugation of $a,b$ preserves Haar measure and conjugates their commutator. Consequently $\mu$ commutes under convolution with each $T$. To verify this using tests, $F(ah)$ and $F(ha)$ have the same integral over $h$ against $\mu$ for each fixed $a$, by conjugating $h$ by $a$. This is an identity of smooth functions of $a$ and may be evaluated against $T$. In the cut presentation the new two handle variables are integrated against independent normalized Haar factors, and the surface word multiplies their commutator into the existing output. Fubini on the compact group gives convolution with $\mu$. Inserting the output from genus $h$ into one of the inputs of a genus-$g$ operation therefore combines two central factors into $\mu^{*(g+h)}$ and preserves the order of the other inputs. The surface from such a sewing has one boundary component and genus $g+h$, as one checks by the Euler characteristic and the one remaining boundary circle. The identity strip and unit disk correspond to the convolution identity.

For the character formula let $\chi_\rho=\operatorname{tr}\rho$. Averaging $\rho(a)\rho(b)\rho(a)^{-1}$ over $a$ gives $\chi_\rho(b)\id/d$ by Schur's lemma and preservation of trace. Thus the first moment of $\mu$ is $d^{-1}\int_G\chi_\rho(b)\rho(b^{-1})\,\dd b$. This integral commutes with $\rho(G)$ and has trace $\int_G|\chi_\rho(b)|^2\,\dd b=1$. The last integral is the trace of the averaging projector onto the invariant endomorphisms of the irreducible representation, a one-dimensional space. Therefore the first moment is $d^{-2}\id$. Multiplication of independent holonomies multiplies their representation moments, proving \eqref{eq:holonomy-character}.
\end{proof}

For $G=\mathrm{SU}(2)$ the handle contribution is visible in the defining representation, whose moment for the once-punctured torus is $\id/4$, whereas the disk moment is $\id$. If one replaces Haar integration by normalized counting measure on a finite group $G$, the same calculation gives the surface-group count of Mednykh \cite{Mednykh}. Indeed the indicator of the identity is $|G|^{-1}\sum_\rho d_\rho\chi_\rho$ by the character of the regular representation. Its expectation under $\mu^{*g}$ is $|G|^{-1}\sum_\rho d_\rho^{\,2-2g}$. Multiplying by the number $|G|^{2g}$ of choices of the generators counts the solutions to the surface word relation. Both examples concern the reduced holonomy measure.

\section{Examples and checks}\label{sec:examples}

\subsection{Zero Poisson structure and filling fibres}\label{sec:constant}

For $\pi=0$ the field equations are $\dd X=0$ and $\dd\eta=0$. On each connected component $X=x$ is fixed and $\eta$ is a closed one-form valued in $T_x^*M$. By \cref{ex:constantflow}, the class on each window is the integral of its covector. The extension criterion on each connected component is that all base points agree and
\begin{equation}\label{eq:zero-balance}
 \sum_{I\,\mathrm{outgoing}}\int_I\eta=\sum_{I\,\mathrm{incoming}}\int_I\eta .
\end{equation}
Necessity is Stokes' theorem, since free arcs have zero tangential covector. For sufficiency, all commutators vanish in the additive cotangent fibre and all transports can be taken to be identities at the common object. Thus \eqref{eq:zero-balance} is exactly the surface word condition, which \cref{lem:fill} realizes with the given edge representatives.

Two extensions with the same boundary fields differ by a closed one-form relative to the whole boundary. Conversely all such relative additions preserve the equations and boundary data. Modulo exact relative changes, the extensions are affine over $H^1(\Sigma,\partial\Sigma)\otimes T_x^*M$. On a once-bordered genus-$g$ surface this has dimension $2g\dim M$, by Poincar\'e--Lefschetz duality. This is information the image relation discards. In the disk calculation all interaction vertices vanish in affine coordinates and the product is pointwise multiplication.

\subsection{Constant Poisson structure and the handle phase}\label{subsec:handlephase}

For a constant bivector on $\mathbb R^d$, the isotropy of the groupoid in \cref{ex:constantflow} is the additive subspace $\ker\pi^\sharp$. Its commutators therefore vanish. In affine coordinates no positive Taylor derivative of a Poisson vertex is available, so the only connected internal graph in the disk symbol is a single vertex. This gives the Moyal product
\begin{equation}\label{eq:moyal}
 f\star g=\mu\circ\exp\!\left(
       \tfrac{\nu}{2}\pi^{ij}\partial_i\otimes\partial_j\right)(f\otimes g),
 \qquad a_\pi=1 ,
\end{equation}
where $\mu$ multiplies functions. Put $P_{ab}=\pi^{ij}\partial_i^{(a)}\partial_j^{(b)}$, where the superscripts indicate the tensor factors. Either bracketing on three functions gives pointwise multiplication after applying $\exp[\nu(P_{12}+P_{13}+P_{23})/2]$. This follows by Leibniz and the commutation of constant-coefficient derivatives. It proves associativity directly. The original alternating-disk sewing gives the same product by the explicit calculation of \cite{CMWconst}.

In each handle choose curves meeting positively once and choose their degree-one dual forms $\alpha_r,\beta_r$ supported in the handle interior. They can be represented by a closed bump normal one-form in the collar of a curve, whose integral along a crossing is one. The cup pairings are the intersection numbers, so choose signs with $\int\alpha_r\wedge\beta_s=\delta_{rs}$ and the same-type pairings zero. These forms are relative to either exterior boundary portion. On the ghost-number-zero momentum residual slice put $\eta_{\rm h}=\sum_{r=1}^g(A_r\alpha_r+B_r\beta_r)$ and set other modes and exterior fields to zero. The free action vanishes and the interaction gives
\begin{equation}\label{eq:constantres}
 \tfrac12\int_\Sigma\pi^{ij}\eta_{{\rm h},i}\wedge\eta_{{\rm h},j}
 =\tfrac12\sum_{r=1}^g\pi^{ij}(A_{r,i}B_{r,j}-B_{r,i}A_{r,j})
 =\sum_{r=1}^g\pi^{ij}A_{r,i}B_{r,j}.
\end{equation}
Skew-symmetry of $\pi$ gives the last step. Because Poisson vertices have no incoming $X$-legs in this constant model, there is no internal contraction correcting this slice of the residual action. Its Gaussian phase is therefore $\exp(\iu\sum_{r=1}^g\pi^{ij}A_{r,i}B_{r,j}/\hbar)$, with the free normalization. The number of conjugate source degree-one residual modes is intrinsic to the relative complexes of \cref{lem:resrank}. The displayed representative of the effective action uses the chosen splitting and slice. On the handle momentum subspace the quadratic form is the tensor product of the intersection form and the constant Poisson pairing, and its rank is $2g\,\operatorname{rank}\pi$. This rank is independent of the symplectic basis for the handle cohomology and of the closed representatives of those classes.

For a nonconstant tensor, multiply $\pi$ by an auxiliary parameter $\lambda$ and take the base-form-degree-zero component at a fixed $x$ in a formal coordinate chart. In this component $R$, $\gamma$ and the central two-form supply no vertices. The coefficient of $\lambda$ in the connected effective action comes from one Poisson vertex. With self-contractions omitted in the prescription of \cref{def:cornerdata}, the position residuals and exterior fields set to zero, its two momentum legs give \eqref{eq:constantres} with $\pi(x)$ substituted. Terms of positive base-form degree can already contain a Poisson vertex joined to Grothendieck vertices at order $\lambda$. The formula at fixed $x$ concerns only the stated component.

\subsection{A handle detected by global holonomy}

Take the target to be the interior of a once-punctured torus with an area form and its inverse Poisson tensor. Its anchor identifies $T^*M$ with $TM$ as Lie algebroids. Thus the covector of an $A$-path is determined by its base derivative, and the same holds for homotopies. The Weinstein groupoid is the fundamental groupoid. The target retracts to a wedge of two circles, so its isotropy is the free group on generators $a,b$. The reduced word $aba^{-1}b^{-1}$ is nonempty, hence nontrivial. Equation \eqref{eq:word} realizes its inverse, or itself after exchanging the generators, as the output of a genus-one surface with one outgoing window. The one-output disk gives only unit classes. The distinction uses global path classes, whereas the perturbative disk symbol describes a germ at the units.

\subsection{Isotropy commutators for a linear Poisson tensor}

At the zero leaf of the Lie--Poisson target $\mathsf g^*$, the path base is constant and the second equation of \eqref{eq:eom} on homotopies is the flatness equation of a $\mathsf g$-valued form. Integrate an isotropy path by the logarithmic-derivative ordinary differential equation into a path in the simply connected Lie group $G$ starting at the identity. On a square the flatness equation is the compatibility condition for its horizontal and vertical logarithmic derivatives. Solving along a family of horizontal paths and differentiating the solution in the vertical parameter gives the prescribed vertical derivative, by uniqueness of the resulting linear equation and its initial value. When the vertical boundary form is zero, the endpoint group elements remain fixed. Conversely a fixed-end homotopy of the integrated group paths pulls back the Maurer--Cartan form and gives a flat square. As $G$ is simply connected, matching endpoints suffice. Hence $\W(A)_0\cong G$.

For $\mathsf g=\operatorname{su}(2)$ every element of the isotropy group $\mathrm{SU}(2)$ is a commutator. Diagonalize it to $\operatorname{diag}(e^{\iu t},e^{-\iu t})$ and take a diagonal square root $a$. The element $b=\left(\begin{smallmatrix}0&-1\\1&0\end{smallmatrix}\right)$ conjugates $a$ to $a^{-1}$, so $[a,b]=a^2$. Conjugating back proves the claim. Thus the genus-one relation with one outgoing window at the zero leaf exhausts the isotropy group.

\subsection{A nonintegrable unimodular target}

Let $M=S^2\times\mathbb R$ with leafwise area forms $\omega_t=(1+t^2)\omega_0$, normalized by $\int_{S^2}\omega_0=1$. Let $\pi$ be the leafwise inverse with no transverse component. The Jacobi identity is leafwise. Each Hamiltonian vector field preserves the leafwise area form, by Cartan's formula and the Hamiltonian equation. It has no transverse component and hence preserves the density of $\omega_t\wedge\dd t$. This proves unimodularity.

Split the cotangent algebroid over a leaf by lifting a tangent vector to the unique leaf covector with that anchor and no transverse component. For leaf vector fields extended independently of $t$, the Lie derivative terms of \eqref{eq:koszul} have zero transverse component. The last term has transverse component $\pm\partial_t\omega_t(Y,Z)\dd t$. The curvature period on the sphere is consequently $\pm 2t\dd t$. The monodromy part of the Crainic--Fernandes integrability theorem identifies the monodromy group here with the curvature periods of $\pi_2(S^2)$ \cite{CrF}. They give $2t\mathbb Z\dd t$, whose generators $2t\,\dd t$ tend to zero as $t$ tends to zero through nonzero values. This violates local uniform discreteness and precludes a global smooth integration.

The projected base loop of an isotropy path is contractible on the simply connected leaf. Choosing its contraction moves its class into the additive conormal line. Changing the contraction changes the resulting value by a sphere period. Thus the isotropy group is the line modulo the period subgroup, hence abelian. Although the arrow quotient is singular, the surface relations and disk product are defined, and the closed residual modular obstruction vanishes by the invariant density.

\subsection{A modular obstruction with an elementary bracket}

On $\mathbb R^2$ take $\pi=y\partial_x\wedge\partial_y$. Its Schouten square vanishes by dimension. For the Lebesgue density $\rho=|\dd x\,\dd y|$,
\[
 X_f=-y f_y\partial_x+y f_x\partial_y,\qquad
 \Diver_\rho X_f=-y f_{xy}+f_x+y f_{xy}=f_x .
\]
Thus $\mathcal X_\rho=\partial_x$. Every Hamiltonian field vanishes at $y=0$, where $\partial_x$ is nonzero, so the modular class is nontrivial. The ordinary closed residual equation is obstructed for $g\ne1$ by \cref{thm:modular}, and the leading twist for a density-based trace is $-\partial_x$ by \cref{prop:trace}. The disk product still exists by \cref{thm:disk}.

\section*{Use of generative AI}
Generative AI assisted with literature search, formulation and drafting of the mathematical arguments, and preparation of the original geometric diagrams and LaTeX for this research draft.

\end{document}